\documentclass[pra,aps,amsmath,amssymb,superscriptaddress,twocolumn,longbibliography]{revtex4-1}

\usepackage{graphicx}
\usepackage{multirow}
\usepackage{color}
\usepackage{physics}
\usepackage{hyperref}
\usepackage{tikz}
\usepackage{amsmath}
\usepackage{amsthm}
\usepackage{float}
\usetikzlibrary{3d,calc,shapes.geometric,arrows,decorations.pathmorphing}
\usetikzlibrary{calc}

\definecolor{hexgreen}{RGB}{204,240,190}
\newtheorem{proposition}{Proposition}
\newtheorem{lemma}{Lemma}

\usepackage{booktabs}
\usepackage[sc,osf]{mathpazo}
\makeatletter
\renewcommand*\env@matrix[1][*\c@MaxMatrixCols c]{%
  \hskip -\arraycolsep
  \let\@ifnextchar\new@ifnextchar
  \array{#1}}
\makeatother

\newcommand{\red}{\color{red}}

\definecolor{hexred}{RGB}{235,110,110}
\usepackage{placeins}
\newtheorem{theorem}{Theorem}

\newcommand{\beq}{\begin{equation}}
\newcommand{\eeq}{\end{equation}}

\newtheorem{corollary}{Corollary}

\newcommand{\id}{\mathbb{1}}
\newcommand{\Ut}{\tilde U}
\newcommand{\Ub}{\breve U}
\usepackage{tikz}
\usetikzlibrary{calc}

\IfFileExists{dsfont.sty}
  {\usepackage{dsfont}}
  {}

\definecolor{hexgreen}{RGB}{102,187,106}  
\definecolor{hexyellow}{RGB}{255,204,0}   
\definecolor{hexorange}{RGB}{245,124,0}   
\definecolor{hexdeepred}{RGB}{204,32,32}  

\newenvironment{remark}[1][Remark.]{\begin{trivlist}
\item[\hskip \labelsep \bfseries #1]}{\end{trivlist}}

\tikzset{snake it/.style={decorate, decoration=snake}}

\begin{document}

\title{Triunitary gates of any local dimension: Entangling power and ergodic classes.} 

\author{Rahul V}
\email{ph22d002@iittp.ac.in}
\affiliation{Department of Physics, Indian Institute of Technology Tirupati, India 517619}

\author{S. Aravinda}
\email{aravinda@iittp.ac.in}
\affiliation{Department of Physics, Indian Institute of Technology Tirupati, India 517619}
\begin{abstract}Quantum ergodicity provides a framework for understanding information spreading and entanglement generation in many-body quantum systems. In this context, tri-unitary quantum circuits, constructed from three-qudit gates that are unitary along three distinct directions, offer a useful setting to investigate ergodic dynamics. Their local correlations are captured by three single-qudit channels, \(M_+\), \(M_0\), and \(M_-\), whose spectral properties determine the circuit's position in the quantum ergodic hierarchy, ranging from noninteracting to Bernoulli dynamics. In this work, we establish a connection between this hierarchy and the entangling power of the underlying three-qudit gate. We express the entangling power across the three bipartitions in terms of realigned and transposed matrices and show that the spectral properties of each channel are related to the entangling power of the corresponding bipartition, local unitary haar averaged spectral radius found to be have a functional relation with entangling power. For three-qudit circuits, we further show that the Bernoulli property is determined by additional conditions on the three remaining realigned cuts. While maximal entangling power across all three bipartitions is sufficient for Bernoulli dynamics, it is not necessary. For three-qudit permutation gates, we find that therer exists permutation matrices which has maximum operator entanglement in all the three bipartitions. Along with maximal entangling power in all three bipartitions is equivalent to the existence of an orthogonal array of strength three, such arrays exist for prime-power dimensions $d\geq 4$, but not for $d=2,3,6$, whereas Bernoulli permutation gates exist even for qubits and qutrits. Finally, we develop a modified Cartan decomposition of $SU(8)$ to construct tri-unitary circuits and investigate their ergodic properties through the corresponding quantum channels and entangling power, and compare them with the existing JKI model of tri-unitaries.

\end{abstract}
\maketitle


\section{Introduction}
\label{sec:intro}

The correlations now known as quantum entanglement first attracted attention through the work of Einstein, Podolsky, and Rosen~\cite{Einstein1935}, and were later discussed in detail by Schrödinger~\cite{Schrodinger1935}. Bell subsequently showed that these correlations cannot be explained by any local hidden-variable theory~\cite{Bell1964}. Today, entanglement is widely regarded as an important resource in quantum information processing~\cite{Nielsen2010,Horodecki2009,Bengtsson2017}, as well as a fundamental feature of quantum many-body systems~\cite{Amico2008,Eisert2010}. An important question in this context is how entanglement develops under unitary time evolution, particularly in understanding how isolated quantum systems approach equilibrium. After a quantum quench, the entanglement entropy of a subsystem generally increases with time, often showing a linear growth at early times before eventually reaching a saturation value~\cite{Calabrese2005}. For chaotic systems, the saturation value is often close to that of a typical Haar-random pure state, which can be nearly maximal when the environment is sufficiently large~\cite{Page1993,Hayden2006}. The growth of entanglement is also closely related to thermalization in isolated quantum systems~\cite{Deutsch1991,Srednicki1994,Rigol2008,DAlessio2016} and to the spreading of quantum information throughout a many-body system, commonly referred to as quantum scrambling~\cite{Hayden2007,Sekino2008,Shenker2014,Maldacena2016}.

Classical dynamical systems have a well-established framework for classifying the statistical properties of their evolution, known as the ergodic hierarchy~\cite{Arnold1968,Cornfeld1982,Walters1982}. It consists of five levels of increasing strength: ergodicity, weak mixing, strong mixing, the Kolmogorov (K) property, and the Bernoulli property, with each level implying the properties below it~\cite{Cornfeld1982,Petersen1983}. Ergodicity means that, for almost every initial condition, the long-time average of an observable agrees with its average over the phase space, as stated by the ergodic theorem~\cite{Birkhoff1931}. Mixing is a stronger property, requiring correlations between observables to vanish at large time separations, while weak mixing requires this decay in a time-averaged sense. The K-property is associated with completely positive Kolmogorov--Sinai entropy~\cite{Kolmogorov1958,Sinai1959}. At the highest level, Bernoulli systems are equivalent, in the measure-theoretic sense, to shifts of independent random variables~\cite{Ornstein1970,Cornfeld1982}. These properties provide a useful way to distinguish different levels of randomness in classical dynamics.

Bringing this classification into quantum mechanics is less straightforward. Unlike classical dynamical systems, quantum evolution is described by the linear Schr\"odinger equation, and a direct description in terms of phase-space trajectories is generally unavailable. Quantum chaos is therefore usually studied through indirect signatures. One widely used approach is to examine spectral statistics and compare them with random-matrix predictions~\cite{Bohigas1984,Stockmann1999,Haake2018}. The statistical properties and spatial structure of eigenstates provide another important diagnostic~\cite{Berry1977,Deutsch1991,Srednicki1994}. In many-body systems, the growth of out-of-time-order correlators and the spreading of initially local operators have become central tools for probing information scrambling and dynamical correlations~\cite{Larkin1969,Nahum2018,vonKeyserlingk2018,Khemani2018}. Spectral form factors offer a complementary way to characterize spectral correlations and quantum chaotic behaviour~\cite{Kos2018,Chan2018,Bertini2018}, while random unitary circuits provide tractable models for studying these phenomena~\cite{Nahum2017}. There are also algebraic approaches to ergodicity and entropy production in quantum dynamical systems~\cite{Alicki2001,Benatti2009}. Establishing a direct connection between these formulations and the dynamics of concrete quantum gates and circuits, however, remains an interesting problem.


The introduction of dual-unitary circuits~\cite{Akila2016,Bertini2019PRX,Bertini2019PRL} brought these ideas into many-body dynamics. A two-qudit gate is dual unitary if it remains unitary when its indices are reshuffled so that space and time exchange roles. For qubits, every such gate is, up to single-qubit gates, a swap composed with an Ising-type diagonal phase gate~\cite{Bertini2019PRL}, while for larger local dimension large families have been constructed and classified~\cite{Rather2020,Rather2022PRXQ,Gutkin2020,Borsi2022}. Brickwork circuits of dual-unitary gates are chaotic and yet exactly solvable for any local dimension. Dynamical correlations of local operators vanish everywhere except on the light cone, where they are determined by single-site quantum channels~\cite{Bertini2019PRL}. For comprehensive discussions of space-time duality, dual-unitary circuits, and their applications to quantum many-body dynamics, see Refs.~\cite{Bertini2026RMP,Bertini2026LectureNotes}.

Dual-unitary circuits  give a concrete setting in which a quantum ergodic hierarchy can be formulated.
Which level a circuit reaches depends on the spectrum of the single-site channel that controls its correlations.
At the bottom are nonergodic circuits, for example the swap and solitonic gates~\cite{Bertini2020b,Claeys2021}.
Above them come ergodic and mixing circuits, whose correlations decay exponentially, and at the top is the Bernoulli level, reached by maximally entangling (two-unitary) gates, for which all nontrivial correlations vanish identically~\cite{Bertini2019PRL,Aravinda2021}.Solvable initial states thermalize with the maximal entanglement velocity~\cite{Bertini2019PRX,Gopalakrishnan2019,Piroli2020,Claeys2020}, and in suitable settings the converse holds as well: maximal entanglement velocity implies dual unitarity~\cite{Zhou2022}.
The spectral form factor follows the random-matrix prediction~\cite{Bertini2018,Bertini2021}.
Operator entanglement, perturbations of dual unitarity, operator spreading, and temporal entanglement have been analyzed in detail~\cite{Bertini2020a,Kos2021,Rampp2023,Foligno2023}.
Used as a spacetime duality, dual unitarity also gives access to postselection-free entanglement dynamics~\cite{Ippoliti2021}.

Dual unitarity is a property of two-site gates, and Jonay, Khemani, and Ippoliti~\cite{Jonay2021} extended it to three-site gates.
Label the six legs of a three-qudit gate $U$ by the outputs $o_1,o_2,o_3$ and the inputs $i_1,i_2,i_3$, and place them around a hexagon in the cyclic order $(o_1,o_2,o_3,i_3,i_2,i_1)$.
The gate is triunitary if it is unitary across each of the three cuts that split the hexagon into two sets of three consecutive legs.
One of these is the ordinary cut $(o_1o_2o_3|i_1i_2i_3)$, which is just the unitarity of $U$ itself; the other two are obtained by rotating the hexagon by one and by two legs, and they express the unitarity of the reshuffled gates $\tilde U$ and $\breve U$.
Triunitary gates are a particular class of multi-unitary operators~\cite{Goyeneche2015}.
The perfect tensors, which are unitary across every balanced cut of their legs (they are AME states of six parties~\cite{Pastawski2015,Goyeneche2015}), are the maximally entangling triunitary gates.
With three sites there are three single-qudit channels, $M^{+}$, $M^{0}$, and $M^{-}$, each obtained by evolving a single-qudit operator and tracing out two of the three qudits, and together they govern the relaxation of local operators~\cite{Jonay2021}.

The entangling power of a quantum gate quantifies its ability to generate entanglement from initially unentangled states and provides a useful measure of the nonlocal action of quantum dynamics on average~\cite{Zanardi2000,Clarisse2005}. Beyond characterizing individual gates, entangling power can also provide insight into the dynamical behaviour of quantum circuits. In particular, recent studies have established connections between entangling power and the quantum ergodic hierarchy. For dual-unitary circuits, it was shown that the entangling power of the local gate determines conditions for mixing and, when sufficiently large, can lead to Bernoulli dynamics~\cite{Aravinda2021}. Further studies have explored the ergodic properties of dual-unitary circuits with permutation gates, showing that strong local chaotic behaviour does not necessarily rule out nonergodicity in multisite correlations~\cite{Borsi2022}. More recently, a connection between entangling power and the generation of quantum state designs has been established, demonstrating that dual-unitary gates with sufficiently high entangling power accelerate the convergence towards Haar-random states, while gates with maximal entangling power can achieve optimal quantum state-design preparation~\cite{ kfzr-2k5r}. These results motivate the broader question of how the entangling power of a gate is related to the ergodic properties of the dynamics it generates.

The key motivation for this work is that understanding quantum information spreading in multipartite systems requires more than studying entanglement across a single bipartition. In a three-partite system, information can spread across different bipartitions, and the interplay between these correlations can determine the overall dynamical behaviour. In particular, a gate may generate strong entanglement across one bipartition without exhibiting the same behaviour across the others. This makes three-partite dynamics a natural setting for investigating how entanglement generation is connected to different levels of quantum ergodicity. Although previous studies have established connections between entangling power and ergodic properties in dual-unitary circuits, a systematic understanding of this connection in tri-unitary circuits, where three distinct time directions and their associated quantum channels are involved, remains an important question. In this work, we address this question by relating the entangling power across the three bipartitions to the spectral properties of the corresponding quantum channels. We further identify the additional conditions required for Bernoulli dynamics and investigate their implications for permutation gates and three-qubit tri-unitary circuits. By combining entanglement measures, quantum-channel spectra, combinatorial constructions, and a modified Cartan decomposition of \(SU(8)\), our work provides a unified approach to understanding how multipartite entanglement generation is related to the emergence of ergodic behaviour in quantum circuits.

The paper is organized as follows. In Sec.~\ref{sec1}, we explain multipartite operator entanglement and discuss  to quantify it. In Sec.~\ref{sec:AMOE_perm}, we investigate multipartite operator entanglement in permutation operators and examine their relevant entanglement properties. In Sec.~\ref{ep}, we discuss multipartite entangling power, which quantifies the ability of quantum operators to generate multipartite entanglement. Section~\ref{ep_triuniraty} focuses on the entangling properties of tri-unitary operators. In Sec.~\ref{hierarchy}, we investigate the ergodic hierarchy of tri-unitary quantum circuits by analyzing the spectral properties of the associated quantum channels and classifying their dynamical behavior. Finally, Sec.~\ref{sec:conclusions} presents our conclusions and discusses possible directions for future research.

\section{ Multipartite Operator Entanglement}
\label{sec1}

Consider a bipartite unitary operator
$U_{12} \in \mathcal{H}^{d_1} \otimes \mathcal{H}^{d_2}$ 
acting on a two-party quantum system. With respect to the bipartition
$1|2$, the operator $U_{12}$ can be expressed in the operator Schmidt
decomposition as \cite{Nielsen2003,Tyson2003} 
$
U_{1|2}
=
\sum_{l=1}^{r}
S_l
A_1^{(l)}
\otimes
B_2^{(l)},$ where $S_l$ are the operator Schmidt coefficients, and
$\{A_1^{(l)}\}$ and $\{B_2^{(l)}\}$ are orthonormal sets of operators
with respect to the Hilbert--Schmidt inner product. The operator Schmidt
rank $r$ satisfies $
r \leq \min(d_1^2,d_2^2).$

The operator Schmidt coefficients can be obtained from the singular values
of an appropriately realigned matrix representation of $U_{12}$. The
realignment operation is defined by \cite{article}

\begin{equation}
X^{r}_{ij,lm}
=
X_{il,jm}.
\label{eq:realignment_bipartite}
\end{equation}
Thus, the squared Schmidt coefficients are given by the eigenvalues of $
U^{r}U^{r\dagger}.$ For equal subsystem dimensions, $d_1=d_2=d$, the unitarity of $U_{12}$
implies $
\operatorname{tr}
\left(
U_{12}^{\dagger}U_{12}
\right)
=
d^2.$ Consequently, the operator Schmidt coefficients satisfy
$\sum_{l=1}^{r} S_l^2
=
d^2.$ Therefore, the quantities $
p_l
=
\frac{S_l^2}{d^2}
$ form a normalized discrete probability distribution satisfying $
\sum_{l=1}^{r} p_l
=
1.
$ The operator entanglement of $U_{12}$ can be quantified using the linear
entropy as \cite{Zanardi2000,Aravinda2021}
$
E(U)
=
1
-
\frac{1}{d^4}
\operatorname{tr}
\left[
\left(
U^{r}U^{r\dagger}
\right)^2
\right].
\label{eq:bipartite_operator_entanglement}
$. Equivalently, in terms of the operator Schmidt coefficients, this quantity
can be written as $
E(U)
=
1
-
\sum_{l=1}^{r}
\left(
\frac{S_l^2}{d^2}
\right)^2.
$ The partial transposition of an operator is defined by
\begin{equation}
X^{t}_{ij,lm}
=
X_{im,lj}.
\label{eq:partial_transpose_bipartite}
\end{equation}

Using the partial transpose, one can similarly define the operator
entanglement of $US$, where $S$ denotes the bipartite swap operator, as
$
E(US)
=
1
-
\frac{1}{d^4}
\operatorname{tr}
\left[
\left(
U^{t}U^{t\dagger}
\right)^2
\right]
\label{eq:partial_transpose_entanglement}
$. We now consider a tripartite unitary operator $
U_{123}
\in
\mathcal{H}^{d_1}
\otimes
\mathcal{H}^{d_2}
\otimes
\mathcal{H}^{d_3}
$ acting on a three-party quantum system. In the following, we restrict our
attention to the case in which all three subsystems have equal dimensions, $
d_1=d_2=d_3=d.$ The tripartite operator can be regarded as a bipartite operator with respect
to each of the three bipartitions $1|23$, $2|13$, and $3|12$. By applying
the appropriate rearrangements of matrix elements, the operator Schmidt
decompositions corresponding to these three bipartitions can be written as
\begin{equation}
U_{i|jk}
=
\sum_{\alpha=1}^{d^2}
S_{\alpha}^{(i)}
A_i^{(\alpha)}
\otimes
B_{jk}^{(\alpha)}.
\label{eq:schmidt_decomp_tripartite}
\end{equation}
where $
(i,j,k)\in\{(1,2,3),(2,1,3),(3,1,2)\}.$
Here, $S_{\alpha}^{(i)}$ denotes the operator Schmidt coefficients
associated with the bipartition $i|jk$, corresponding to
$S_l^{(1)}$, $S_m^{(2)}$, and $S_n^{(3)}$ for the bipartitions
$1|23$, $2|13$, and $3|12$, respectively.
The operators $A_i^{(\alpha)}$ and $B_{jk}^{(\alpha)}$
form orthonormal operator sets with respect to the
Hilbert--Schmidt inner product on their respective subsystems.

The transpositions and rearrangements used to construct the corresponding
realigned matrices are summarized as
\begin{equation}
\begin{aligned}
X^{t_1}_{ijk,lmn} &= X_{imn,ljk}, \qquad
X^{t_2}_{ijk,lmn} = X_{jln,mik}, \\[5pt]
X^{t_3}_{ijk,lmn} &= X_{kml,nji}, \qquad
X^{r_1}_{ijk,lmn} = X_{il,jkmn}, \\[5pt]
X^{r_2}_{ijk,lmn} &= X_{jm,ikln}, \qquad
X^{r_3}_{ijk,lmn} = X_{kn,ijlm}.
\end{aligned}
\label{eq:realignment_operations}
\end{equation}

For the bipartition $1|23$, the squared Schmidt coefficients are given by
the eigenvalues of $
U^{r_1}U^{r_1\dagger}.$
Similarly, for the bipartitions $2|13$ and $3|12$, the squared Schmidt
coefficients are given by the eigenvalues of $U^{r_2}U^{r_2\dagger}$ and $
U^{r_3}U^{r_3\dagger},$ respectively. Equivalently, the Schmidt coefficients themselves are the
singular values of $U^{r_1}$, $U^{r_2}$, and $U^{r_3}$, respectively.
A detailed derivation of these Schmidt decompositions is provided in
Appendix~\ref{appendix:schmidt_decomposition}. Since $U_{123}$ is unitary and acts on a Hilbert space of dimension $d^3$, We have $
\operatorname{tr}
\left(
U_{123}^{\dagger}U_{123}
\right)
=
d^3.
$ Therefore, for each of the three bipartitions, the corresponding Schmidt
coefficients satisfy
$
\sum_{l=1}^{d^2} \left(S_l^{(1)}\right)^2
=
\sum_{m=1}^{d^2} \left(S_m^{(2)}\right)^2
=
\sum_{n=1}^{d^2} \left(S_n^{(3)}\right)^2
=
d^3.
\label{eq:schmidt_coefficients_normalization}
$
Hence, the normalized quantities form normalized discrete probability distributions satisfying $
\sum_{l=1}^{d^2}p_l^{(1)}
=
\sum_{m=1}^{d^2}p_m^{(2)}
=
\sum_{n=1}^{d^2}p_n^{(3)}
=
1.
$

The linear operator entanglement corresponding to each bipartition can
therefore be defined as
\begin{equation}
\label{operator entanglement}
\begin{aligned}
E_{i|jk}(U)
&=
1
-
\frac{1}{d^6}
\operatorname{tr}
\left[
\left(
U^{r_i}U^{r_i\dagger}
\right)^2
\right],
\\
&\qquad
(i,j,k)\in
\{(1,2,3),(2,1,3),(3,1,2)\}.
\end{aligned}
\end{equation}







For each bipartition, the two effective subsystem dimensions are $d$ and
$d^2$. Therefore, the maximum possible operator Schmidt rank is $d^2$.
The minimum possible purity of the normalized Schmidt-coefficient
distribution is consequently $1/d^2$. Hence, the maximum value of the
linear operator entanglement for each bipartition is $
E_{\alpha|\bar{\alpha}}^{\mathrm{max}}
=
1
-
\frac{1}{d^2},
\qquad
\alpha \in \{1,2,3\}.
$

\providecommand{\amoeframe}{%
  \draw[thick] (0,0,0)--(1,0,0)--(1,1,0)--(0,1,0)--cycle;
  \draw[thick] (1,0,0)--(1,0,1)--(1,1,1)--(1,1,0) (1,1,1)--(0,1,1)--(0,1,0);
  \draw[thick,dashed,gray] (0,0,0)--(0,0,1)--(1,0,1) (0,0,1)--(0,1,1);}
\providecommand{\amoelab}[5]{\node[anchor=#4,inner sep=1.5pt] at (#1,#2,#3) {#5};}
\providecommand{\amoered}[3]{\textcolor{red}{\textbf{\small[#1,#2,#3]}}}
\providecommand{\amoeblack}[3]{{\scriptsize$(#1,#2,#3)$}}

\section{Construction of Absolutely Maximally Operator Entangled Permutation Matrices}
\label{sec:AMOE_perm}
An operator is called absolutely maximally operator entangled (AMOE) if it has maximal operator entanglement across every possible bipartition of its input and output subsystems. For a three-qudit unitary operator, this means that the operator entanglement reaches its maximum value in all three bipartitions, namely \(1|23\), \(2|13\), and \(3|12\). In this work, we focus on permutation operators and investigate the conditions under which they become AMOE. In particular, we use the structure of permutation matrices to obtain simple conditions on their matrix elements that guarantee maximal operator entanglement across all three bipartitions. This allows us to identify and construct AMOE permutation operators for different local dimensions.

Consider a three-partite permutation operator $P$ acting on the Hilbert space $\mathcal{H}^{d_1}
\otimes
\mathcal{H}^{d_2}
\otimes
\mathcal{H}^{d_3}$ , defined by its action on the computational basis as
$
    P\ket{ijk} = \ket{K_{ijk} \, L_{ijk} \, M_{ijk}},
$
where $K_{ijk}, L_{ijk}, M_{ijk} \in \{0, 1, \dots, d-1\}$ represent the permuted indices. The operator $P$ can be expressed as $P = \sum_{i,j,k=0}^{d-1} \ket{K_{ijk} \, L_{ijk} \, M_{ijk}} \bra{ijk}.$
By performing a realignment operation  $r_1$, we define the reshaped operator $P^{r_1}$ as $
    P^{r_1} = \sum_{i,j,k=1}^{d} \ket{K_{ijk} \, i} \bra{L_{ijk} \, M_{ijk} \, j \, k}.
$
To attain its maximum value for E(U) is:
$
E(U) = 1 - \frac{1}{d^2}.
$
This maximum is achieved only when 
$
P^{r_1} P^{r_1\dagger} =\frac{d^2}{d} I= 2I.
$
This is because the trace of the identity matrix \( I \) is \( \mathrm{tr}(I) = d^2 \). Hence,
$
\mathrm{tr}(\frac{d^2}{d}I \cdot \frac{d^2}{d}I) = \mathrm{tr}(\frac{d^4}{d^2}I) = d^4.
$
Therefore, for $ E(U) $ to attain its maximum value in the $ 1|23 $ bipartition, the following condition must be satisfied:
$
P^{r_1} P^{r_1\dagger} = 2I.
$
\begin{equation*}
\begin{split}
 \quad 
\left[ \sum_{i j k=1}^{d} \ket{K_{i j k}\, i}\bra{L_{i j k}\, M_{i j k}\, j\, k} \right]
\left[ \sum_{\hat{i}\, \hat{j}\, \hat{k}=1}^{d} \ket{L_{\hat{i} \hat{j} \hat{k}}\, M_{\hat{i} \hat{j} \hat{k}}\, \hat{j}\, \hat{k}} 
\bra{K_{\hat{i} \hat{j} \hat{k}}\, \hat{i}}\right] \\
= 2I.
\end{split}
\end{equation*}

\begin{equation}
\begin{aligned}
\left\langle L_{ijk} \,\middle|\, L_{\hat{i} \hat{j} \hat{k}} \right\rangle
&= d \,\delta_{j,\hat{j}} \,\delta_{k,\hat{k}},
\qquad
\left\langle M_{ijk} \,\middle|\, M_{\hat{i} \hat{j} \hat{k}} \right\rangle
= d \,\delta_{j,\hat{j}} \,\delta_{k,\hat{k}} .
\end{aligned}
\label{eq:2}
\end{equation}
The inner product $\left\langle L_{ijk} \,\middle|\, L_{\hat{i} \hat{j} \hat{k}} \right\rangle = d \delta_{j,\hat{j}} \delta_{k,\hat{k}}$ implies that for fixed values of $j$ and $k$, the labels $L_{ijk}$ and $L_{\hat{i}jk}$ corresponding to distinct values of $i$ and $\hat{i}$ must denote orthogonal basis vectors. In other words, when $i \ne \hat{i}$, the vectors $\ket{L_{ijk}}$ and $\ket{L_{\hat{i}jk}}$ must be distinct and orthogonal, ensuring pairwise distinguishability along the $i$-index for fixed $(j,k)$ configurations. Similarly for $2|13$ maximum
$P^{r_2}P^{r_2\dagger}=dI$, then 
\begin{equation}
\begin{aligned}
\left\langle K_{ijk} \,\middle|\, K_{\hat{i} \hat{j} \hat{k}} \right\rangle
&= d \,\delta_{i,\hat{i}} \,\delta_{k,\hat{k}},
\qquad
\left\langle M_{ijk} \,\middle|\, M_{\hat{i} \hat{j} \hat{k}} \right\rangle
= d \,\delta_{i,\hat{i}} \,\delta_{k,\hat{k}} .
\end{aligned}
\label{eq:3}
\end{equation}
Similarly for $3|12$ maximum$P^{r_3}P^{r_3\dagger}=dI.$then 
\begin{equation}
\begin{aligned}
\left\langle K_{ijk} \,\middle|\, K_{\hat{i} \hat{j} \hat{k}} \right\rangle
&= d \,\delta_{i,\hat{i}} \,\delta_{j,\hat{j}},
\qquad
\left\langle L_{ijk} \,\middle|\, L_{\hat{i} \hat{j} \hat{k}} \right\rangle
= d \,\delta_{i,\hat{i}} \,\delta_{j,\hat{j}} .
\end{aligned}
\label{eq:4}
\end{equation}

\begin{figure}[h]
    \centering
    \begin{tikzpicture}[scale=2.5, x={(0.9cm,-0.3cm)}, y={(0cm,1cm)}, z={(0.9cm,0.3cm)}]
      \coordinate (A) at (1,1,1);
      \coordinate (B) at (2,1,1);
      \coordinate (C) at (2,2,1);
      \coordinate (D) at (1,2,1);
      \coordinate (E) at (1,1,2);
      \coordinate (F) at (2,1,2);
      \coordinate (G) at (2,2,2);
      \coordinate (H) at (1,2,2);

      \draw[thick] (A) -- (B) -- (C) -- (D) -- cycle;
      \draw[thick] (E) -- (F) -- (G) -- (H) -- cycle;
      \draw[thick] (A) -- (E);
      \draw[thick] (B) -- (F);
      \draw[thick] (C) -- (G);
      \draw[thick] (D) -- (H);

\node[anchor=north east] at (A) {\color{red}\textbf{\normalsize [2,2,2]}};
\node[anchor=north west] at (B) {\color{red}\textbf{\normalsize [1,2,1]}};
\node[anchor=south west] at (C) {\color{red}\textbf{\normalsize [1,1,1]}};
\node[anchor=south east] at (D) {\color{red}\textbf{\normalsize [2,1,1]}};
\node[anchor=north east] at (E) {\color{red}\textbf{\normalsize [2,2,1]}};
\node[anchor=north west] at (F) {\color{red}\textbf{\normalsize [1,2,2]}};
\node[anchor=south west] at (G) {\color{red}\textbf{\normalsize [1,1,2]}};
\node[anchor=south east] at (H) {\color{red}\textbf{\normalsize [2,1,2]}};

    \end{tikzpicture}
    \caption{Cube design of Identity(3) gate where coordinates indicate the respective $(i,j,k)$ values. Additional red labels show $\red[K_{ijk},L_{ijk},M_{ijk}]$ .}
    \label{I cube}
\end{figure}
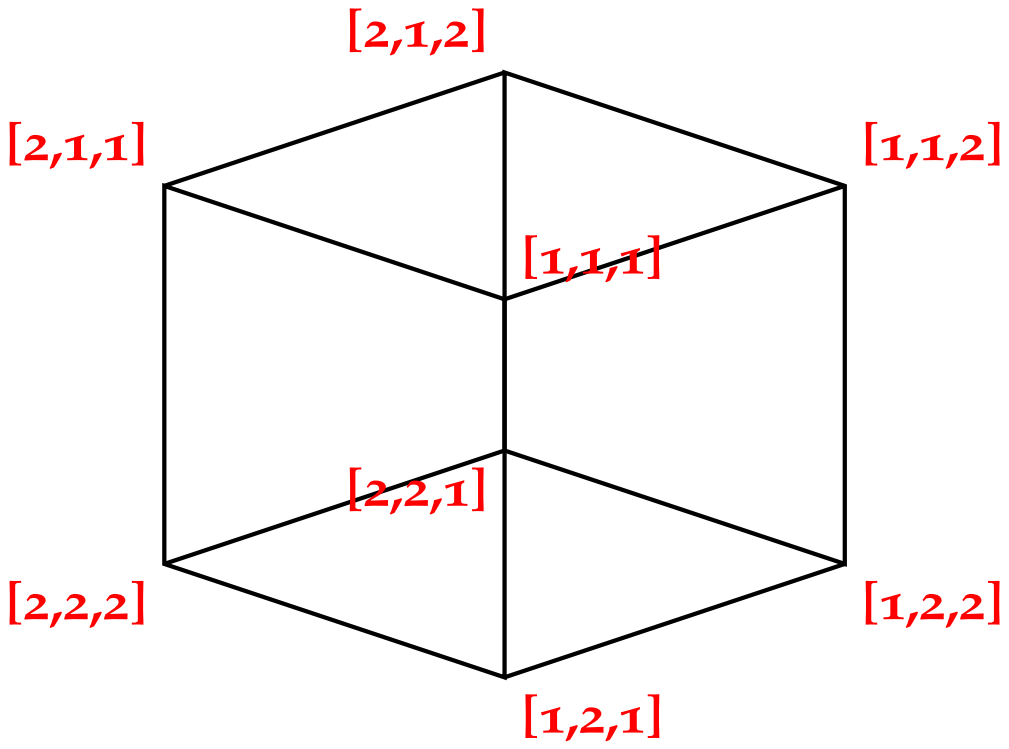

For better visualization, we can represent this on a cube as shown in Fig. \ref{reference cube} where the coordinate (i,j,k) are shown in the curly bracket and $\red[K_{ijk},L_{ijk},M_{ijk}]$ are shown in the red square bracket.Cube design of the identity matrix is shown in Fig.[\ref{I cube}]
\begin{figure}[h]
   
    \begin{tikzpicture}[scale=2.5, x={(0.9cm,-0.3cm)}, y={(0cm,1cm)}, z={(0.9cm,0.3cm)}]
      \coordinate (A) at (1,1,1);
      \coordinate (B) at (2,1,1);
      \coordinate (C) at (2,2,1);
      \coordinate (D) at (1,2,1);
      \coordinate (E) at (1,1,2);
      \coordinate (F) at (2,1,2);
      \coordinate (G) at (2,2,2);
      \coordinate (H) at (1,2,2);

      \draw[thick] (A) -- (B) -- (C) -- (D) -- cycle;
      \draw[thick] (E) -- (F) -- (G) -- (H) -- cycle;
      \draw[thick] (A) -- (E);
      \draw[thick] (B) -- (F);
      \draw[thick] (C) -- (G);
      \draw[thick] (D) -- (H);
      \draw[very thick, yellow]   (C) -- (G) node[midway, right] {\color{yellow} yellow};
  \draw[very thick, blue]  (B) -- (C) node[midway, right]  {\color{blue} column};
  \draw[very thick, green] (C) -- (D) node[midway, below] {\color{green!70!black} height};

      \node[anchor=north east] at (A) {\scriptsize $(2,2,1)$};
      \node[anchor=north west] at (B) {\scriptsize $(1,2,1)$};
      \node[anchor=south west] at (C) {\scriptsize $(1,1,1)$};
      \node[anchor=south east] at (D) {\scriptsize $(2,1,1)$};
      \node[anchor=north east] at (E) {\scriptsize $(2,2,2)$};
      \node[anchor=north west] at (F) {\scriptsize $(1,2,2)$};
      \node[anchor=south west] at (G) {\scriptsize $(1,1,2)$};
      \node[anchor=south east] at (H) {\scriptsize $(2,1,2)$};
    \end{tikzpicture}
    \caption{Cube where coordinates indicate the respective $(i,j,k)$ values.}
    \label{reference cube}
\end{figure}
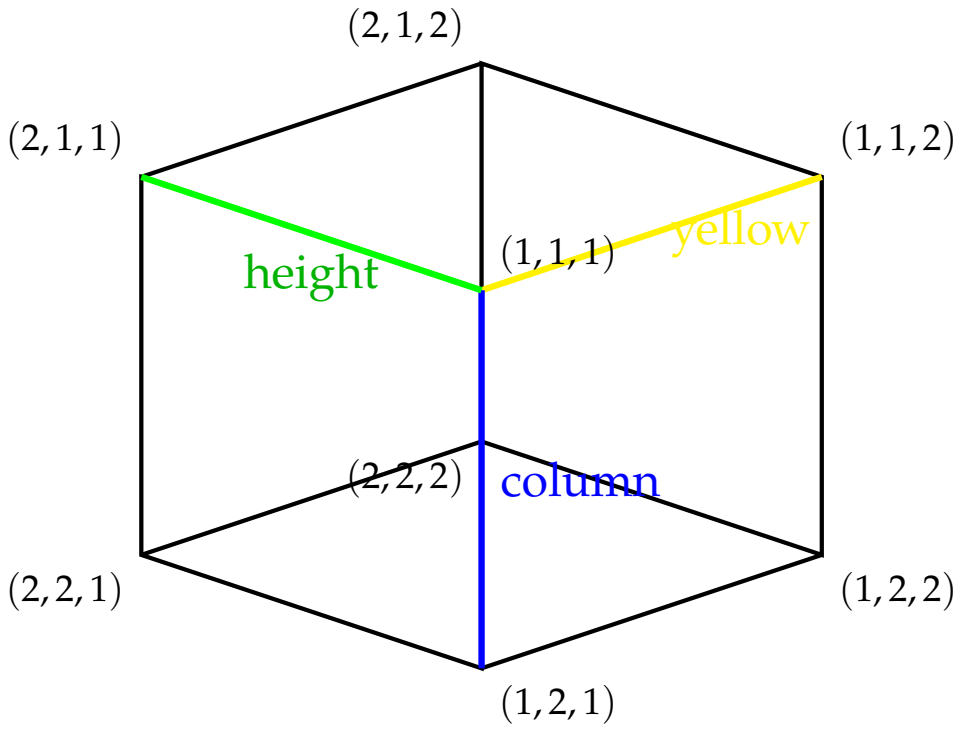

\begin{figure}[h]
    \centering
    \begin{tikzpicture}[scale=2.5, x={(0.9cm,-0.3cm)}, y={(0cm,1cm)}, z={(0.9cm,0.3cm)}]
      \coordinate (A) at (1,1,1);
      \coordinate (B) at (2,1,1);
      \coordinate (C) at (2,2,1);
      \coordinate (D) at (1,2,1);
      \coordinate (E) at (1,1,2);
      \coordinate (F) at (2,1,2);
      \coordinate (G) at (2,2,2);
      \coordinate (H) at (1,2,2);
      \draw[thick] (A) -- (B) -- (C) -- (D) -- cycle;
      \draw[thick] (E) -- (F) -- (G) -- (H) -- cycle;
      \draw[thick] (A) -- (E);
      \draw[thick] (B) -- (F);
      \draw[thick] (C) -- (G);
      \draw[thick] (D) -- (H);

\node[anchor=north east] at (A) {\color{red}\textbf{\normalsize [2,1,2]}};
\node[anchor=north west] at (B) {\color{red}\textbf{\normalsize [2,1,1]}};
\node[anchor=south west] at (C) {\color{red}\textbf{\normalsize [1,1,1]}};
\node[anchor=south east] at (D) {\color{red}\textbf{\normalsize [1,1,2]}};
\node[anchor=north east] at (E) {\color{red}\textbf{\normalsize [2,2,2]}};
\node[anchor=north west] at (F) {\color{red}\textbf{\normalsize [2,2,1]}};
\node[anchor=south west] at (G) {\color{red}\textbf{\normalsize [1,2,1]}};
\node[anchor=south east] at (H) {\color{red}\textbf{\normalsize [1,2,2]}};

    \end{tikzpicture}
    \caption{Design of $E(U)$ maximum in all bipartitions}
    \label{EU max all}
\end{figure}
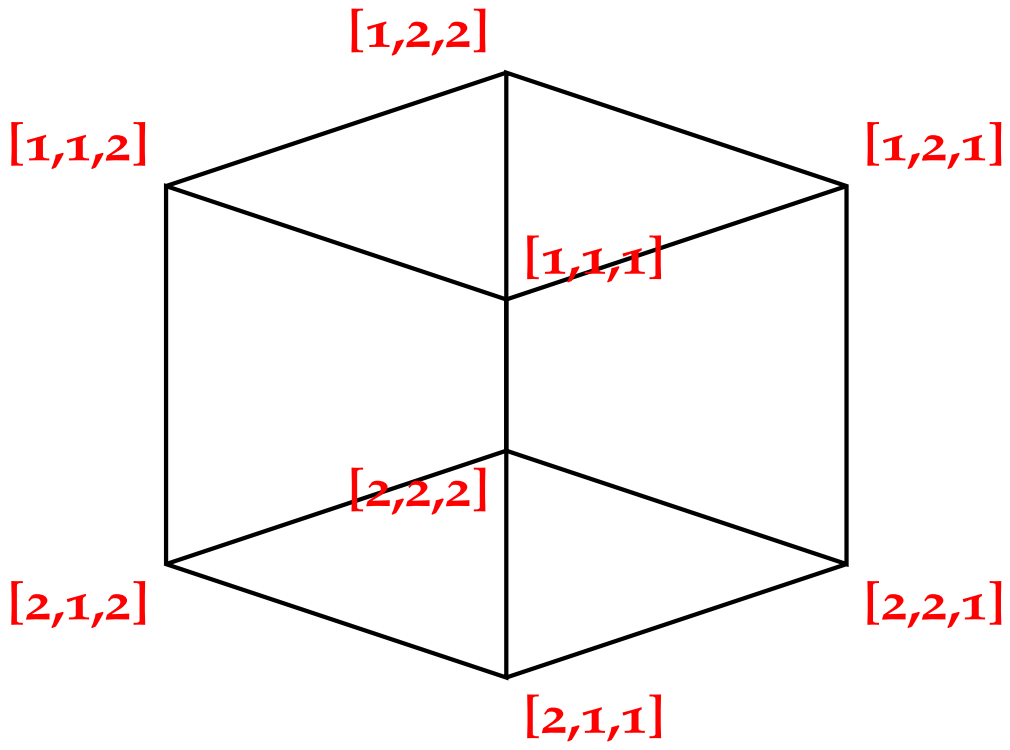

For $E_{1|23}(U)$  maximum in    bipartition we know that the following conditions satisfy.
\begin{equation*}
\begin{aligned}
\left\langle L_{ijk} \,\middle|\, L_{\hat{i}\hat{j}\hat{k}} \right\rangle
&= d\,\delta_{j,\hat{j}}\,\delta_{k,\hat{k}},
\qquad
\left\langle M_{ijk} \,\middle|\, M_{\hat{i}\hat{j}\hat{k}} \right\rangle
= d\,\delta_{j,\hat{j}}\,\delta_{k,\hat{k}}.
\end{aligned}
\end{equation*}
That means the row of L or the row of M should be different, similarly, the other two bipartitions also like the column of K or the column of M should be different in $2|13$, and the height of K or height of M should be different in $3|12$ a possible example is shown in Fig~[\ref{EU max all}]
which give maximum in all $3$ bipartitions. Out of 8! permutation matrices $2112$ matrices showing $E(U)$ maximum in all the bipartitions

\begin{theorem}\label{thm:AMOE_exist}
For every local dimension $d\ge 2$ there exists an absolutely maximally operator entangled permutation matrix, that is, a permutation $P$ on $\mathcal H^{d}\otimes\mathcal H^{d}\otimes\mathcal H^{d}$ with
\begin{equation}
E_{1|23}(P)=E_{2|13}(P)=E_{3|12}(P)=1-\frac{1}{d^{2}} .
\end{equation}
An example for every $d$ is the cyclic shift
\begin{equation}\label{eq:cyclic_shift}
P\ket{ijk}=\ket{j\,k\,i},
\end{equation}
that is, $K_{ijk}=j$, $L_{ijk}=k$ and $M_{ijk}=i$.
\end{theorem}

\begin{proof}
The realignments for the bipartitions $2|13$ and $3|12$ are defined like $P^{r_1}$, with the roles of the three qudits exchanged,
\begin{align}
P^{r_2}&=\sum_{i,j,k=0}^{d-1}\ket{L_{ijk}\,j}\bra{K_{ijk}\,M_{ijk}\,i\,k},\\
P^{r_3}&=\sum_{i,j,k=0}^{d-1}\ket{M_{ijk}\,k}\bra{K_{ijk}\,L_{ijk}\,i\,j}.
\end{align}
For the cyclic shift Eq.~[\ref{eq:cyclic_shift}] the three realignments become
\begin{align}
P^{r_1}&=\sum_{i,j,k=0}^{d-1}\ket{j\,i}\bra{k\,i\,j\,k},\\
P^{r_2}&=\sum_{i,j,k=0}^{d-1}\ket{k\,j}\bra{j\,i\,i\,k},\\
P^{r_3}&=\sum_{i,j,k=0}^{d-1}\ket{i\,k}\bra{j\,k\,i\,j}.
\end{align}
In each of them the bra contains all three indices, so that two different triples $(i,j,k)\ne(\hat\imath,\hat\jmath,\hat k)$ give orthogonal bras; for example
$\langle k\,i\,j\,k\,|\,\hat k\,\hat\imath\,\hat\jmath\,\hat k\rangle=\delta_{i\hat\imath}\,\delta_{j\hat\jmath}\,\delta_{k\hat k}$. Hence only the terms with $(\hat\imath,\hat\jmath,\hat k)=(i,j,k)$ survive in $P^{r_s}P^{r_s\dagger}$, and
\begin{align}
P^{r_1}P^{r_1\dagger}&=\sum_{i,j,k}\ket{j\,i}\bra{j\,i}=d\,I_{d^2},\\
P^{r_2}P^{r_2\dagger}&=\sum_{i,j,k}\ket{k\,j}\bra{k\,j}=d\,I_{d^2},\\
P^{r_3}P^{r_3\dagger}&=\sum_{i,j,k}\ket{i\,k}\bra{i\,k}=d\,I_{d^2}.
\end{align}
The last step in each line holds because the ket does not depend on $k$, $i$ and $j$, respectively, so every basis vector $\ket{a\,b}$ of $\mathbb C^{d^2}$ appears exactly $d$ times in the sum. Since $\mathrm{tr}\,I_{d^2}=d^2$, this gives $\mathrm{tr}\big[(P^{r_s}P^{r_s\dagger})^2\big]=d^2\,d^2=d^4$ for $s=1,2,3$, and therefore
\begin{equation}
E_{s}(P)=1-\frac{1}{d^{6}}\,\mathrm{tr}\big[(P^{r_s}P^{r_s\dagger})^2\big]=1-\frac{1}{d^{2}},\qquad s=1,2,3 .
\end{equation}
This is the maximum value in each of the three bipartitions.
\end{proof}

For $d=2$ the cyclic shift is the permutation of Fig.~\ref{EU max all}, which is drawn with the index values $1,2$ instead of $0,1$. On that cube, along a row (fixed $j,k$) the label $L_{ijk}=k$ stays fixed while $M_{ijk}=i$ changes; along a column (fixed $i,k$) $K_{ijk}=j$ changes while $M_{ijk}=i$ stays fixed; along a height line (fixed $i,j$) $L_{ijk}=k$ changes while $K_{ijk}=j$ stays fixed.

\section{Multipartite Entangling power}
\label{ep}
Understanding how quantum dynamics generate multipartite entanglement is an important problem in quantum information theory. One way to address this is through the framework introduced by Zanardi \cite{Zanardi2000,PhysRevA.63.040304}, which quantifies entanglement by averaging over different subsystem partitions. This approach provides a useful way to characterize the correlations generated during quantum evolution.

The same idea can be extended to characterize the entangling capability of unitary operators themselves. In particular, the multipartite entangling power measures the average entanglement generated when a unitary operator acts on initially uncorrelated product states. It therefore provides a quantitative description of how effectively a given unitary evolution generates multipartite entanglement.

For a unitary operator $U \in \mathcal{U}(D^n)$, the multipartite entangling power \cite{Zanardi2000} is defined as

\begin{equation}
e_p(U) := \int d\mu_n(\psi_1,\ldots,\psi_n)\,
\mathcal{E}\big(U|\psi_1\rangle \otimes \cdots \otimes |\psi_n\rangle\big),
\label{eq:ep_def}
\end{equation}

where $|\psi_i\rangle \in \mathbb{C}^D$ denotes a pure state of the $i$th subsystem, and $d\mu_n$ represents the product Haar measure over the individual subsystems. The integral thus averages the generated entanglement over all possible initial product states.

Consider a tripartite quantum system $\mathcal{H} = \mathcal{H}^{d_1}
\otimes
\mathcal{H}^{d_2}
\otimes
\mathcal{H}^{d_3},$ and let $U \in \mathcal{U}(\mathcal{H})$ be a unitary operator acting on the full Hilbert space.
The entangling power of $U$ is defined as the average entanglement generated when acting on product states:
\begin{equation*}
e_p(U)
=
\int d\mu(\psi_1,\psi_2,\psi_3)\;
\mathcal{E}\Big(
U \, |\psi_1\rangle \otimes |\psi_2\rangle \otimes |\psi_3\rangle
\Big),
\end{equation*}
where $\mathcal{E}$ is an entanglement measure. Here we take $\mathcal{E}$ to be the opertaor entanglement based on linear entropy defined in Eq.~[\ref{operator entanglement}]. 
\begin{proposition}
The entangling power of a tripartite unitary operator $U_{123}$ with
respect to the bipartition $1|23$ is given by
\begin{equation}
e_p(U_{1|23})
=
1-
\operatorname{tr}
\left[
U_{123}^{\otimes 2}
\Omega_p
\left(U_{123}^{\dagger}\right)^{\otimes 2}
T_{14}
\right],
\label{eq:entangling_power_1_23}
\end{equation}
where
\begin{equation}
\Omega_p
=
\int d\mu(\psi_1,\psi_2,\psi_3)
\left(
\bigotimes_{a=1}^{3}
|\psi_a\rangle\langle\psi_a|
\right)^{\otimes 2},
\label{eq:omega_p}
\end{equation}
and $T_{14}$ denotes the swap operator acting on subsystem $1$ between
the two copies.
\end{proposition}

\begin{proof}
For a pure state $|\Phi\rangle$ of the tripartite system, the linear
entropy of subsystem $1$ is
$
E_{1|23}(|\Phi\rangle)
=
1-
\operatorname{tr}
\left[
|\Phi\rangle\langle\Phi|^{\otimes 2}
T_{14}
\right].
\label{eq:linear_entropy_1_23}
$
Consider a product input state
$
|\Psi\rangle
=
|\psi_1\rangle
\otimes
|\psi_2\rangle
\otimes
|\psi_3\rangle.
\label{eq:product_input_state}
$ The corresponding output state is $
|\Phi\rangle
=
U_{123}|\Psi\rangle.
$ Therefore,
\begin{equation*}
|\Phi\rangle\langle\Phi|^{\otimes 2}
=
U_{123}^{\otimes 2}
|\Psi\rangle\langle\Psi|^{\otimes 2}
\left(U_{123}^{\dagger}\right)^{\otimes 2}.
\label{eq:output_density_two_copies}
\end{equation*}

Since
$
|\Psi\rangle\langle\Psi|
=
\bigotimes_{a=1}^{3}
|\psi_a\rangle\langle\psi_a|,
$ substitute this into 
Eq.~\ref{eq:entangling_power_1_23} gives
\begin{equation}
e_p(U_{1|23})
=
1-
\operatorname{tr}
\left[
U_{123}^{\otimes 2}
\left(
\bigotimes_{a=1}^{3}
|\psi_a\rangle\langle\psi_a|
\right)^{\otimes 2}
\left(U_{123}^{\dagger}\right)^{\otimes 2}
T_{14}
\right].
\label{eq:linear_entropy_output}
\end{equation}

Averaging over all product input states with respect to the normalized
Haar measure $d\mu(\psi_1,\psi_2,\psi_3)$ and using the definition of
$\Omega_p$ in Eq.~\ref{eq:omega_p}, we obtain
Eq.~\ref{eq:entangling_power_1_23}.
\end{proof}
This definition ensures that the entangling power is invariant under local
unitary transformations. We consider the uniform Haar distribution over
tripartite product states,
$
p_0(\psi_1,\psi_2,\psi_3)
=
p_0(\psi_1)
p_0(\psi_2)
p_0(\psi_3),
$ which is invariant under local unitary transformations,
$
p_0(\psi_1,\psi_2,\psi_3)
=
p_0(U_1\psi_1,U_2\psi_2,U_3\psi_3),
$ for $U_i\in U(d_i)$.
\begin{lemma}
For the uniform Haar distribution over tripartite product states,
\begin{equation}
\Omega_{p_0}
=
8 C_{d_1}C_{d_2}C_{d_3}
P_{14}^{+}P_{25}^{+}P_{36}^{+},
\label{eq:omega_p0}
\end{equation}
where
$
C_d=\frac{1}{d(d+1)}
$ and
$
P_{ab}^{+}
=
\frac{1}{2}
\left(
\mathbb{I}+T_{ab}
\right)
$ denotes the projector onto the symmetric subspace of copies $a$ and $b$.
\end{lemma}

\begin{proof}
By definition,
\begin{equation*}
\Omega_{p_0}
=
\int
d\mu(\psi_1)
d\mu(\psi_2)
d\mu(\psi_3)
\left(
|\psi_1\psi_2\psi_3\rangle
\langle\psi_1\psi_2\psi_3|
\right)^{\otimes 2}.
\label{eq:omega_definition}
\end{equation*}

Using the product structure of the input states and the factorization of
the Haar measure, we obtain $
\Omega_{p_0}
=
\omega_{14}\omega_{25}\omega_{36},
$ where
$
\omega_{14}
=
\int d\mu(\psi_1)
\left(
|\psi_1\rangle\langle\psi_1|
\right)^{\otimes 2},
$
with analogous expressions for $\omega_{25}$ and $\omega_{36}$.

For a $d$-dimensional subsystem, Haar invariance implies
\begin{equation*}
\int d\mu(\psi)
\left(
|\psi\rangle\langle\psi|
\right)^{\otimes 2}
=
\frac{\mathbb{I}+T}{d(d+1)}
=
2C_dP^{+},
\label{eq:haar_second_moment}
\end{equation*}
where $T$ is the swap operator acting between the two copies. Therefore,

\begin{equation*}
\omega_{14}
=
2C_{d_1}P_{14}^{+},
\qquad
\omega_{25}
=
2C_{d_2}P_{25}^{+},
\qquad
\omega_{36}
=
2C_{d_3}P_{36}^{+}.
\end{equation*}

Combining,
$
\Omega_{p_0}
=
8C_{d_1}C_{d_2}C_{d_3}
P_{14}^{+}P_{25}^{+}P_{36}^{+},
$ which proves Eq.~\ref{eq:omega_p0}.
\end{proof}

Substituting Eq.~\ref{eq:omega_p0} into
Eq.~\ref{eq:entangling_power_1_23}, and using
$P_{ab}^{+}=(\mathbb{I}+T_{ab})/2$, gives

\begin{equation}
\begin{aligned}
e_p(U_{1|23})
=
1
-
\frac{1}{[d(d+1)]^3}
\operatorname{tr}
\Big[
&
U_{123}^{\otimes 2}
(\mathbb{I}+T_{14})
(\mathbb{I}+T_{25})
\\
&\times
(\mathbb{I}+T_{36})
\left(U_{123}^{\dagger}\right)^{\otimes 2}
T_{14}
\Big].
\end{aligned}
\label{eq:ep_compact}
\end{equation}

Expanding the three factors gives eight trace contributions. The term
containing $T_{14}$ on both sides of $U_{123}^{\otimes 2}$ is

\begin{equation*}
\operatorname{tr}
\left[
U_{123}^{\otimes 2}
T_{14}
\left(U_{123}^{\dagger}\right)^{\otimes 2}
T_{14}
\right]
=
\operatorname{tr}
\left[
U^{r_1}
\left(U^{r_1}\right)^{\dagger}
U^{r_1}
\left(U^{r_1}\right)^{\dagger}
\right],
\label{eq:realignment_trace_identity}
\end{equation*}

or equivalently,

\begin{equation}
\operatorname{tr}
\left[
U_{123}^{\otimes 2}
T_{14}
\left(U_{123}^{\dagger}\right)^{\otimes 2}
T_{14}
\right]
=
\operatorname{tr}
\left[
\left(
U^{r_1}
U^{r_1\dagger}
\right)^2
\right].
\label{eq:realignment_trace_identity_final}
\end{equation}
A detailed proposal is given in the Appendix \ref{Appendix1}
Similarly, one can show that the remaining contributions take analogous forms:are represented in the Table.[\ref{tab:merged_trace}].Some contributions simplify due to cyclicity of the trace. Using $\operatorname{Tr}(ABCD)=\operatorname{Tr}(DABC)$, we obtain
\begin{equation*}
\operatorname{Tr}\!\left[
(U \otimes U)(U^\dagger \otimes U^\dagger)T_{14}
\right]
=
\operatorname{Tr}(T_{14})
=
d^5,
\end{equation*}
and
\begin{equation*}
\operatorname{Tr}\!\left[
(U\otimes U)\,T_{14}T_{36}T_{25}\,
(U^\dagger\otimes U^\dagger)\,T_{14}
\right]
=d^4
\end{equation*} 
Collecting all contributions, the multipartite unitary measure can be expressed as a sum of realignment and partial transpose invariants, as summarized in Tables.~[\ref{tab:merged_PT_R}].
\begin{table}[h!]
\centering
\caption{}
\renewcommand{\arraystretch}{1.3}

\begin{minipage}{0.48\columnwidth}
\centering
\begin{tabular}{c|c}
\hline
\textbf{Expression} & \textbf{Equivalent Form} \\
\hline
$U^{T_1}_{1\,ijk\mid lmn}$ & $U_{i m n \mid l j k}$ \\
$U^{T_2}_{1\,ijk\mid lmn}$ & $U_{i l m \mid j k n}$ \\
$U^{T_3}_{1\,ijk\mid lmn}$ & $U_{i l n \mid j k m}$ \\
$U^{T_1}_{2\,ijk\mid lmn}$ & $U_{j l n \mid m i k}$ \\
$U^{T_2}_{2\,ijk\mid lmn}$ & $U_{j l m \mid i k n}$ \\
$U^{T_3}_{2\,ijk\mid lmn}$ & $U_{j m n \mid i k l}$ \\
$U^{T_1}_{3\,ijk\mid lmn}$ & $U_{k m l \mid n j i}$ \\
$U^{T_2}_{3\,ijk\mid lmn}$ & $U_{k m n \mid j l i}$ \\
$U^{T_3}_{3\,ijk\mid lmn}$ & $U_{n l k \mid j m i}$ \\
\hline
\end{tabular}
\end{minipage}
\hfill
\begin{minipage}{0.48\columnwidth}
\centering
\begin{tabular}{c|c}
\hline
\textbf{Expression} & \textbf{Equivalent Form} \\
\hline
$U^{R_1}_{1\,ijk\mid lmn}$ & $U_{i l \mid j k m n}$ \\
$U^{R_2}_{1\,ijk\mid lmn}$ & $U_{i m \mid j k l n}$ \\
$U^{R_3}_{1\,ijk\mid lmn}$ & $U_{i n \mid j k l m}$ \\
$U^{R_1}_{2\,ijk\mid lmn}$ & $U_{j l \mid i k m n}$ \\
$U^{R_2}_{2\,ijk\mid lmn}$ & $U_{j m \mid i k l n}$ \\
$U^{R_3}_{2\,ijk\mid lmn}$ & $U_{j n \mid i k l m}$ \\
$U^{R_1}_{3\,ijk\mid lmn}$ & $U_{k l \mid i j m n}$ \\
$U^{R_2}_{3\,ijk\mid lmn}$ & $U_{k m \mid i j l n}$ \\
$U^{R_3}_{3\,ijk\mid lmn}$ & $U_{k n \mid i j l m}$ \\
\hline
\end{tabular}
\end{minipage}

\label{tab:merged_PT_R}
\end{table}
Similaerly we can define the 3-partite entangling power as
\begin{equation}
\begin{aligned}
e_p(U_{i|jk})
&=
1-
\frac{
d^5+d^4
+\displaystyle\sum_{\alpha=1}^{3}T'_\alpha
+\displaystyle\sum_{\alpha=1}^{3}R'_\alpha
}{
[d(d+1)]^3
}.
\end{aligned}
\label{eq:ep_compact}
\end{equation}
where
\begin{equation}
T'_\alpha
=
\operatorname{tr}\left[
\left(U_i^{T_\alpha}U_i^{T_\alpha\dagger}\right)^2 
\right],
\qquad
R'_\alpha
=
\operatorname{tr}\left[
\left(U_i^{R_\alpha}U_i^{R_\alpha\dagger}\right)^2
\right].
\label{eq:trace_definitions}
\end{equation}

For an arbitrary matrix $M$ whose rank does not exceed $m$, the
Cauchy--Schwarz inequality leads to the following lower bound:
\begin{equation}
\operatorname{tr}\left[(MM^\dagger)^2\right]
\geq
\frac{\left(\operatorname{tr}MM^\dagger\right)^2}{m}.
\label{eq:cs_bound}
\end{equation}\cite{HornJohnson2013}

Since reshuffling preserves the matrix entries and hence the
Hilbert--Schmidt norm, we have
\begin{equation}
\operatorname{tr}(MM^\dagger)
=
\operatorname{tr}(UU^\dagger)
=
d^3,
\end{equation}
for both $M=U_i^{T_\alpha}$ and $M=U_i^{R_\alpha}$.
Furthermore, the partial-transposed matrices have dimensions
$d^3\times d^3$, corresponding to $m=d^3$, whereas the
realigned matrices have dimensions $d^2\times d^4$, for which
$m=d^2$. Consequently, applying the bound in
Eq.~\ref{eq:cs_bound} yields
\begin{align}
\operatorname{tr}\left[
\left(U_i^{T_\alpha}U_i^{T_\alpha\dagger}\right)^2
\right]
&\geq
\frac{d^6}{d^3}
=d^3,
\nonumber\\[1ex]
\operatorname{tr}\left[
\left(U_i^{R_\alpha}U_i^{R_\alpha\dagger}\right)^2
\right]
&\geq
\frac{d^6}{d^2}
=d^4.
\label{eq:trace_bounds}
\end{align}

The lower bounds are saturated if and only if
$U_i^{T_\alpha}$ is unitary and
\begin{equation}
U_i^{R_\alpha}U_i^{R_\alpha\dagger}
=
d\,\mathbb{I}_{d^2}.
\end{equation}
Then we can normalize the entangling power by multiplying by the normalized constant and ensure that the $0 \leq e_p \leq 1$.
\begin{equation}
e_p(U_{i|jk})
=
\frac{(d+1)^2}{(d-1)(d+2)}
\left(
1-
\frac{
d^5+d^4+\displaystyle\sum_{\alpha=1}^{3}T'_\alpha
+\displaystyle\sum_{\alpha=1}^{3}R'_\alpha
}{
[d(d+1)]^3
}
\right).
\label{eq:normalized_ep_explicit}
\end{equation}




\providecommand{\trT}[2]{\mathrm{Tr}\!\big[(U_{#1}^{T_{#2}}U_{#1}^{T_{#2}\dagger})^2\big]}
\providecommand{\trR}[2]{\mathrm{Tr}\!\big[(U_{#1}^{R_{#2}}U_{#1}^{R_{#2}\dagger})^2\big]}

\section{Tripartite Permutation and Entangling Power}
\label{ep_triuniraty}
Consider a three-qudit permutation operator
$P:\mathcal{H}^{d}\otimes\mathcal{H}^{d}\otimes\mathcal{H}^{d}
\rightarrow
\mathcal{H}^{d}\otimes\mathcal{H}^{d}\otimes\mathcal{H}^{d}$,
acting on the computational basis as
\begin{equation}
P\ket{ijk}
=
\ket{K_{ijk}\,L_{ijk}\,M_{ijk}},
\end{equation}
where $K_{ijk},L_{ijk},M_{ijk}\in\{0,\ldots,d-1\}$ and the map
$(i,j,k)\mapsto(K_{ijk},L_{ijk},M_{ijk})$ is a bijection.
The corresponding operator can therefore be written as
\begin{equation}
P=
\sum_{i,j,k=0}^{d-1}
\ket{K_{ijk}\,L_{ijk}\,M_{ijk}}\bra{ijk}.
\end{equation}

To attain maximal entangling power in a given bipartition $i|jk$, for Eq.~[\ref{eq:normalized_ep_explicit}]
both the partial-transpose and realignment contributions must
simultaneously attain their respective values,

\begin{equation}\label{eq:maxconds}
\begin{aligned}
P_i^{R_j}P_i^{R_j\dagger}
&=d\,\mathbb I_{d^2},\\
P_i^{T_j}P_i^{T_j\dagger}
&=\mathbb I_{d^3},
\end{aligned}
\qquad j=1,2,3.
\end{equation}
Thus, the upper bound
$e_p(U_{i|jk}) =1$ , if and only if
Eq.~\ref{eq:maxconds} is satisfied. 
Simultaneous maximality in all three bipartitions
$1|23$, $2|13$, and $3|12$ therefore requires these conditions
for all three choices of $i$.

We first examine the conditions associated with the bipartition
$1|23$. The three partial transposes can be written as
\begin{equation}
\begin{aligned}
P_1^{T_1}
&=\sum_{i,j,k}
\ket{K_{ijk}\,j\,k}
\bra{L_{ijk}M_{ijk}\,i},
\\[5pt]
P_1^{T_2}
&=\sum_{i,j,k}
\ket{K_{ijk}\,i\,j}
\bra{L_{ijk}M_{ijk}\,k},
\\[5pt]
P_1^{T_3}
&=\sum_{i,j,k}
\ket{K_{ijk}\,i\,k}
\bra{L_{ijk}M_{ijk}\,j}.
\end{aligned}
\end{equation}
Consider, for example, the product
$P_1^{T_1}P_1^{T_1\dagger}$. Direct multiplication gives
\begin{equation}
\begin{aligned}
P_1^{T_1}P_1^{T_1\dagger}
={}&
\sum_{ijk}\sum_{\hat i\hat j\hat k}
\ket{K_{ijk}\,j\,k}
\bra{K_{\hat i\hat j\hat k}\,\hat j\,\hat k}
\\
&\times
\big\langle
L_{ijk}M_{ijk}\,i
\big|
L_{\hat i\hat j\hat k}M_{\hat i\hat j\hat k}\,\hat i
\big\rangle .
\end{aligned}
\end{equation}
The inner product vanishes unless
\begin{equation}
i=\hat i,
\qquad
(L_{ijk},M_{ijk})
=
(L_{i\hat j\hat k},M_{i\hat j\hat k}).
\end{equation}
The matrix $P_1^{T_1}$ has entries $0$ or $1$: the entry in row
$(K,j,k)$ and column $(L,M,i)$ equals $1$ if and only if
$P\ket{ijk}=\ket{KLM}$. A square $0$--$1$ matrix is unitary if and
only if it is a permutation matrix, i.e., if and only if every row
and every column contains exactly one $1$ (orthonormal rows contain
a single $1$ each and cannot share a column). Row $(K,j,k)$ contains
one $1$ for each $i$ with $K_{ijk}=K$, and column $(L,M,i)$ contains
one $1$ for each $(j,k)$ with $(L_{ijk},M_{ijk})=(L,M)$. Hence
$P_1^{T_1}P_1^{T_1\dagger}=\mathbb I_{d^3}$ if and only if the value
of $K$ distinguishes different values of $i$ at fixed $(j,k)$,
while, for every fixed $i$, the pair $(L,M)$ distinguishes all
possible pairs $(j,k)$. In terms of Kronecker deltas, these
requirements are
\begin{equation}
\begin{aligned}
\langle K_{ijk}|K_{\hat i jk}\rangle
&=\delta_{i,\hat i},\\
\langle L_{ijk}M_{ijk}|
L_{i\hat j\hat k}M_{i\hat j\hat k}\rangle
&=\delta_{j,\hat j}\delta_{k,\hat k}.
\end{aligned}
\end{equation}

Applying the same reasoning to the remaining two partial
transposes, we obtain
\begin{align}
&\langle K_{ijk}|K_{ij\hat k}\rangle
=\delta_{k,\hat k},
\nonumber\\
&\langle L_{ijk}M_{ijk}|
L_{\hat i\hat j k}M_{\hat i\hat j k}\rangle
=\delta_{i,\hat i}\delta_{j,\hat j},
\label{eq:T2_conditions}\\[5pt]
&\langle K_{ijk}|K_{i\hat j k}\rangle
=\delta_{j,\hat j},
\nonumber\\
&\langle L_{ijk}M_{ijk}|
L_{\hat i j\hat k}M_{\hat i j\hat k}\rangle
=\delta_{i,\hat i}\delta_{k,\hat k}.
\label{eq:T3_conditions}
\end{align}

The realignment conditions in Eq.~\ref{eq:maxconds} then follow
from these partial-transpose conditions. In the index convention
used here, the realignment Gram matrices are obtained from the
partial-transpose Gram matrices by a partial trace over one of the
two input indices that label the rows. For instance, the rows of
$P_1^{T_3}$ are labelled $(K,i,k)$; tracing over $k$ leaves the rows
$(K,i)$ of $P_1^{R_1}$ and gives
\begin{equation}
\operatorname{Tr}_{k}\!\left[
P_1^{T_3}P_1^{T_3\dagger}
\right]
=d\,\mathbb I_{d^2},
\end{equation}
whenever
$P_1^{T_3}P_1^{T_3\dagger}=\mathbb I_{d^3}$.
This is precisely the required realignment condition for
$P_1^{R_1}$. The other realignment conditions follow analogously.

The corresponding conditions for the bipartitions $2|13$ and
$3|12$ are obtained by permuting the output labels. Specifically,
for $2|13$, one replaces $K$ by $L$ and $(L,M)$ by $(K,M)$,
whereas for $3|12$, one replaces $K$ by $M$ and $(L,M)$ by
$(K,L)$. We can therefore state the following characterization.

\begin{theorem}\label{thm:characterization}
For a permutation operator $P$, the entangling power
$e_p(U_{1|23})$ is maximal, i.e., equal to $1$, if and only if
(i) $K_{ijk}$ is bijective in each index when the other two
are fixed, and (ii) for each fixed value of $i$, $j$, or $k$,
the map from the remaining two indices to $(L_{ijk},M_{ijk})$
is bijective onto $\{0,\ldots,d-1\}^2$.

The characterizations for $e_p(U_{2|13})=1$ and
$e_p(U_{3|12})=1$ follow, respectively, by replacing
$K\to L$, $(L,M)\to(K,M)$ and $K\to M$,
$(L,M)\to(K,L)$.
\end{theorem}

The theorem shows that the permutation labels need not distinguish
all input pairs independently through a single output coordinate.
Rather, the distinction is achieved jointly by the output labels.
For example, $K_{ijk}$ distinguishes the value of $i$ at fixed
$(j,k)$, whereas the pair $(L_{ijk},M_{ijk})$ distinguishes all
$d^2$ possible pairs $(j,k)$ at fixed $i$. This distinction is
important because a single output coordinate has only $d$
possible values, while the pair $(L,M)$ has $d^2$ possible values.
We have verified this characterization exhaustively for all
$8!$ three-qubit permutations and all $11232$ linear qutrit
permutations. In both cases, the permutations attaining maximal
entangling power in a given bipartition coincide exactly with
those satisfying the conditions of Theorem~\ref{thm:characterization}.

We now turn to the question of whether maximal entangling power
can be achieved simultaneously in more than one bipartition.

\begin{theorem}\label{thm:qubits}
For three qubits ($d=2$), no permutation operator has maximal
entangling power in more than one bipartition. In particular,
there is no three-qubit permutation operator whose entangling
power is simultaneously maximal in all three bipartitions.
\end{theorem}

\begin{proof}
According to Theorem~\ref{thm:characterization}, maximal
entangling power in the bipartition $1|23$ requires $K_{ijk}$
to be bijective in each of its three indices when the other
two are fixed. For binary variables, bijectivity in $i$ implies
that
\begin{equation}
K_{ijk}=i\oplus g(j,k),
\end{equation}
where $\oplus$ denotes addition modulo two. Imposing
bijectivity in $j$ subsequently gives
\begin{equation}
g(j,k)=j\oplus h(k),
\end{equation}
and bijectivity in $k$ requires
\begin{equation}
h(k)=k\oplus c_K.
\end{equation}
Consequently,
\begin{equation}
K_{ijk}=i\oplus j\oplus k\oplus c_K.
\end{equation}

Suppose that a second bipartition, say $2|13$, also has maximal
entangling power. The same argument then requires
\begin{equation}
L_{ijk}=i\oplus j\oplus k\oplus c_L.
\end{equation}
It follows that
\begin{equation}
K_{ijk}\oplus L_{ijk}=c_K\oplus c_L,
\end{equation}
which is independent of $(i,j,k)$. Thus, $K$ and $L$ cannot
vary independently. Since $M$ can take only two possible values,
the output triple $(K,L,M)$ can assume at most four distinct
values. This contradicts the bijectivity of the permutation
$(i,j,k)\mapsto(K,L,M)$, which requires eight distinct output
triples. Hence, maximal entangling power cannot occur in two
different bipartitions.
\end{proof}

The exhaustive enumeration of all $8!=40320$ three-qubit
permutation operators is consistent with this result. For each
fixed bipartition, exactly $48$ permutations attain maximal
entangling power, and no permutation attains maximal entangling
power in two or more bipartitions. Furthermore, the largest
value of $\min_i e_p(U_{i|jk})$ is $5/6$, attained by $144$
permutations.

We next establish a connection between simultaneous maximal
entangling power and orthogonal arrays, which allows the problem
to be studied using results from combinatorial design theory.

\begin{theorem}\label{thm:main}
The entangling power of a permutation operator is simultaneously
maximal in all three bipartitions if and only if the set of
six-coordinate words
\begin{equation}
\left\{
(K_{ijk},L_{ijk},M_{ijk},i,j,k)
\right\}
\end{equation}
forms an orthogonal array
$\mathrm{OA}(d^3,6,d,3)$ of strength three and index one
\cite{Rao1947,Bush1952,HedayatSloaneStufken1999}.
Equivalently, the corresponding operator is unitary across
all ten bipartitions of its six legs into two groups of three,
and the associated six-qudit state is absolutely maximally
entangled \cite{Scott2004,Helwig2012,Goyeneche2015}.

No such permutation operator exists for $d=2,3$ and $d=6$.
Such operators do exist for $d=4,5,7$ and, more generally, for
every prime-power dimension $d\geq4$.
\end{theorem}

\begin{proof}
According to Eq.~\ref{eq:maxconds}, simultaneous maximality
in all three bipartitions requires the nine partial-transpose
operators $P_i^{T_j}$, with $i,j=1,2,3$, to be unitary.
These conditions correspond to the nine bipartitions of the
six coordinates into two triples, where one triple contains
one output coordinate and two input coordinates. The remaining
bipartition, consisting of all three output coordinates against
all three input coordinates, is automatically unitary because
$P$ is a permutation operator.

Each reshuffled operator is a square $d^3\times d^3$ binary
matrix containing exactly $d^3$ nonzero entries. Such a matrix
is unitary if and only if every row and every column contains
exactly one nonzero entry, i.e., if and only if it is a
permutation matrix. Consequently, unitarity across the ten
bipartitions is equivalent to requiring that the restriction
of the six-coordinate words to any three coordinates is a
bijection onto $\{0,\ldots,d-1\}^3$. This is precisely the
defining property of
$\mathrm{OA}(d^3,6,d,3)$ with index one.

Conversely, an orthogonal array with these parameters guarantees
that all ten three-versus-three bipartitions define unitary
reshufflings. In particular, the nine partial-transpose
conditions are satisfied. The realignment Gram matrices are
then obtained by partial traces of the corresponding
partial-transpose Gram matrices and therefore attain their
minimum values as well. Hence, the entangling power is maximal
in all three bipartitions.

The orthogonal-array formulation also allows us to establish
restrictions on the possible local dimensions. To this end,
fix a value $K=a$. The $d^2$ words with this fixed value form
an orthogonal array of strength two with five columns,
$(L,M,i,j,k)$, in which every pair of columns contains each of
the $d^2$ possible pairs of symbols exactly once.

Let $Z_{c,s}\in\mathbb R^{d^2}$ denote the indicator vector
of the rows in which column $c$ takes the value $s$, and define
\begin{equation}
w_{c,s}=Z_{c,s}-\frac{1}{d}\mathbf 1.
\end{equation}
By construction, $w_{c,s}$ is orthogonal to the all-ones vector.
Furthermore, for two distinct columns $c\neq c'$, the
strength-two property gives
\begin{equation}
\langle Z_{c,s},Z_{c',s'}\rangle=1,
\end{equation}
which implies
\begin{equation}
\langle w_{c,s},w_{c',s'}\rangle=0.
\end{equation}
For each fixed column $c$, $\sum_s w_{c,s}=0$ and
$\langle w_{c,s},w_{c,s'}\rangle=d\,\delta_{ss'}-1$; this Gram
matrix has rank $d-1$, so the vectors $w_{c,s}$ span a subspace
of dimension $d-1$. Since the subspaces associated with
different columns are mutually orthogonal and are also
orthogonal to the all-ones vector, the ambient space must
satisfy
\begin{equation}
d^2\geq 1+5(d-1).
\end{equation}
This is the Rao bound for an orthogonal array of strength two
\cite{Rao1947,HedayatSloaneStufken1999}. Rearranging, we obtain
\begin{equation}
(d-1)(d-4)\geq0,
\end{equation}
which excludes $d=2$ and $d=3$.

For $d=6$, an orthogonal array of strength two with five
columns and $d^2$ rows would imply the existence of three
mutually orthogonal Latin squares of order six. However,
even two mutually orthogonal Latin squares of order six
do not exist~\cite{Tarry1900,Bose1960,Colbourn2007}.
Thus, $d=6$ is also excluded.

The existence results follow from classical constructions
of maximum-distance-separable (MDS) codes. In particular,
an MDS code with parameters $[6,3,4]_d$ has $d^3$ codewords,
and any three coordinates uniquely determine a codeword.
Consequently, its codewords form an
$\mathrm{OA}(d^3,6,d,3)$ of index one. Such a code exists
for $d=4$ through the corresponding even-field MDS
construction~\cite{ConwaySloane1988,MacWilliamsSloane1977},
while for prime powers $d\geq5$, extended Reed--Solomon
codes of length $d+1$, punctured to six coordinates, provide the
required construction \cite{ReedSolomon1960}. These constructions
establish
the existence of permutation operators with simultaneously
maximal entangling power in all three bipartitions for
every prime-power dimension $d\geq4$.
\end{proof}

The nonexistence statements of Theorem~\ref{thm:main} concern
permutation operators only: six-qubit AME states exist, but they
are not permutation tensors.
For the non-prime-power dimensions $d\geq10$, the argument above does
not decide whether such permutation operators exist.

For completeness, we also examined the linear qutrit
permutations of the form
$\ket{x}\mapsto\ket{Mx\bmod 3}$. Among the $11232$
such permutations, $1152$ attain maximal entangling power
in each individual bipartition, while $96$ attain maximal
entangling power in each fixed pair of bipartitions.
However, none attains maximal entangling power in all
three bipartitions, in agreement with
Theorem~\ref{thm:main}. The largest value of
$\min_i e_p(U_{i|jk})$ is $19/20$, attained by $384$
permutations. One example is
\begin{equation}
P\ket{ijk}
=
\ket{(i+k)\,(i+j)\,(j+k)},
\end{equation}
where all additions are performed modulo three.
These results show that simultaneous maximal entangling power
is not a universal property of tripartite permutation operators.
Rather, its existence is governed by the underlying combinatorial
structure of the permutation. In particular, the orthogonal-array
formulation provides a direct route from multipartite entanglement
to classical combinatorial designs and error-correcting codes.
\section{Triunitary circuites and its entangling powers}
Triunitary quantum circuits are a generalization of dual-unitary circuits \cite{bertini2019entanglement}, 
where the local gate remains unitary along three distinct spacetime directions. 
They are constructed from three-qubit gates arranged on a triangular spacetime 
lattice and possess a sixfold rotational symmetry \cite{jonay2021triunitary}.
Consider a three-qubit gate $U$ with input indices $(i,j,k)$ and output 
indices $(l,m,n)$. The rotated tensors are defined as
\begin{equation}
U^{lmn}_{ijk}
=
\widetilde{U}^{mni}_{ljk}
=
\breve{U}^{nkj}_{mli}.
\end{equation}The gate is called triunitary if
\begin{equation}
UU^\dagger
=
\widetilde{U}\widetilde{U}^\dagger
=
\breve{U}\breve{U}^\dagger
=
\mathbb{I}.
\end{equation}

 A pictorial representation of the triunitary is shown in the Fig.~[\ref{triunitary_conditions_fig}].%
Thus, the same tensor acts as a unitary operator for three different choices 
of input and output legs. For a three-qudit gate $U$ of local dimension $d$ the entangling power of the bipartition $i|jk$ is Eq.[\ref{eq:normalized_ep_explicit}] with the three partial transposes $U_i^{T_j}$ and the three realignments $U_i^{R_j}$ of the cut. For a triunitary gate eight of the $18$ traces in Eq.~\ref{eq:normalized_ep_explicit} do not depend on the gate:
\begin{align}
\trT{1}{2}&=\trT{3}{2}=d^3,
\label{eq:const_T}\\
\trR{i}{j}&=d^4,\quad
(i,j)\in\mathcal{S},
\label{eq:const_R}
\end{align}
where $
\mathcal{S}=\{(1,1),(1,2),(2,1),(2,3),(3,2),(3,3)\},
$
and the other ten are not constant (proof in Appendix~\ref{app:ep_proof}).
Inserting Eqs.~\ref{eq:const_T} and \ref{eq:const_R}
into Eq.~\ref{eq:normalized_ep_explicit} gives the entangling powers
for the three bipartitions of a triunitary gate:
\begin{widetext}
    \begin{align}
e_p(U_{1|23})
&=\frac{(d+1)^2}{(d-1)(d+2)}\Bigg[1-\frac{1}{d^3(d+1)^3}\Bigg(
d^3(d^2+3d+1)+\trT{1}{1}
\nonumber\\[-2pt]
&\phantom{{}=\frac{(d+1)^2}{(d-1)(d+2)}\Bigg[1-\frac{1}{d^3(d+1)^3}\Bigg(}
+\trT{1}{3}+\trR{1}{3}
\Bigg)\Bigg],
\label{eq:ep1}\\[5pt]
e_p(U_{2|13})
&=\frac{(d+1)^2}{(d-1)(d+2)}\Bigg[1-\frac{1}{d^3(d+1)^3}\Bigg(
d^4(d+3)+\trT{2}{1}+\trT{2}{2}
\nonumber\\[-2pt]
&\phantom{{}=\frac{(d+1)^2}{(d-1)(d+2)}\Bigg[1-\frac{1}{d^3(d+1)^3}\Bigg(}
+\trT{2}{3}+\trR{2}{2}
\Bigg)\Bigg],
\label{eq:ep2}\\[5pt]
e_p(U_{3|12})
&=\frac{(d+1)^2}{(d-1)(d+2)}\Bigg[1-\frac{1}{d^3(d+1)^3}\Bigg(
d^3(d^2+3d+1)+\trT{3}{1}
\nonumber\\[-2pt]
&\phantom{{}=\frac{(d+1)^2}{(d-1)(d+2)}\Bigg[1-\frac{1}{d^3(d+1)^3}\Bigg(}
+\trT{3}{3}+\trR{3}{1}
\Bigg)\Bigg].
\label{eq:ep3}
\end{align}
\begin{figure}[h]
   
    \centering
    \includegraphics[width=0.6\linewidth]{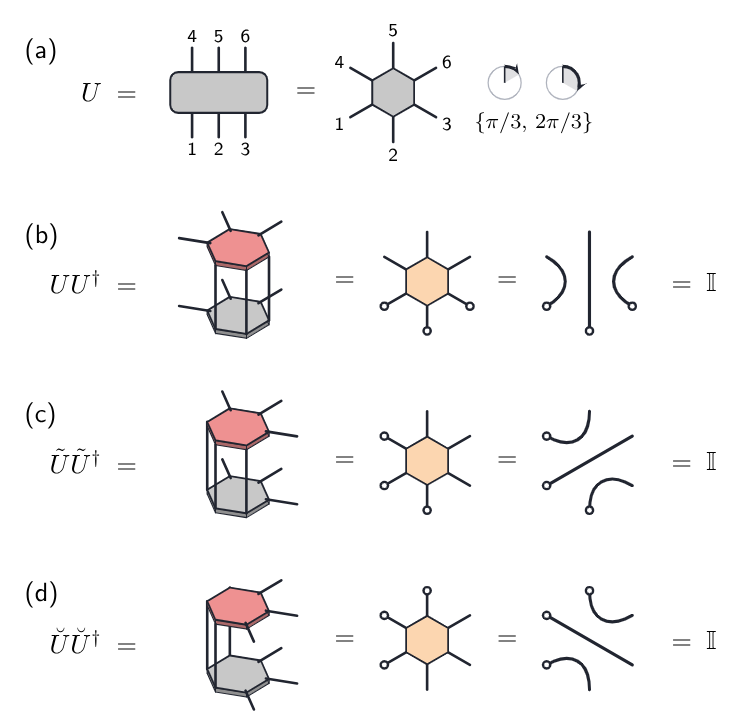}
    \caption{(a) A three-qubit gate $U$, which is conventionally represented by a rectangular box, can instead be drawn as a hexagon to make rotations of the diagram more convenient. The six legs are numbered from 1 to 6. (b) A graphical representation of the unitarity of $U$. The red  hexagon denotes $U^{*}$, while the orange hexagon denotes $U\otimes U^{*}$ in the folded representation, with each leg implicitly carrying a double line. Contracting each pair of open circles gives the identity operator. (c) The unitarity condition for $\widetilde{U}$ and $\widetilde{U}^{*}$. Choosing any three consecutive input legs still produces a unitary operator.}
     \label{triunitary_conditions_fig}
\end{figure}
\end{widetext}

\providecommand{\ket}[1]{\lvert #1\rangle}
\providecommand{\bra}[1]{\langle #1\rvert}

\section{Tri unitary circuits  and its Ergodic Hierarchy}
\label{hierarchy}
Quantum circuits provide a natural framework for studying the interplay
between local unitary dynamics, entanglement generation, and many-body
ergodicity. In particular, imposing unitarity under different
rearrangements of tensor indices leads to a hierarchy of multiunitary
structures, with dual-unitary circuits providing the simplest
nontrivial example. These structures connect properties of local
quantum gates to the propagation of correlations and the emergence of
different forms of quantum ergodic behavior
\cite{Bertini2019,Aravinda2021,PhysRevResearch.3.043046}.
\subsection{Correlation and Ergodic Hierarchy}

Two-point correlation functions provide a useful way to investigate how quantum information propagates through an interacting many-body system. They describe how a local perturbation or observable at one site becomes correlated with an observable at another site as the system evolves. For a tri-unitary circuit, we consider the infinite-temperature two-point correlation function between two traceless single-site operators \(a\) and \(b\), initially located at sites \(0\) and \(x\), respectively. It is defined as
\begin{equation}
C^{ab}(x,t)=\frac{1}{2^L}
\operatorname{Tr}\left[a_0(t)b_x(0)\right],
\label{eq:correlation}
\end{equation}
where \(L\) is the number of sites, \(a_0(t)\) denotes the Heisenberg evolution of the operator \(a\), and \(b_x(0)\) is the operator \(b\) at the initial time. This correlation function measures how strongly the time-evolved operator at site \(0\) is correlated with the initial operator at site \(x\).

The distinctive feature of tri-unitary circuits is that their three directions of unitarity impose additional constraints on the propagation of these correlations. In particular, the two-point correlation function vanishes for generic spacetime separations and can remain nonzero only along three special directions: the two edges of the light cone, \(x=\pm vt\), and the stationary line, \(x=0\), where \(v\) is the propagation velocity. Thus, in addition to the left- and right-moving correlations familiar from dual-unitary circuits, tri-unitary dynamics support correlations that remain localized at their initial spatial position.

The dynamics of correlations in triunitary circuits are governed by three 
quantum channels $M_{-}$, $M_{0}$, and $M_{+}$, defined by

\begin{equation}
M_{-}(a)
=
\frac{1}{4}
\mathrm{Tr}_{2,3}
\left[
U^\dagger
\left(
\mathbb{I}\otimes\mathbb{I}\otimes a
\right)
U
\right],
\end{equation}

\begin{equation}
M_{0}(a)
=
\frac{1}{4}
\mathrm{Tr}_{1,3}
\left[
U^\dagger
\left(
\mathbb{I}\otimes a \otimes\mathbb{I}
\right)
U
\right],
\end{equation}

\begin{equation}
M_{+}(a)
=
\frac{1}{4}
\mathrm{Tr}_{1,2}
\left[
U^\dagger
\left(
a\otimes\mathbb{I}\otimes\mathbb{I}
\right)
U
\right].
\end{equation}
As shown in Equations (Fig.~[\ref{triunitary_conditions_fig}] and Fig.~[\ref{fig:tri:2}]), the 
correlations vanish along the three characteristic directions. These 
directions correspond to the left-moving, stationary, and right-moving 
channels through which operators and correlations propagate in the 
circuit.
\begin{widetext}

\begin{figure}[h]
    \centering
    \includegraphics[width=1\linewidth]{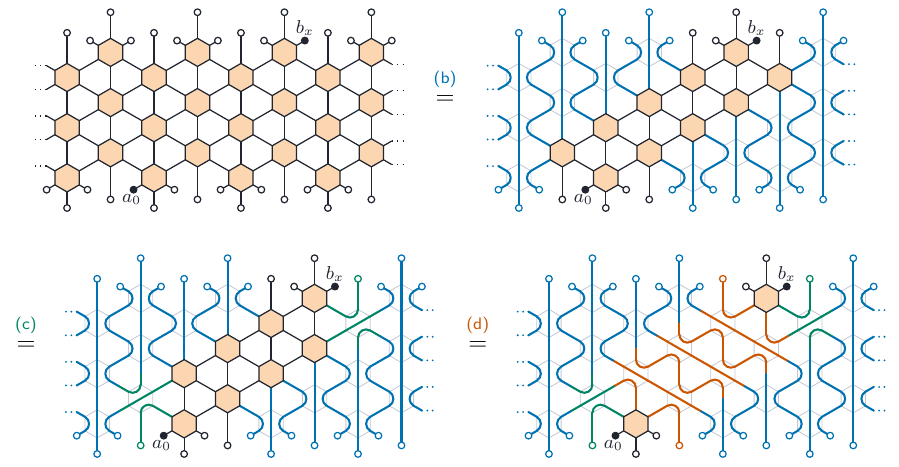}
 \caption{Infinite-temperature correlation function of two single-site operators, $a_0$ and $b_x$ (black dots), that do not lie on one of the lines $x=0$ and $x=\pm vt$.
Hexagons are gates, circles close a leg with the identity, and dots mean that the network continues.
The label of each equality is the panel of Fig.~\ref{triunitary_conditions_fig} whose condition is used.
A gate that cancels is replaced by the line diagram of that condition, drawn in blue for (b), green for (c), and orange for (d), and a line that ends on a circle acts as a circle at its other end.
In the first step, 14 gates are removed with $UU^\dagger=\mathbb I$, which leaves a strip of ten gates.
In the second, the two gates at the ends of the strip are removed with $\tilde U\tilde U^\dagger=\mathbb I$.
In the third, the six gates that do not carry an operator are removed with $\breve U\breve U^\dagger=\mathbb I$.
The gates that carry $a_0$ and $b_x$ are then disconnected, so the correlation function factorizes into the product of the normalized traces, $\mathrm{tr}(a)\,\mathrm{tr}(b)/d^2$, and vanishes for traceless operators.}
 
\end{figure}

\begin{figure}[h]
    \centering
    \includegraphics[width=1\linewidth]{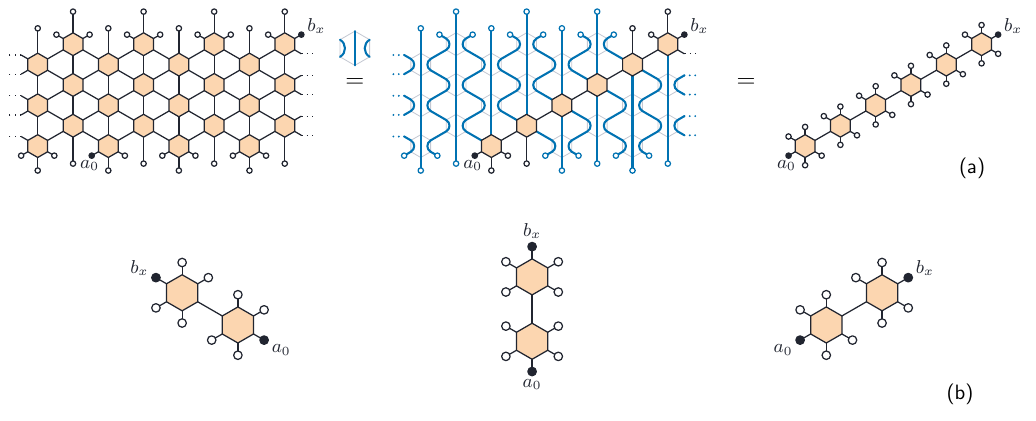}
 
      \caption{Infinite-temperature correlation function of two single-site operators, $a_0$ and $b_x$ (black dots), on one of the lines $x=0$ and $x=\pm vt$.
Hexagons are gates, circles close a leg with the identity, and dots mean that the network continues.
(a)~Every gate off the chain of gates that joins the operators is removed with $UU^\dagger=\mathbb I$ (Fig.~\ref{triunitary_conditions_fig}(b)) and replaced by its line diagram, drawn in blue and shown above the first equality; a line that ends on a circle acts as a circle at its other end.
What remains is a chain of six gates, which is the sixth power of the channel $M_-$.
(b)~The same reduction, with the three unitarity conditions of Fig.~\ref{triunitary_conditions_fig}, leaves a chain of two gates for operators two gates apart along each of the three lines: from left to right, the square of $M_+$, $M_0$, and $M_-$.}
    \label{fig:tri:2}
\end{figure}
    
\end{widetext}

We classify the dynamical behavior of triunitary permutation gates by examining the spectra of the three matrices $M_0$, $M_+$, and $M_-$. Let their eigenvalues be denoted by $\lambda^{(0)}_k$, $\lambda^{(+)}_k$, and $\lambda^{(-)}_k$, respectively, where $k=1,\dots,d^2-1$. We order these eigenvalues according to their moduli:
\begin{equation*}
  |\lambda^{(\mu)}_{1}| \le |\lambda^{(\mu)}_{2}| 
  \le \cdots \le |\lambda^{(\mu)}_{d^2-1}|,
  \qquad \mu \in \{0,+,-\}.
\end{equation*}
The resulting $3(d^2-1)$ nontrivial eigenvalues provide a spectral characterization of the dynamics. Based on these eigenvalues, we distinguish five classes:

\begin{enumerate}
  \item \emph{Noninteracting.}
  All nontrivial eigenvalues are equal to one,
  $\lambda^{(\mu)}_k=1$ for every $\mu\in\{0,+,-\}$ and
  $k=1,\dots,d^2-1$.
  Thus, every nontrivial mode is preserved under the channel evolution, and correlations do not decay.

  \item \emph{Nonergodic interacting.}
  At least one nontrivial eigenvalue is equal to one, while at least one of the others differs from one.
  In this case, the dynamics is interacting, but some modes remain unchanged under repeated channel evolution. These persistent modes prevent the complete relaxation of correlations.

  \item \emph{Ergodic nonmixing.}
  None of the nontrivial eigenvalues is equal to one, but at least one has unit modulus,
  $|\lambda^{(\mu)}_k|=1$.
  Such modes do not decay under repeated channel evolution and can retain persistent oscillations. Hence, the dynamics satisfies the spectral criterion for ergodicity, but not for mixing.

  \item \emph{Mixing.}
  All nontrivial eigenvalues lie strictly inside the unit circle,
  $|\lambda^{(\mu)}_k|<1$, with at least one eigenvalue being nonzero.
  Consequently, all nontrivial modes decay under repeated channel evolution, with the decay governed by their eigenvalue moduli. This is the spectral signature of mixing.

  \item \emph{Bernoulli.}
  All nontrivial eigenvalues vanish,
  $\lambda^{(\mu)}_k=0$ for every $\mu\in\{0,+,-\}$ and
  $k=1,\dots,d^2-1$.
  In this case, every nontrivial eigenmode is annihilated after a single application of the channel. This represents the strongest form of mixing in the hierarchy considered here.
\end{enumerate}
These classes can be arranged according to the increasing strength of relaxation:
\begin{multline*}
  \text{Noninteracting} \prec \text{Nonergodic interacting}\\
  \prec \text{Ergodic nonmixing} \prec \text{Mixing}\\
  \prec \text{Bernoulli}.
\end{multline*}
Here, $\prec$ indicates the ordering of the classes by their spectral properties and the extent to which nontrivial correlations decay. The five classes are mutually exclusive; the ordering should therefore be understood as a hierarchy of dynamical behavior rather than a set of inclusions.

For understanding the hierarchy we have to represent the  channels in a general form which is not a function of the operator a ,We can express the channels into the more compactable form by the following mathematics.

An interesting direction is to examine how these relationships manifest in different models of quantum dynamics

\begin{widetext}
    \begin{equation}
\begin{aligned}
q\,\langle \alpha | M_{0}(\rho) | \beta \rangle
&= \sum_{jk}
\langle j\alpha k | U^{\dagger} | \ell m n \rangle
\langle \ell m n |
(\mathbb{I}\otimes\rho\otimes\mathbb{I})
| \ell' m' n' \rangle
\langle \ell' m' n' | U | j\beta k \rangle
\\
&= \sum_{jk}
\langle j\alpha k | U^{\dagger} | \ell m n \rangle
\langle \ell' m' n' | U | j\beta k \rangle
\langle mm'|\rho\rangle
\\
&= \sum
\langle \alpha m |
(U^{\dagger})^{R_{2}}_{2}
|jkmn\rangle
\langle jkmn |
(U^{\dagger})^{R_{2}T}_{2}
|\mu\beta\rangle
\langle mm'|\rho\rangle
\\
&= \sum
\langle\alpha\beta|
\left[
(U^{\dagger})^{R_{2}}_{2}
(U^{T})^{R_{2}T}_{2}
\right]^{r}
|mm'\rangle
\langle mm'|\rho\rangle .
\end{aligned}
\end{equation}

Similarly we can do the other  two channels also then
\begin{align}
M_{0}
&=
\frac{1}{d^{2}}
\Bigg[
\left(U^{\dagger}\right)^{R_{2}}_{2}
\left(U^{T}\right)^{R_{2}T}_{2}
\Bigg]^{r},
\label{eq:M0}
\\[1ex]
M_{+}
&=
\frac{1}{d^{2}}
\Bigg[
\left(U^{\dagger}\right)^{R_{1}}_{3}
\left(U^{T}\right)^{R_{1}T}_{3}
\Bigg]^{r},
\label{eq:Mplus}
\\[1ex]
M_{-}
&=
\frac{1}{d^{2}}
\Bigg[
\left(U^{\dagger}\right)^{R_{3}}_{1}
\left(U^{T}\right)^{R_{3}T}_{1}
\Bigg]^{r}.
\label{eq:Mminus}
\end{align}

\end{widetext}

\subsection{Permutation Tri unitaries}
We exhaustively examined all $8!=40320$ permutation matrices of order $8\times 8$ and identified $776$ operators satisfying the triunitarity conditions. For each triunitary permutation operator, the three channel matrices $M_0$, $M_+$, and $M_-$ were constructed, and the corresponding dynamics were classified according to the nontrivial eigenvalue spectra of these channels. Among the $776$ triunitary permutation operators, only one was classified as noninteracting. The nonergodic interacting class comprises $583$ operators , forming the largest class in the hierarchy. Furthermore, $96$ operators  were classified as ergodic nonmixing, while $64$ operators  exhibit mixing dynamics. The remaining $32$ operators  belong to the Bernoulli class, characterized by the vanishing of all nontrivial eigenvalues of the three channel matrices. These results demonstrate that the nonergodic interacting regime dominates the triunitary permutation ensemble, whereas only a relatively small fraction of operators exhibit mixing or Bernoulli dynamics.

For the Bernoulli operators we find that each of the channel matrices $M_0$, $M_+$ and $M_-$ of Eqs.~\ref{eq:M0}--\ref{eq:Mminus} has the eigenvalues $\{1,0,0,0\}$ (for qubits; $\{1,0,\dots,0\}$ for general $d$). This requires that the realigned matrices $U_3^{R_1}$, $U_1^{R_3}$ and $U_2^{R_2}$ satisfy the unitarity-type condition $U_i^{R_j}U_i^{R_j\dagger}=d\,\mathbb I_{d^2}$ simultaneously. It does not follow, however, that a Bernoulli operator has maximal entangling power in all three bipartitions. The entangling power, Eq.[~\ref{eq:normalized_ep_explicit}], contains besides the realigned terms $\mathrm{Tr}[(U_i^{R_j}U_i^{R_j\dagger})^2]$ also the transposition terms $\mathrm{Tr}[(U_i^{T_j}U_i^{T_j\dagger})^2]$. Conversely, maximal entangling power in all three bipartitions does imply the Bernoulli property.

\begin{proposition}
Let \(U\) be a triunitary operator with matrix elements
\(U^{ijk}_{lmn}\), and let \(G_0,G_+,G_-\) denote the matrices
appearing inside the reshuffling operation in Eqs.~\ref{eq:M0},
\ref{eq:Mplus}, and \ref{eq:Mminus}, respectively. Define
\[
M_\mu=\frac{1}{d^2}G_\mu^r,\qquad \mu=0,+,-,
\]

Then
\[
M_\mu=|\Phi^+\rangle\langle\Phi^+|,
\qquad \mu=0,+,-,
\]
if and only if
\[
U_3^{R_1}U_3^{R_1\dagger}
=
U_1^{R_3}U_1^{R_3\dagger}
=
U_2^{R_2}U_2^{R_2\dagger}
=dI_{d^2},
\]
where
\[
|\Phi^+\rangle
=\frac{1}{\sqrt d}\sum_{a=0}^{d-1}|aa\rangle.
\]
Consequently, each \(M_\mu\) has spectrum
\[
\operatorname{spec}(M_\mu)=\{1,0,\ldots,0\}.
\]

\end{proposition}

\begin{proof}
We first establish the relation between the matrices \(G_\mu\) and
the corresponding realigned Gram matrices. Introduce
\[
A_+=U_1^{R_3},\qquad
A_0=U_2^{R_2},\qquad
A_-=U_3^{R_1}.
\]
Their row indices are, respectively, \((i,n)\), \((j,m)\), and
\((k,l)\), with the remaining four indices forming the column
indices. In particular, writing \(c=(i,k,l,n)\), we have
\[
(A_0)_{(j,m),c}=U^{ijk}_{lmn}.
\]
Consequently,
\[
\begin{aligned}
(A_0A_0^\dagger)_{(j,m),(j',m')}
&=\sum_{i,k,l,n}
U^{ijk}_{lmn}
\big(U^{ij'k}_{lm'n}\big)^*.
\end{aligned}
\]
On the other hand, the matrix elements of \(G_0\) are
\[
(G_0)_{(m,j),(m',j')}
=
\sum_{i,k,l,n}
\big(U^{ijk}_{lmn}\big)^*
U^{ij'k}_{lm'n}.
\]
Thus, up to the ordering of the row indices, \(G_0\) is the
complex conjugate of \(A_0A_0^\dagger\). It follows that
\[
G_0=dI_{d^2}
\quad\Longleftrightarrow\quad
A_0A_0^\dagger=dI_{d^2}.
\]
Analogously, the corresponding index contractions for \(G_+\)
and \(G_-\) yield
\[
\begin{aligned}
G_+=dI_{d^2}
&\quad\Longleftrightarrow\quad
A_+A_+^\dagger=dI_{d^2},\\
G_-=dI_{d^2}
&\quad\Longleftrightarrow\quad
A_-A_-^\dagger=dI_{d^2}.
\end{aligned}
\]
Therefore, the three conditions \(G_\mu=dI_{d^2}\) are
equivalent to
\[
U_3^{R_1}U_3^{R_1\dagger}
=
U_1^{R_3}U_1^{R_3\dagger}
=
U_2^{R_2}U_2^{R_2\dagger}
=dI_{d^2}.
\]

Using the definition of reshuffling, we obtain
\[
\begin{aligned}
(M_\mu)_{(aa'),(bb')}
&=\frac{1}{d^2}(G_\mu)_{(ab),(a'b')}\\
&=\frac{1}{d}\delta_{aa'}\delta_{bb'},
\end{aligned}
\]
whenever \(G_\mu=dI_{d^2}\). Since
\[
\langle aa'|\Phi^+\rangle
\langle\Phi^+|bb'\rangle
=\frac{1}{d}\delta_{aa'}\delta_{bb'},
\]
we conclude that
\[
M_\mu=|\Phi^+\rangle\langle\Phi^+|.
\]
Conversely, if \(M_\mu=|\Phi^+\rangle\langle\Phi^+|\), then
\[
\begin{aligned}
(G_\mu)_{(ab),(a'b')}
&=d^2(M_\mu)_{(aa'),(bb')}\\
&=d\delta_{aa'}\delta_{bb'},
\end{aligned}
\]
which gives \(G_\mu=dI_{d^2}\). This proves the stated
equivalence.

It remains to establish the spectral characterization. For a
unitary \(U\), the maximally entangled state is both a right and
a left eigenvector of each \(M_\mu\), with eigenvalue one. To
see this explicitly for \(M_0\), we use
\[
(M_0)_{(aa'),(bb')}
=\frac{1}{d^2}(G_0)_{(ab),(a'b')}.
\]
The unitarity of \(U\) implies the contraction identities
\[
\begin{aligned}
\sum_b(G_0)_{(ab),(a'b)}
&=\sum_{i,j,k,l,n}
\big(U^{ijk}_{lan}\big)^*
U^{ijk}_{la'n}\\
&=d^2\delta_{aa'},
\end{aligned}
\]
and
\[
\begin{aligned}
\sum_a(G_0)_{(ab),(ab')}
&=\sum_{i,k,l,m,n}
\big(U^{ibk}_{lmn}\big)^*
U^{ib'k}_{lmn}\\
&=d^2\delta_{bb'}.
\end{aligned}
\]
The first equality in each case follows from the component
definition of \(G_0\), while the final equality follows from
the row and column orthogonality relations of \(U\),
respectively. These identities give
\[
M_0|\Phi^+\rangle=|\Phi^+\rangle,
\qquad
\langle\Phi^+|M_0=\langle\Phi^+|.
\]
The analogous contractions for \(G_+\) and \(G_-\) establish
the same relations for the other two matrices. Hence,
\[
M_\mu|\Phi^+\rangle=|\Phi^+\rangle,
\qquad
\langle\Phi^+|M_\mu=\langle\Phi^+|,
\qquad \mu=0,+,-.
\]
These relations follow from the unitarity of \(U\) alone.

Now suppose that \(M_\mu\) is diagonalizable and has spectrum
\[
\operatorname{spec}(M_\mu)=\{1,0,\ldots,0\}.
\]
Since the eigenvalue one is nondegenerate and all the remaining
eigenvalues vanish, \(M_\mu\) has rank one and can be written as
\[
M_\mu=|v\rangle\langle w|,
\qquad
\langle w|v\rangle=1.
\]
The right-eigenvector relation
\(M_\mu|\Phi^+\rangle=|\Phi^+\rangle\) implies that the range
of \(M_\mu\) is spanned by \(|\Phi^+\rangle\). Similarly, the
left-eigenvector relation
\(\langle\Phi^+|M_\mu=\langle\Phi^+|\) fixes its left
eigenvector. Therefore,
\[
M_\mu=|\Phi^+\rangle\langle\Phi^+|.
\]
This completes the proof.
\end{proof}

\subsection{JKI model}
\label{jonaymodel}

Motivated by the construction of Ref.~\cite{Jonay2021}, we consider a family of three-qubit operators built from a SWAP gate, controlled-phase gates, and single-qubit unitaries,
\begin{equation}
\begin{aligned}
U_{\mathrm{t.u.}}(\boldsymbol{\phi})
={}&(a_1\otimes a_2\otimes a_3)\,\mathrm{SWAP}_{13}\\
&\times\mathrm{CP}_{23}(\phi_2)\,(\mathbb I_1\otimes\mathbb I_2\otimes b_3)\\
&\times\mathrm{CP}_{13}(\phi_3)\,(b_1\otimes b_2\otimes\mathbb I_3)\\
&\times\mathrm{CP}_{12}(\phi_1)\,(c_1\otimes c_2\otimes c_3),
\end{aligned}
\label{eq:triunitary_model}
\end{equation}
where $a_i,b_i,c_i\in\mathrm{SU}(2)$ are arbitrary single-qubit unitaries and $\mathrm{SWAP}_{13}$ exchange qubits $1$ and $3$.
The controlled-phase gate is
\begin{equation}
\mathrm{CP}_{ij}(\phi)
=\exp\left[-\frac{i\phi}{4}(Z_i-\mathbb I_i)(Z_j-\mathbb I_j)\right],
\label{eq:controlled_phase}
\end{equation}
which multiplies the state $|11\rangle$ of qubits $i$ and $j$ by $e^{-i\phi}$.
The phases $\boldsymbol{\phi}=(\phi_1,\phi_2,\phi_3)$ are the interaction parameters.
For randomly chosen parameters we checked numerically that $U_{\mathrm{t.u.}}$ and its two reshuffled forms, $\widetilde U_{\mathrm{t.u.}}$ and $\breve U_{\mathrm{t.u.}}$, are unitary, so these operators are triunitary.

The upper bound on the entangling power derived below uses the structure of the gate when $b_1=b_3=\mathbb I$.
We therefore restrict the family in this way, so that the only single-qubit unitary between the controlled-phase gates acts on the middle qubit, and we call the restricted family the JKI model.
Everything that follows refers to this model.
It is not a statement about triunitary gates in general, as we discuss at the end of the subsection.
To go to a general local dimension $d$, we replace the controlled-phase gates by
\begin{equation}
\mathrm{CZ}_{ij}(\phi)
=\sum_{a,b=0}^{d-1}e^{-i\phi ab}\,|ab\rangle\langle ab|
\label{eq:qudit_CZ}
\end{equation}
and take $a_i,b_i,c_i$ to be $d$-dimensional unitaries.
The qubit case is recovered for $d=2$.
We focus on the bipartition $2|13$, which is associated with the channel $M_0$.

For a general triunitary operator, Eq.~\ref{eq:ep2} gives the entangling power of this bipartition in terms of four traces,
\begin{equation}
\begin{aligned}
e_p(U_{2|13})
={}&\frac{(d+1)^2}{(d-1)(d+2)}
\Bigg[
1-\frac{1}{d^3(d+1)^3}\\
&\qquad\times
\left(
d^4(d+3)+T'_1+T'_2+T'_3+R'_2
\right)
\Bigg],
\end{aligned}
\label{eq:ep2_jonay}
\end{equation}
with $T'_\alpha=\operatorname{Tr}\big[(U_2^{T_\alpha}U_2^{T_\alpha\dagger})^2\big]$ for $\alpha=1,2,3$ and $R'_2=\operatorname{Tr}\big[(U_2^{R_2}U_2^{R_2\dagger})^2\big]$.
The matrices $U_2^{T_1}$, $U_2^{T_2}$, and $U_2^{T_3}$ have the rows $(o_2,i_1,i_3)$, $(o_2,i_1,i_2)$, and $(o_2,i_2,i_3)$, the matrix $U_2^{R_2}$ has the rows $(o_2,i_2)$, and the remaining legs label the columns.
All other traces in Eq.~\ref{eq:normalized_ep_explicit} are fixed by triunitarity and sit in the constant $d^4(d+3)$.
Since the prefactor is positive, maximizing $e_p(U_{2|13})$ is the same as minimizing
\begin{equation}
\mathcal S_2=T'_1+T'_2+T'_3+R'_2 .
\label{eq:S_def}
\end{equation}

\paragraph*{A bound for the traces.}
Let $A$ be a matrix with $\operatorname{Tr}AA^\dagger=d^3$ and rank $r$, and let $\lambda_1,\ldots,\lambda_r$ be the nonzero eigenvalues of $AA^\dagger$.
The Cauchy--Schwarz inequality gives
\begin{equation}
\operatorname{Tr}\big[(AA^\dagger)^2\big]=\sum_{\ell=1}^{r}\lambda_\ell^2
\;\ge\;\frac{\big(\sum_{\ell=1}^{r}\lambda_\ell\big)^2}{r}
=\frac{d^6}{r},
\label{eq:CS}
\end{equation}
with equality if and only if all nonzero eigenvalues are equal.
Partial transposition and realignment only rearrange matrix elements, so $\operatorname{Tr}AA^\dagger=\operatorname{Tr}UU^\dagger=d^3$ for every matrix that occurs here.
The partial transposes have $d^3$ rows and the realignment has $d^2$ rows, so for every gate
\begin{equation}
T'_\alpha\ge d^3,\qquad R'_2\ge d^4 ,
\label{eq:general_min}
\end{equation}
and $R'_2=d^4$ if and only if $U_2^{R_2}U_2^{R_2\dagger}=d\,\mathbb I_{d^2}$, that is, if and only if $M_0$ is completely depolarizing.
These are the only bounds available for an arbitrary triunitary gate, and with them Eq.~\ref{eq:ep2_jonay} gives $e_p(U_{2|13})\le1$ (Appendix~\ref{app:ep_proof}).

\paragraph*{Structure of the JKI model.}
The outer unitaries $a_i$ and $c_i$ multiply each of the matrices $U_2^{T_\alpha}$ and $U_2^{R_2}$ from the left and from the right by unitary matrices.
They do not change $T'_\alpha$ or $R'_2$, and we set them to $\mathbb I$.
With $b_1=b_3=\mathbb I$ the SWAP produces two Kronecker deltas, and the controlled-phase gates are diagonal, so
\begin{equation}
\begin{aligned}
U^{o_1o_2o_3}_{i_1i_2i_3}
={}&\delta_{o_1i_3}\,\delta_{o_3i_1}\,(b_2)_{o_2i_2}\\
&\times e^{-i(\phi_1i_1i_2+\phi_3i_1i_3+\phi_2o_2i_3)} .
\end{aligned}
\label{eq:Jelements}
\end{equation}

First, $U_2^{T_1}$ has the rows $(o_2,i_1,i_3)$ and the columns $(o_1,o_3,i_2)$.
By Eq.~\ref{eq:Jelements} it is block diagonal.
For each pair $(i_1,i_3)$ the nonzero entries sit in the column $(o_1,o_3)=(i_3,i_1)$ and form the $d\times d$ block $e^{-i\phi_3i_1i_3}\,D(\phi_2i_3)\,b_2\,D(\phi_1i_1)$, where $D(\theta)=\mathrm{diag}(e^{-i\theta m})_{m=0}^{d-1}$.
Each block is a product of unitary matrices, so $U_2^{T_1}$ is unitary and
\begin{equation}
T'_1=\operatorname{Tr}\big[(U_2^{T_1}U_2^{T_1\dagger})^2\big]=d^3 .
\label{eq:T1_jonay}
\end{equation}

Second, $U_2^{T_2}$ has the columns $(o_1,o_3,i_3)$, and by Eq.~\ref{eq:Jelements} only the $d^2$ columns with $o_1=i_3$ can be nonzero.
The matrix $U_2^{T_3}$ has the columns $(o_1,o_3,i_1)$, and only the $d^2$ columns with $o_3=i_1$ can be nonzero.
Both matrices therefore have rank at most $d^2$, and Eq.~\ref{eq:CS} with $r=d^2$ gives
\begin{equation}
T'_2\ge d^4,\qquad T'_3\ge d^4 .
\label{eq:T23_jonay}
\end{equation}

Third, Eq.~\ref{eq:general_min} gives
\begin{equation}
R'_2\ge d^4 .
\label{eq:R2_jonay}
\end{equation}
This bound is not special to the JKI model, because $U_2^{R_2}$ has only $d^2$ rows for every gate.

Adding Eqs.~\ref{eq:T1_jonay}, \ref{eq:T23_jonay}, and \ref{eq:R2_jonay} gives
\begin{equation}
\mathcal S_2\ge d^3+3d^4 ,
\label{eq:Smin}
\end{equation}
and inserting this into Eq.~\ref{eq:ep2_jonay} we obtain, for every member of the JKI model,
\begin{equation}
\begin{aligned}
e_p(U_{2|13})
&\le
\frac{(d+1)^2}{(d-1)(d+2)}
\left[
1-\frac{d^4(d+3)+d^3+3d^4}
{d^3(d+1)^3}
\right]\\
&=
\frac{(d+1)^2}{(d-1)(d+2)}
\frac{d^4(d-1)(d+3)}
{d^3(d+1)^3}\\
&=
\frac{d(d+3)}{(d+1)(d+2)}\\
&=1-\frac{2}{(d+1)(d+2)}
\equiv e_p^{\max}.
\end{aligned}
\label{eq:epmax}
\end{equation}
The value is $5/6$ for qubits, $9/10$ for qutrits, $14/15$ for $d=4$, and $20/21$ for $d=5$, and it approaches unity for large $d$.

\subsection{Triunitary gates from the SU(8) decomposition}\label{sec:su8_tri}
The special unitary group $\mathrm{SU}(d)$ is the set of all $d \times d$ complex matrices that are unitary and have determinant equal to one. It is a real Lie group with dimension $d^2 - 1$. The associated Lie algebra, denoted by $\mathfrak{su}(d)$, is made up of all traceless and anti-Hermitian $d \times d$ matrices. The Lie bracket is defined as $-i[\cdot,\cdot]$, which is just $-i$ times the matrix commutator. For example, in the case of $\mathrm{SU}(4)$ (which corresponds to two-qubit systems), we can form a basis using tensor products of Pauli matrices such as $I$, $X$, $Y$, and $Z$.

A useful result from Cartan's theory tells us that any unitary matrix in $\mathrm{SU}(2^n)$ can be written using certain commuting subsets of $\mathfrak{su}(2^n)$ called Abelian subalgebras. For $n = 2$, this allows us to write any $U \in \mathrm{SU}(4)$ in the following form:

\begin{equation*}
U = (U_1 \otimes U_2)\, e^{-i(c_1 XX + c_2 YY + c_3 ZZ)}\, (U_3 \otimes U_4),
\end{equation*}

where $U_1, U_2, U_3, U_4 \in \mathrm{SU}(2)$ are single-qubit (local) unitary matrices, and $c_1, c_2, c_3$ are real coefficients. This method can be extended to any number of qubits. For example, for $n = 3$, any $U \in \mathrm{SU}(8)$ can be decomposed as:

\begin{equation}
U = K^{(1)} F^{(1)} K^{(2)} J K^{(3)} F^{(2)} K^{(4)},
\end{equation}

where the $K^{(i)}$ are local unitaries in $\mathrm{SU}(4) \otimes \mathrm{SU}(2)$, and $F^{(i)}$ and $J$ are exponentials of nonlocal operators. One possible form of $F^{(i)}$ is:
\begin{equation}
F^{(i)} = e^{-i(c_1^{(i)} XXZ + c_2^{(i)} YYZ + c_3^{(i)} ZZZ)},
\end{equation}

\begin{equation}
J = e^{-i(a_1 XXX + a_2 YYX + a_3 ZZX + a_4 IIX)}.
\end{equation}

where all $a_j$ and $c_k$ are real numbers. These parameters represent the nonlocal components of the unitary transformation. This recursive structure provides an efficient way to build any element of $\mathrm{SU}(2^n)$.

We keep the local blocks $K^{(i)}$ free and restrict the nonlocal part to the three-body rotation generated by $ZZZ$: we set $J=\id$ and $F^{(i)}=e^{-i s_i\frac{\pi}{4}ZZZ}$ with $s_i=\pm1$, and merge $K^{(2)}K^{(3)}$ into a single block $K_b$,
\begin{align}
U&=K_a\,F(s_1)\,K_b\,F(s_2)\,K_c,\label{eq:model}\\
F(s)&=e^{-is\frac{\pi}{4}Z_1Z_2Z_3}=\frac{\id-is\,Z_1Z_2Z_3}{\sqrt2}.\label{eq:F}
\end{align}
Each $K=\mathrm{SU}(4)_{13}\otimes\mathrm{SU}(2)_{2}$ acts with an $\mathrm{SU}(4)$ on qubits $1,3$ and an $\mathrm{SU}(2)$ on qubit $2$, so Eq.~\ref{eq:model} has $3\times18=54$ real parameters. Two observations motivate this choice. First, when the search is run in the full decomposition (with all generators of $F^{(i)}$ and $J$), about half of the nonlocal angles of the triunitary solutions come out as exact multiples of $\pi/4$. Second, $F(s)$ is then a Clifford gate: for a Pauli string $P$ one finds $F^\dagger PF=P$ if $P$ commutes with $ZZZ$ and $F^\dagger PF=\pm ZZZ\cdot P$ otherwise, so $F$ merely permutes Pauli strings. For a general angle $c$ it would give $\cos 2c\,P+i\sin 2c\,ZZZ\cdot P$, which mixes them; with the blocks kept fixed, shifting one angle away from $\pi/4$ by $0.05$--$0.5$ rad produced no triunitary solution in our searches.

Now we are discussing why the model becomes triunitary.
Triunitary conditions has a simple operator form. If $\sigma$ is any traceless operator on the last qubit, then (see Appendix~\ref{app:proofs})
\begin{equation}\label{eq:pauli_form}
\mathrm{Tr}_1\!\big[U(\id\otimes\id\otimes\sigma)U^\dagger\big]=0,\qquad
\mathrm{Tr}_1\!\big[U^\dagger(\id\otimes\id\otimes\sigma)U\big]=0
\end{equation}
is equivalent to $\Ut$ and $\Ub$ being unitary: an operator on qubit $3$, evolved forward or backward, never keeps a component that acts trivially on qubit $1$. For a Clifford gate this becomes a statement about Pauli strings: every single-qubit Pauli on qubit $3$ (and, equivalently, on qubit $1$) must be mapped to strings that touch the opposite outer qubit. In Eq.~\ref{eq:model} the factors $F$ spread a Pauli string over the three qubits without mixing, and the blocks $K$ decide on which qubits it ends up. The simplest choice that does the job is $K_a=K_c=\id$ and $K_b=H\otimes\id\otimes H$,
\begin{equation}\label{eq:U0}
U_0=F\,(H\otimes\id\otimes H)\,F=(H\otimes\id\otimes H)\,e^{-i\frac{\pi}{4}Z_2\,(X_1X_3+Z_1Z_3)} ,
\end{equation}
with $F\equiv F(+1)$. Using $F^\dagger PF=iZZZ\cdot P$ for anticommuting $P$ and $HXH=Z$, $HYH=-Y$, $HZH=X$, one finds for instance $U_0^\dagger X_1U_0=Y_1Z_2X_3$ (Table.~[\ref{tab:images}]). All outer-qubit Paulis are carried to strings that act on the opposite outer qubit, so Eq.~\ref{eq:pauli_form} holds and $U_0$ is triunitary (we find $\max|VV^\dagger-\id|=7\times10^{-16}$ for $V=U_0,\Ut_0,\Ub_0$). Since single-qubit gates on the six legs do not affect Eq.~\ref{eq:pauli_form}, $(u_1\otimes u_2\otimes u_3)\,U_0\,(w_1\otimes w_2\otimes w_3)$ is triunitary as well; it has the form of Eq.~\ref{eq:model} with $K_a$ and $K_c$ local, which gives an $18$-parameter family.

\begin{table}[b]
\caption{Action of $U_0$ on the single-qubit Paulis of the outer qubits (signs omitted); every image acts on the opposite outer qubit.}\label{tab:images}
\begin{ruledtabular}
\begin{tabular}{ccccccc}
$\sigma$ & $X_1$ & $Y_1$ & $Z_1$ & $X_3$ & $Y_3$ & $Z_3$\\
$U_0^\dagger\sigma U_0$ & $Y_1Z_2X_3$ & $Y_3$ & $Y_1Z_2Z_3$ & $X_1Z_2Y_3$ & $Y_1$ & $Z_1Z_2Y_3$\\
\end{tabular}
\end{ruledtabular}
\end{table}

\providecommand{\trT}[2]{\mathrm{Tr}[(U_{#1}^{T_{#2}}U_{#1}^{T_{#2}\dagger})^2]}
\providecommand{\trR}[2]{\mathrm{Tr}[(U_{#1}^{R_{#2}}U_{#1}^{R_{#2}\dagger})^2]}

\subsection{Relationship between the local-unitary Haar-averaged spectral radius and the entangling power}

In this subsection we relate the entangling power $e_p(U_{i|jk})$ of a triunitary gate to the spectral radius of the single-qudit channels of the circuit, averaged over local unitaries.
We first define the channel matrices $M_\mu$ and their nontrivial parts $\widetilde M_\mu$, and we compute the norm of $\widetilde M_\mu$ from a realignment of the gate (Proposition~\ref{prop:Mtilde_mu}).
The same norm enters the entangling power. Together with an inequality for partial transposes (Lemma~\ref{lem:PT}) this gives $1-e_p=\|\widetilde M_\mu\|^2/(d^2-1)+R_i$ with a nonnegative remainder $R_i$ (Proposition~\ref{prop:ep_Mtilde}).
We then show how local unitaries act on $\widetilde M_\mu$ (Lemma~\ref{lem:dressing}), average the spectral radius over them, and arrive at the relation between the averaged spectral radius and the entangling power (Proposition~\ref{prop:E_ep} and Eq.~\ref{eq:E_vs_ep}), which we compare with numerical data.

We write an operator $a$ as the vector $|a\rangle=\sum_{x,x'}a_{xx'}|x\rangle|x'\rangle$, with the inner product $\langle a|b\rangle=\mathrm{Tr}(a^\dagger b)$.
Then $M_\mu$ is a $d^2\times d^2$ matrix, the channel matrix, with elements
\begin{equation}\label{eq:M_elements}
\begin{aligned}
(M_+)_{(nn'),(ii')}&=\frac1{d^2}\sum_{j,k,l,m}\big(U^{ijk}_{lmn}\big)^*\,U^{i'jk}_{lmn'},\\
(M_0)_{(mm'),(jj')}&=\frac1{d^2}\sum_{i,k,l,n}\big(U^{ijk}_{lmn}\big)^*\,U^{ij'k}_{lm'n},\\
(M_-)_{(ll'),(kk')}&=\frac1{d^2}\sum_{i,j,m,n}\big(U^{ijk}_{lmn}\big)^*\,U^{ijk'}_{l'mn}.
\end{aligned}
\end{equation}
Let $|\Phi^+\rangle=d^{-1/2}\sum_{x=0}^{d-1}|x\rangle|x\rangle=d^{-1/2}|\mathbb I\rangle$ be the normalized vectorization of the identity operator, and let
\begin{equation}
\pi_\Phi=|\Phi^+\rangle\langle\Phi^+|
\end{equation}
be the projector onto it.
On a vectorized operator, $\pi_\Phi|a\rangle=d^{-1}\,\mathrm{Tr}(a)\,|\mathbb I\rangle$, so $\pi_\Phi$ is the matrix of the completely depolarizing channel $a\mapsto d^{-1}\mathrm{Tr}(a)\,\mathbb I$.
The nontrivial part of the channel matrix is
\begin{equation}\label{eq:Mtilde_def}
\widetilde M_\mu[U]=M_\mu[U]-\pi_\Phi,\qquad\mu=+,0,-.
\end{equation}
Proposition~\ref{prop:Mtilde_mu} shows that $\widetilde M_\mu$ removes exactly the identity component of $M_\mu$ and acts only on traceless operators. For a matrix $A$, $\|A\|^2=\mathrm{Tr}(A^\dagger A)=\sum_{\alpha,\beta}|A_{\alpha\beta}|^2$ is the squared Hilbert--Schmidt norm, and $\rho(A)$ is the spectral radius, the largest modulus of an eigenvalue of $A$. The realignment $U_i^{R_j}$ is the $d^2\times d^4$ matrix whose rows are labelled by the pair $(o_i,i_j)$ and whose columns are labelled by the remaining four indices of $U^{o_1o_2o_3}_{i_1i_2i_3}$.
We need the three realignments
\begin{equation}
A_+=U_1^{R_3},\qquad A_0=U_2^{R_2},\qquad A_-=U_3^{R_1},
\end{equation}
whose rows are $(i,n)$, $(j,m)$, and $(k,l)$, respectively, and we define the realignment invariants
\begin{equation}\label{eq:F_def}
\mathcal F_\mu=\mathrm{Tr}\!\left[(A_\mu A_\mu^\dagger)^2\right],\qquad\mu=+,0,-.
\end{equation}
Here $A_\mu A_\mu^\dagger$ is a positive semidefinite $d^2\times d^2$ matrix with trace $\sum|U^{ijk}_{lmn}|^2=\mathrm{Tr}(U^\dagger U)=d^3$.
Therefore $d^4\le\mathcal F_\mu\le d^6$, and $\mathcal F_\mu=d^4$ if and only if $A_\mu A_\mu^\dagger=d\,\mathbb I_{d^2}$.
They are called invariants because they do not change under local unitaries (Lemma~\ref{lem:dressing}).

\begin{proposition}\label{prop:Mtilde_mu}
Let $U$ be a three-qudit unitary and $\mu\in\{+,0,-\}$.
\begin{enumerate}
\item[(a)] The channel matrix preserves the identity and the trace, $M_\mu|\Phi^+\rangle=|\Phi^+\rangle$ and $\langle\Phi^+|M_\mu=\langle\Phi^+|$. Consequently $\widetilde M_\mu|\Phi^+\rangle=0$, $\langle\Phi^+|\widetilde M_\mu=0$, and $M_\mu^{\,k}=\pi_\Phi+\widetilde M_\mu^{\,k}$ for every integer $k\ge1$.
\item[(b)] The traceless operators form an invariant subspace of $M_\mu$. Let $M_\mu^{\perp}$ be the restriction of $M_\mu$ to this subspace, a $(d^2-1)\times(d^2-1)$ matrix. In a basis adapted to the splitting into $|\Phi^+\rangle$ and the traceless operators, $M_\mu=1\oplus M_\mu^{\perp}$ and $\widetilde M_\mu=0\oplus M_\mu^{\perp}$. The eigenvalues of $M_\mu^{\perp}$ are the nontrivial eigenvalues of $M_\mu$.
\item[(c)] The squared norm of the nontrivial part is
\begin{equation}\label{eq:Mtilde_norm_three}
\begin{aligned}
\big\|\widetilde M_+[U]\big\|^2
&=\frac{1}{d^4}\,
\mathrm{Tr}\!\left[
\big(U_1^{R_3}U_1^{R_3\dagger}\big)^2
\right]-1,\\
\big\|\widetilde M_0[U]\big\|^2
&=\frac{1}{d^4}\,
\mathrm{Tr}\!\left[
\big(U_2^{R_2}U_2^{R_2\dagger}\big)^2
\right]-1,\\
\big\|\widetilde M_-[U]\big\|^2
&=\frac{1}{d^4}\,
\mathrm{Tr}\!\left[
\big(U_3^{R_1}U_3^{R_1\dagger}\big)^2
\right]-1,
\end{aligned}
\end{equation}
that is, $\|\widetilde M_\mu\|^2=\|M_\mu\|^2-1=\mathcal F_\mu/d^4-1$. Hence $0\le\|\widetilde M_\mu\|^2\le d^2-1$, and $\|\widetilde M_\mu\|=0$ if and only if $M_\mu=\pi_\Phi$, that is, if and only if the channel is completely depolarizing.
\end{enumerate}
\end{proposition}

\begin{proof}
We give the derivation for $M_+$; the other two channels follow by the corresponding relabelling of the indices (for $M_0$ the rows of $G_0$ are $(m,j)$, the sums run over $i,k,l,n$, and the realignment is $A_0$; for $M_-$ the rows are $(l,k)$, the sums run over $i,j,m,n$, and the realignment is $A_-$).

Let $G_+$ denote the matrix inside the square brackets in Eq.~\ref{eq:Mplus}, so that
\[
M_+=\frac{1}{d^2}G_+^r,
\qquad
[X^r]_{(aa'),(bb')}=X_{(ab),(a'b')}.
\]
Using
\[
(U^\dagger)^{abc}_{def}
=\big(U^{def}_{abc}\big)^*,
\qquad
(U^T)^{abc}_{def}=U^{def}_{abc},
\]
the realigned matrices $(U^\dagger)_3^{R_1}$ and $(U^T)_3^{R_1}$ have row indices $(n,i)$, column indices $(l,m,j,k)$, and matrix elements
$\big(U^{ijk}_{lmn}\big)^*$ and $U^{ijk}_{lmn}$, respectively. It follows that
\begin{equation}\label{eq:Gplus_s}
(G_+)_{(n,i),(n',i')}
=
\sum_{j,k,l,m}
\big(U^{ijk}_{lmn}\big)^*
U^{i'jk}_{lmn'}.
\end{equation}
The realigned matrix $A_+=U_1^{R_3}$ has row indices $(i,n)$, column indices $(j,k,l,m)$, and matrix elements $(A_+)_{(i,n),(j,k,l,m)}=U^{ijk}_{lmn}$. Its Gram matrix is
\begin{equation}\label{eq:Gramplus_s}
(A_+A_+^\dagger)_{(i,n),(i',n')}
=
\sum_{j,k,l,m}
U^{ijk}_{lmn}
\big(U^{i'jk}_{lmn'}\big)^*.
\end{equation}
Comparing Eqs.~\ref{eq:Gplus_s} and \ref{eq:Gramplus_s}, we see that $(G_+)_{(n,i),(n',i')}$ is the complex conjugate of $(A_+A_+^\dagger)_{(i,n),(i',n')}$.
The two matrices therefore differ by a complex conjugation and by the order of the indices inside each pair. They are not identical in general, but their corresponding entries have the same moduli:
\begin{equation}\label{eq:samemoduli}
\left|(G_+)_{(n,i),(n',i')}\right|
=
\left|(A_+A_+^\dagger)_{(i,n),(i',n')}\right|.
\end{equation}

Unitarity of $U$ gives two contraction identities. Summing Eq.~\ref{eq:Gplus_s} over the appropriate indices, we obtain
\begin{equation}\label{eq:Gplus_sums}
\begin{aligned}
\sum_i(G_+)_{(n,i),(n',i)}
&=
\sum_{i,j,k,l,m}
\big(U^{ijk}_{lmn}\big)^*
U^{ijk}_{lmn'}\\
&=d^2\delta_{nn'},\\
\sum_n(G_+)_{(n,i),(n,i')}
&=
\sum_{n,j,k,l,m}
\big(U^{ijk}_{lmn}\big)^*
U^{i'jk}_{lmn}\\
&=d^2\delta_{ii'}.
\end{aligned}
\end{equation}
The first identity follows from $U^\dagger U=\mathbb I$, the second from $UU^\dagger=\mathbb I$.
With $(M_+)_{(nn'),(ii')}=d^{-2}(G_+)_{(n,i),(n',i')}$ they read $\sum_i(M_+)_{(nn'),(ii)}=\delta_{nn'}$ and $\sum_n(M_+)_{(nn),(ii')}=\delta_{ii'}$, that is,
\[
M_+|\Phi^+\rangle=|\Phi^+\rangle,
\qquad
\langle\Phi^+|M_+=\langle\Phi^+|.
\]
The first relation says that $M_+$ maps the identity to the identity, the second that it preserves the trace.

Since $\widetilde M_+=M_+-\pi_\Phi$ and $\pi_\Phi|\Phi^+\rangle=|\Phi^+\rangle$, Step 2 gives $\widetilde M_+|\Phi^+\rangle=0$ and $\langle\Phi^+|\widetilde M_+=0$.
Together with $\pi_\Phi^2=\pi_\Phi$ this means $\pi_\Phi\widetilde M_+=\widetilde M_+\pi_\Phi=0$, so the cross terms in $(\pi_\Phi+\widetilde M_+)^k$ vanish and $M_+^{\,k}=\pi_\Phi+\widetilde M_+^{\,k}$.
If $\langle\Phi^+|a\rangle=0$, that is, if $a$ is traceless, then $\langle\Phi^+|M_+|a\rangle=\langle\Phi^+|a\rangle=0$, so the traceless operators are mapped into themselves.
Since $|\Phi^+\rangle$ is an eigenvector of $M_+$ with eigenvalue $1$, $M_+$ is block diagonal in the splitting of $\mathbb C^{d^2}$ into $|\Phi^+\rangle$ and the traceless operators, $M_+=1\oplus M_+^{\perp}$.
Subtracting $\pi_\Phi=1\oplus0$ gives $\widetilde M_+=0\oplus M_+^{\perp}$.

The identity and the traceless contributions are orthogonal with respect to the Hilbert--Schmidt inner product, $\mathrm{Tr}(\pi_\Phi^\dagger\widetilde M_+)=\langle\Phi^+|\widetilde M_+|\Phi^+\rangle=0$.
Using $\|\pi_\Phi\|^2=1$, we therefore obtain
\begin{equation}
\begin{aligned}
\|M_+\|^2
&=\mathrm{Tr}\left[
(\pi_\Phi+\widetilde M_+)^\dagger
(\pi_\Phi+\widetilde M_+)\right]\\
&=1+\|\widetilde M_+\|^2.
\end{aligned}
\end{equation}
Since reshuffling only rearranges the matrix elements, Eq.~\ref{eq:samemoduli} gives
\begin{equation}
\begin{aligned}
\|M_+\|^2
&=\frac{1}{d^4}
\sum_{n,i,n',i'}
\left|(G_+)_{(n,i),(n',i')}\right|^2\\
&=\frac{1}{d^4}
\sum_{i,n,i',n'}
\left|(A_+A_+^\dagger)_{(i,n),(i',n')}\right|^2\\
&=\frac{1}{d^4}
\mathrm{Tr}\left[
(A_+A_+^\dagger)(A_+A_+^\dagger)^\dagger
\right]\\
&=\frac{1}{d^4}
\mathrm{Tr}\left[(A_+A_+^\dagger)^2\right],
\end{aligned}
\end{equation}
where the last equality follows from the Hermiticity of $A_+A_+^\dagger$.
Combining this with $\|M_+\|^2=1+\|\widetilde M_+\|^2$ and $A_+=U_1^{R_3}$, we arrive at
\[
\big\|\widetilde M_+[U]\big\|^2
=
\frac{1}{d^4}
\mathrm{Tr}\left[
(U_1^{R_3}U_1^{R_3\dagger})^2
\right]-1
=\frac{\mathcal F_+}{d^4}-1 .
\]
The bounds $0\le\|\widetilde M_\mu\|^2\le d^2-1$ follow from $d^4\le\mathcal F_\mu\le d^6$, and $\|\widetilde M_\mu\|=0$ means $M_\mu=\pi_\Phi$ by the Eq.~[\ref{eq:Mtilde_def}].
Repeating the argument for $M_0$ and $M_-$, with the realignments $A_0$ and $A_-$, yields the remaining two identities in Eq.~\ref{eq:Mtilde_norm_three}.
\end{proof}

\paragraph*{Entangling power in terms of $\widetilde M_\mu$.}
The entangling power $e_p(U_{i|jk})$ of the bipartition $i|jk$, qudit $i$ against qudits $j$ and $k$, is given by Eq.~\ref{eq:normalized_ep_explicit} in terms of $18$ traces: for each $i$, the purities $\trT{i}{j}$ of the three partial transposes $U_i^{T_j}$ and $\trR{i}{j}$ of the three realignments $U_i^{R_j}$, $j=1,2,3$.
The realignments were defined above, and in this notation $\mathcal F_+=\trR{1}{3}$, $\mathcal F_0=\trR{2}{2}$, and $\mathcal F_-=\trR{3}{1}$.
The partial transpose $U_i^{T_j}$ is the $d^3\times d^3$ matrix whose rows are labelled by $o_i$ and two inputs, namely by $(i_2,i_3)$, $(i_1,i_2)$, $(i_1,i_3)$ for $i=1$; by $(i_1,i_3)$, $(i_1,i_2)$, $(i_2,i_3)$ for $i=2$; and by $(i_1,i_2)$, $(i_2,i_3)$, $(i_1,i_3)$ for $i=3$, with $j=1,2,3$ in each case. The remaining three indices label the columns.
Since $U_i^{T_j}U_i^{T_j\dagger}$ is a positive semidefinite $d^3\times d^3$ matrix with trace $\mathrm{Tr}(U^\dagger U)=d^3$, every $\trT{i}{j}$ is at least $d^3$.

For a triunitary gate, eight of the $18$ traces take the same value for every gate, Eqs.~\ref{eq:const_T} and \ref{eq:const_R}.
Six of them belong to realignments, $U_i^{R_j}U_i^{R_j\dagger}=d\,\mathbb I_{d^2}$, and the three realignments that remain free are exactly $A_+=U_1^{R_3}$, $A_0=U_2^{R_2}$, and $A_-=U_3^{R_1}$.
By Proposition~\ref{prop:Mtilde_mu}, their traces are $\mathcal F_\mu=d^4(1+\|\widetilde M_\mu\|^2)$, where $\mu=+,0,-$ belongs to $i=1,2,3$.
Inserting this into Eq.~\ref{eq:normalized_ep_explicit} and using the constants gives, with $\kappa_d=(d+1)^2/[(d-1)(d+2)]$,
\begin{equation}\label{eq:ep1_LUI}
\begin{aligned}
e_p(U_{1|23})&=\kappa_d\bigg[1-\frac{\Theta_1}{d^3(d+1)^3}\bigg],\\
\Theta_1&=d^3(d^2+4d+1)\\
&\quad+\trT{1}{1}\\
&\quad+\trT{1}{3}\\
&\quad+d^4\|\widetilde M_+\|^2,
\end{aligned}
\end{equation}
\begin{equation}\label{eq:ep2_LUI}
\begin{aligned}
e_p(U_{2|13})&=\kappa_d\bigg[1-\frac{\Theta_2}{d^3(d+1)^3}\bigg],\\
\Theta_2&=d^4(d+4)\\
&\quad+\trT{2}{1}\\
&\quad+\trT{2}{2}\\
&\quad+\trT{2}{3}\\
&\quad+d^4\|\widetilde M_0\|^2,
\end{aligned}
\end{equation}
and
\begin{equation}\label{eq:ep3_LUI}
\begin{aligned}
e_p(U_{3|12})&=\kappa_d\bigg[1-\frac{\Theta_3}{d^3(d+1)^3}\bigg],\\
\Theta_3&=d^3(d^2+4d+1)\\
&\quad+\trT{3}{1}\\
&\quad+\trT{3}{3}\\
&\quad+d^4\|\widetilde M_-\|^2.
\end{aligned}
\end{equation}
For qubits, $\kappa_2=9/4$, $d^3(d+1)^3=216$, $d^3(d^2+4d+1)=104$, $d^4(d+4)=96$, and $d^4=16$.

Let $\Delta_i$ be the total excess of the free partial-transpose traces over their minimum value $d^3$,
\begin{equation}\label{eq:Delta_def}
\begin{aligned}
\Delta_1&=\trT{1}{1}+\trT{1}{3}-2d^3,\\
\Delta_2&=\trT{2}{1}+\trT{2}{2}\\
&\quad+\trT{2}{3}-3d^3,\\
\Delta_3&=\trT{3}{1}+\trT{3}{3}-2d^3,
\end{aligned}
\end{equation}
so that $\Delta_i\ge0$. Then $\Theta_i=d^3(d+1)(d+3)+\Delta_i+d^4\|\widetilde M_\mu\|^2$, and Eqs.~\ref{eq:ep1_LUI}--\ref{eq:ep3_LUI} take the common form, with $(i,\mu)=(1,+),(2,0),(3,-)$,
\begin{equation}\label{eq:ep_relation}
1-e_p(U_{i|jk})=\frac{d^4\|\widetilde M_\mu\|^2+\Delta_i}{d^3(d^2-1)(d+2)}.
\end{equation}
This is not yet a relation between $e_p(U_{i|jk})$ and $\|\widetilde M_\mu\|$ alone, because $\Delta_i$ depends on the partial transposes.
The next lemma shows that most of $\Delta_i$ is fixed by $\mathcal F_\mu$.

\begin{lemma}\label{lem:PT}
Let $U$ be a three-qudit unitary. For the pairs $(i,j)=(1,1),(1,3),(2,2),(2,3),(3,1),(3,3)$, and with $\mu=+,0,-$ for $i=1,2,3$,
\begin{equation}\label{eq:PT_lemma}
\trT{i}{j}\ \ge\ \frac{\mathcal F_\mu}{d}.
\end{equation}
\end{lemma}

\begin{proof}
Let $B=U_i^{T_j}$ and $X=BB^\dagger$, a Hermitian $d^3\times d^3$ matrix, so that $\trT{i}{j}=\mathrm{Tr}\,X^2=\|X\|^2$.
The matrix $A_\mu$ has the row labels $(o_i,i_c)$, with $c=3,2,1$ for $\mu=+,0,-$.
For the six pairs in the lemma, the row labels of $B$ are these two labels together with one further input index $i_e$.
Take $(i,j)=(1,1)$ as an example. The rows of $B$ are $(o_1,i_2,i_3)$, so that $i_c=i_3$ and $i_e=i_2$, and its columns are $(o_2,o_3,i_1)$. Hence
\[
X_{(o_1i_2i_3),(o_1'i_2'i_3')}
=\sum_{o_2,o_3,i_1}U^{o_1o_2o_3}_{i_1i_2i_3}\big(U^{o_1'o_2o_3}_{i_1i_2'i_3'}\big)^*,
\]
and setting $i_2'=i_2$ and summing over $i_2$ gives
\[
\sum_{i_2}X_{(o_1i_2i_3),(o_1'i_2i_3')}
=(A_+A_+^\dagger)_{(o_1i_3),(o_1'i_3')}.
\]
In every case $A_\mu A_\mu^\dagger$ is the partial trace of $X$ over the index $i_e$.
For $d$ complex numbers $x_{i_e}$ the Cauchy--Schwarz inequality gives $|\sum_{i_e}x_{i_e}|^2\le d\sum_{i_e}|x_{i_e}|^2$, and therefore
\[
\begin{aligned}
\mathcal F_\mu&=\|A_\mu A_\mu^\dagger\|^2\\
&\le d\sum_{o_i,i_c,o_i',i_c'}\sum_{i_e}\\
&\qquad\times\big|X_{(o_ii_ci_e),(o_i'i_c'i_e)}\big|^2\\
&\le d\,\|X\|^2 .
\end{aligned}
\]
The first equality holds because $A_\mu A_\mu^\dagger$ is Hermitian, and the last inequality because the sum on its left contains only the entries of $X$ with the same value of $i_e$ in the row and in the column.
\end{proof}

\begin{proposition}\label{prop:ep_Mtilde}
Let $U$ be a triunitary gate and $(i,\mu)=(1,+),(2,0),(3,-)$. Then
\begin{equation}\label{eq:ep_Mtilde}
1-e_p(U_{i|jk})=\frac{\|\widetilde M_\mu\|^2}{d^2-1}+R_i,
\end{equation}
where the remainder
\begin{equation}\label{eq:R_def}
R_i=\frac{\Delta_i-2d^3\|\widetilde M_\mu\|^2}{d^3(d^2-1)(d+2)}
\end{equation}
is nonnegative. Consequently
\begin{equation}\label{eq:Mtilde_ep_bound}
\|\widetilde M_\mu\|^2\le(d^2-1)\,\big[1-e_p(U_{i|jk})\big],
\end{equation}
with equality if and only if $R_i=0$.
\end{proposition}

\begin{proof}
Write the numerator of Eq.~\ref{eq:ep_relation} as $d^3(d+2)\|\widetilde M_\mu\|^2+(\Delta_i-2d^3\|\widetilde M_\mu\|^2)$. The first term gives $\|\widetilde M_\mu\|^2/(d^2-1)$, which is Eq.~\ref{eq:ep_Mtilde} with $R_i$ as in Eq.~\ref{eq:R_def}.
To see that $R_i\ge0$, insert $\mathcal F_\mu/d=d^3(1+\|\widetilde M_\mu\|^2)$ from Proposition~\ref{prop:Mtilde_mu}(c) into Eq.~\ref{eq:Delta_def}. This gives
\[
\begin{aligned}
\Delta_1-2d^3\|\widetilde M_+\|^2&=\big(\trT{1}{1}-\tfrac{\mathcal F_+}{d}\big)\\
&\quad+\big(\trT{1}{3}-\tfrac{\mathcal F_+}{d}\big),\\
\Delta_2-2d^3\|\widetilde M_0\|^2&=\big(\trT{2}{2}-\tfrac{\mathcal F_0}{d}\big)\\
&\quad+\big(\trT{2}{3}-\tfrac{\mathcal F_0}{d}\big)\\
&\quad+\big(\trT{2}{1}-d^3\big),\\
\Delta_3-2d^3\|\widetilde M_-\|^2&=\big(\trT{3}{1}-\tfrac{\mathcal F_-}{d}\big)\\
&\quad+\big(\trT{3}{3}-\tfrac{\mathcal F_-}{d}\big).
\end{aligned}
\]
Every bracket is nonnegative, the first kind by Lemma~\ref{lem:PT} and the last one because $\trT{2}{1}\ge d^3$.
Eq.~\ref{eq:Mtilde_ep_bound} follows from $R_i\ge0$.
\end{proof}

Eq.~[\ref{eq:ep_Mtilde}] splits the deficit $1-e_p$ of the bipartition $i|jk$ into two nonnegative parts.
The first is the squared norm of the nontrivial part of the channel of the same bipartition, divided by its largest possible value $d^2-1$.
The second, $R_i$, collects the partial-transpose purities that exceed what $\|\widetilde M_\mu\|$ alone requires.
A large entangling power therefore forces the channel to be weak, $e_p(U_{i|jk})\le1-\|\widetilde M_\mu\|^2/(d^2-1)$, while a weak channel does not force a large entangling power, because $R_i$ can be positive.
The bound~\ref{eq:Mtilde_ep_bound} cannot be improved: it is an equality for $\mathrm{SWAP}_{13}$, which has $e_p=0$ and $\|\widetilde M_\mu\|^2=d^2-1$ for all three $\mu$, and for every gate with $e_p(U_{i|jk})=1$, which has $\widetilde M_\mu=0$.

\paragraph*{Local unitary dressing.}
We now consider the effect of local unitary transformations on the channel matrices.
Let $u_a,v_a\in\mathrm U(d)$, $a=1,2,3$, be single-qudit unitaries acting on the outputs and on the inputs of the gate, respectively, and let
\[
U'=(u_1\otimes u_2\otimes u_3)\,
U\,(v_1\otimes v_2\otimes v_3)
\]
be the dressed gate.
Every trace in Eq.~\ref{eq:normalized_ep_explicit} is the purity of a rearranged matrix, and the rearranged matrix of $U'$ is that of $U$ multiplied by unitaries from the left and from the right, so $e_p(U'_{i|jk})=e_p(U_{i|jk})$.
The channels, in contrast, do change.

\begin{lemma}\label{lem:dressing}
Let $U$ be a three-qudit unitary, let $U'$ be as above, and let $\mu=+,0,-$. Then
\begin{equation}\label{eq:dressing}
M_\mu[U']
=(u\otimes u^*)M_\mu[U](v\otimes v^*),
\end{equation}
\begin{equation}\label{eq:dressing_tilde}
\widetilde M_\mu[U']
=(u\otimes u^*)\widetilde M_\mu[U](v\otimes v^*),
\end{equation}
where
\[
(u,v)=
\begin{cases}
(v_3^\dagger,u_1^\dagger),&\mu=+,\\
(v_2^\dagger,u_2^\dagger),&\mu=0,\\
(v_1^\dagger,u_3^\dagger),&\mu=-.
\end{cases}
\]
Thus each channel depends only on its own pair of local unitaries. Moreover $\|\widetilde M_\mu[U']\|=\|\widetilde M_\mu[U]\|$, so the invariants $\mathcal F_\mu$, the entangling powers, and the remainders $R_i$ of Eq.~\ref{eq:R_def} do not change under local unitaries, whereas the spectrum of $\widetilde M_\mu$ does.
\end{lemma}

\begin{proof}
Let $U^{ijk}_{lmn}$ denote the matrix elements of $U$, where $i,j,k$ label the output indices and $l,m,n$ the input indices. The matrix elements of the locally transformed operator are
\begin{equation}
\begin{aligned}
(U')^{ijk}_{lmn}
=\sum_{i',j',k',l',m',n'}
&(u_1)_{ii'}(u_2)_{jj'}(u_3)_{kk'}\\
&\times U^{i'j'k'}_{l'm'n'}
(v_1)_{l'l}(v_2)_{m'm}(v_3)_{n'n}.
\end{aligned}
\end{equation}

We first consider $M_+$. Let $G_+$ denote the matrix inside the square brackets in Eq.~\ref{eq:Mplus}. Its matrix elements are
\begin{equation*}
(G_+)_{(n,i),(\tilde n,\tilde i)}
=
\sum_{j,k,l,m}
\big(U^{ijk}_{lmn}\big)^*
U^{\tilde i jk}_{lm\tilde n}.
\end{equation*}
Substituting the matrix elements of $U'$ into this expression, the sums over $j,k,l,m$ eliminate the unitaries $u_2,u_3,v_1,v_2$, by their unitarity. Only $u_1$ and $v_3$ remain, giving
\begin{equation}
\begin{aligned}
(G'_+)_{(n,i),(\tilde n,\tilde i)}
=\sum_{n',i',\tilde n',\tilde i'}
&(v_3)^*_{n'n}(u_1)^*_{ii'}\\
&\times(v_3)_{\tilde n'\tilde n}
(u_1)_{\tilde i\tilde i'}\\
&\times(G_+)_{(n',i'),(\tilde n',\tilde i')}.
\end{aligned}
\end{equation}
Using $M_+=d^{-2}G_+^r$, with
\[
(M_+)_{(n\tilde n),(i\tilde i)}
=d^{-2}(G_+)_{(n,i),(\tilde n,\tilde i)},
\]
we obtain
\begin{equation}
\begin{aligned}
(M'_+)_{(n\tilde n),(i\tilde i)}
=\sum_{n',\tilde n',i',\tilde i'}
&(v_3^\dagger)_{nn'}
(v_3^T)_{\tilde n\tilde n'}\\
&\times(M_+)_{(n'\tilde n'),(i'\tilde i')}\\
&\times(u_1^\dagger)_{i'i}
(u_1^T)_{\tilde i'\tilde i}.
\end{aligned}
\end{equation}
Consequently,
\[
M_+[U']
=(v_3^\dagger\otimes v_3^T)
M_+[U]
(u_1^\dagger\otimes u_1^T),
\]
which is Eq.~\ref{eq:dressing} with $u=v_3^\dagger$ and $v=u_1^\dagger$.

The other two channels follow in the same way. For $M_0$, the row indices of $G_0$ are $(m,j)$, and the contractions over $i,k,l,n$ eliminate $u_1,u_3,v_1,v_3$, leaving only $u_2,v_2$. For $M_-$, the row indices are $(l,k)$, and the contractions over $i,j,m,n$ eliminate $u_1,u_2,v_2,v_3$, leaving only $u_3,v_1$. This establishes Eq.~\ref{eq:dressing} for all three channels.

For Eq.~\ref{eq:dressing_tilde}, note that $u\otimes u^*$ acts on a vectorized operator as $a\mapsto uau^\dagger$, which maps the identity to itself. Hence
\[
(u\otimes u^*)|\Phi^+\rangle=|\Phi^+\rangle,
\qquad
\langle\Phi^+|(v\otimes v^*)
=\langle\Phi^+|,
\]
where the second relation is the same statement for $v^\dagger$. Therefore $(u\otimes u^*)\pi_\Phi(v\otimes v^*)=\pi_\Phi$, and subtracting $\pi_\Phi$ from Eq.~\ref{eq:dressing} gives Eq.~\ref{eq:dressing_tilde}.
Finally, $u\otimes u^*$ and $v\otimes v^*$ are unitary and the Hilbert--Schmidt norm is unchanged by multiplication with unitaries, so $\|\widetilde M_\mu[U']\|=\|\widetilde M_\mu[U]\|$, and $\mathcal F_\mu[U']=\mathcal F_\mu[U]$ by Proposition.~[\ref{prop:Mtilde_mu}(c)].
\end{proof}

\paragraph*{Haar average of the spectral radius.}
We now draw the six local unitaries independently from the Haar measure on $\mathrm U(d)$ and average over them.
The three pairs $(v_3,u_1)$, $(v_2,u_2)$, and $(v_1,u_3)$ are mutually disjoint, so by Lemma~\ref{lem:dressing} each channel is dressed by its own pair of independent Haar unitaries.
For a fixed channel $\mu$ we write
\[
\widetilde M\equiv\widetilde M_\mu[U],
\qquad
u\equiv u^{(\mu)},\qquad
v\equiv v^{(\mu)},
\]
where $(u^{(\mu)},v^{(\mu)})$ is the pair of the lemma. The four local unitaries that do not enter this channel give trivial contributions to the Haar average.
Let $\lambda_{\max}$ denote the eigenvalue of $\widetilde M_\mu[U']$ with the largest modulus. By Proposition~\ref{prop:Mtilde_mu}(b) it is the leading nontrivial eigenvalue of $M_\mu[U']$, and $|\lambda_{\max}|=\rho(\widetilde M_\mu[U'])$.
The quantity we are after is the average
\[
\mathbb E^{\mu}\equiv\mathbb E_{u_i,v_i}|\lambda_{\max}|.
\]
By Eq.~\ref{eq:dressing_tilde} it can be written as
\begin{equation}\label{eq:tri3_50}
\begin{aligned}
\mathbb E_{u_i,v_i}|\lambda_{\max}|
&=\int_{\rm Haar}du\,dv\,
\rho\!\left[
(u\otimes u^*)\widetilde M(v\otimes v^*)
\right]\\
&=\int_{\rm Haar}du\,dv\,
\rho\!\left[
(vu\otimes(vu)^*)\widetilde M
\right]\\
&=\int_{\rm Haar}dw\,
\rho\!\left[(w\otimes w^*)\widetilde M\right]\\
&=\lim_{k\to\infty}
\int_{\rm Haar}dw\,
\left\|[(w\otimes w^*)\widetilde M]^k
\right\|^{1/k}.
\end{aligned}
\end{equation}
Here $\rho(\cdot)$ denotes the spectral radius. The second equality follows from the fact that $AB$ and $BA$ have the same spectrum. In the third equality, we have used the invariance of the Haar measure and the fact that $w=vu$ is Haar distributed when $u$ and $v$ are independent Haar unitaries. The final equality follows from the Gelfand formula for the spectral radius.
The limit can be interchanged with the Haar integral by dominated convergence. The integrands converge pointwise by the Gelfand formula, and they are bounded by a constant: the Hilbert--Schmidt norm is submultiplicative and unchanged by multiplication with a unitary, so $\|X^k\|^{1/k}\le\|X\|=\|\widetilde M\|$ for $X=(w\otimes w^*)\widetilde M$.

We first evaluate the average of the squared Hilbert--Schmidt norm of the second power. Using the unitary invariance of the Hilbert--Schmidt norm and the Haar distribution of $w$, we obtain
\begin{equation}\label{eq:tri3_51}
\begin{aligned}
\mathbb E_{u_i,v_i}\big\|(\widetilde M_\mu[U'])^2\big\|^2
&=\int_{\rm Haar}dw\,
\left\|[(w\otimes w^*)\widetilde M]^2\right\|^2\\
&=\int_{\rm Haar}dw\,
\left\|\widetilde M(w\otimes w^*)\widetilde M\right\|^2.
\end{aligned}
\end{equation}
The Haar integral can be evaluated using the decomposition of the representation $w\otimes w^*$ into its invariant and traceless sectors. On $\mathbb C^d\otimes\mathbb C^d$, which we identify with the space of operators, this representation acts as $a\mapsto waw^\dagger$ and contains the trivial representation spanned by $|\Phi^+\rangle$ and the irreducible adjoint representation on its orthogonal complement, the traceless operators. Schur's lemma therefore gives, for any matrix $Y$ on this space,
\[
\int_{\rm Haar}dw\,
(w\otimes w^*)Y(w\otimes w^*)^\dagger
=\alpha\,\mathbb I+\beta\,\pi_\Phi .
\]
The coefficients are determined by taking the trace and the expectation value in the maximally entangled state $|\Phi^+\rangle$, both of which the average leaves unchanged. Writing
\[
y=\langle\Phi^+|Y|\Phi^+\rangle,
\]
we have
\[
\alpha d^2+\beta=\operatorname{Tr}Y,
\qquad
\alpha+\beta=y.
\]
Solving these equations yields
\begin{equation}\label{eq:tri3_twirl}
\begin{aligned}
&\int_{\rm Haar}dw\,
(w\otimes w^*)Y(w\otimes w^*)^\dagger\\
&\qquad=
\frac{(\operatorname{Tr}Y-y)\,\mathbb I
+(d^2y-\operatorname{Tr}Y)\,\pi_\Phi}{d^2-1}.
\end{aligned}
\end{equation}

To apply this identity, consider two matrices $A$ and $B$ and write $W=w\otimes w^*$. The squared Hilbert--Schmidt norm can be written as
\[
\|AWB\|^2
=
\operatorname{Tr}\left[
XWYW^\dagger
\right],
\]
where
\[
X=A^\dagger A,\qquad Y=BB^\dagger.
\]
If
\[
A|\Phi^+\rangle=0,
\qquad
\langle\Phi^+|B=0,
\]
then
\[
\langle\Phi^+|X|\Phi^+\rangle=0,
\qquad
\langle\Phi^+|Y|\Phi^+\rangle=0.
\]
Substituting Eq.~\ref{eq:tri3_twirl} and taking the trace gives
\begin{equation}\label{eq:tri3_53}
\begin{aligned}
\mathbb E_w\|AWB\|^2
&=\frac{\operatorname{Tr}X\,\operatorname{Tr}Y}
{d^2-1}\\
&=\frac{\|A\|^2\|B\|^2}{d^2-1}.
\end{aligned}
\end{equation}
This is the three-qudit counterpart of the corresponding Haar-averaging identity in Ref.~\cite{Aravinda2021}.

By Proposition.[~\ref{prop:Mtilde_mu}(a)], $\widetilde M|\Phi^+\rangle=0$ and $\langle\Phi^+|\widetilde M=0$, so we can apply Eq.~[\ref{eq:tri3_53}] with $A=B=\widetilde M$.
Together with Proposition.~[\ref{prop:Mtilde_mu}(c)], this gives the exact second-moment relation
\begin{equation}\label{eq:tri3_54}
\begin{aligned}
\mathbb E_{u_i,v_i}\big\|(\widetilde M_\mu[U'])^2\big\|^2
&=\frac{1}{d^2-1}
\|\widetilde M_\mu[U]\|^4\\
&=\frac{1}{d^2-1}
\left(\frac{\mathcal F_\mu}{d^4}-1\right)^2,
\end{aligned}
\end{equation}
where $\mathcal F_\mu$ is the realignment invariant of Eq.~\ref{eq:F_def}.

The square $\lambda_{\max}^2$ is the eigenvalue of largest modulus of $(\widetilde M_\mu[U'])^2$, and the spectral radius is bounded above by the Hilbert--Schmidt norm. Hence
\[
|\lambda_{\max}|^4
\leq
\big\|(\widetilde M_\mu[U'])^2\big\|^2.
\]
Averaging this inequality and using Eq.~\ref{eq:tri3_54}, we find
\begin{equation}\label{eq:tri3_55}
\mathbb E_{u_i,v_i}(|\lambda_{\max}|^4)
\leq
\frac{1}{d^2-1}
\left(\frac{\mathcal F_\mu}{d^4}-1\right)^2.
\end{equation}
By the monotonicity of moments,
\[
\mathbb E(|\lambda_{\max}|)
\leq
\big[\mathbb E(|\lambda_{\max}|^4)\big]^{1/4},
\]
which gives the bound
\begin{equation}\label{eq:tri3_56}
\mathbb E_{u_i,v_i}(|\lambda_{\max}|)
\leq
\frac{1}{(d^2-1)^{1/4}}
\left(\frac{\mathcal F_\mu}{d^4}-1\right)^{1/2}.
\end{equation}

For higher powers, the Haar average is more difficult because the operator multiplying the representation $w\otimes w^*$ depends on $w$ itself. In particular, the exact twirling argument leading to Eq.~\ref{eq:tri3_53} cannot be applied independently at every iteration. Following the approximation used in Ref.~\cite{Aravinda2021}, we assume that the same averaging factor continues to apply at successive iterations. This gives the estimate
\[
\mathbb E_{u_i,v_i}\big\|(\widetilde M_\mu[U'])^k\big\|^2
\approx
\frac{\|\widetilde M_\mu[U]\|^{2k}}
{(d^2-1)^{k-1}},
\]
which is exact for $k=1$ and $k=2$.
We insert this estimate into the Gelfand formula in Eq.~\ref{eq:tri3_50}, where we also replace the average of $\|X^k\|^{1/k}$ by $(\mathbb E\|X^k\|^2)^{1/2k}$. By Jensen's inequality this second replacement can only increase the value. The result is
\begin{equation}\label{E_vs_f}
\begin{aligned}
\mathbb E_{u_i,v_i}(|\lambda_{\max}|)
\approx{}&
f_d
\sqrt{
\frac{1}{d^2-1}
\left(\frac{\mathcal F_\mu}{d^4}-1\right)
},\\
&\mu=+,0,-,
\end{aligned}
\end{equation}
where $f_d$ is a factor of order one that accounts for the deviations from these two approximations ($f_d=1$ if both were exact). It is not a universal function of $d$; it also depends on the gate.

\paragraph*{Averaged spectral radius and entangling power.}
We now combine the Haar average with Proposition~\ref{prop:ep_Mtilde}.
By Proposition.[~\ref{prop:Mtilde_mu}(c)] and Eq.~[\ref{eq:ep_Mtilde}], $\mathcal F_\mu/d^4-1=\|\widetilde M_\mu\|^2=(d^2-1)\,[1-e_p(U_{i|jk})-R_i]$ for $(i,\mu)=(1,+),(2,0),(3,-)$, and by Lemma~\ref{lem:dressing} none of $e_p$, $\|\widetilde M_\mu\|$, and $R_i$ changes under local unitaries.

\begin{proposition}\label{prop:E_ep}
Let $U$ be a triunitary gate, let $(i,\mu)=(1,+),(2,0),(3,-)$, and let $R_i\ge0$ be the remainder of Eq.~\ref{eq:R_def}. Then
\begin{align}
\mathbb E_{u_i,v_i}\big\|(\widetilde M_\mu[U'])^2\big\|^2
&=(d^2-1)\,\big[1-e_p(U_{i|jk})-R_i\big]^2,\label{eq:second_moment_ep}\\
\mathbb E^{\mu}
&\le(d^2-1)^{1/4}\sqrt{1-e_p(U_{i|jk})-R_i}\label{eq:E_bound_ep}\\
&\le(d^2-1)^{1/4}\sqrt{1-e_p(U_{i|jk})}.\notag
\end{align}
\end{proposition}

\begin{proof}
Insert $\|\widetilde M_\mu[U]\|^2=(d^2-1)\,[1-e_p(U_{i|jk})-R_i]$ into Eqs.~\ref{eq:tri3_54} and \ref{eq:tri3_56}. The last inequality uses $R_i\ge0$.
\end{proof}

The averaged spectral radius itself is estimated by Eq.~\ref{E_vs_f}. With the same substitution, and with $(i,\mu)=(1,+),(2,0),(3,-)$, it becomes
\begin{equation}\label{eq:E_vs_ep}
\mathbb E^{\mu}\approx f_d\,\sqrt{1-e_p(U_{i|jk})-R_i}.
\end{equation}
Eq~[\ref{eq:E_vs_ep}] is the relation between the averaged spectral radius and the entangling power of the same bipartition.
Since $R_i\ge0$, the entangling power limits $\mathbb E^{\mu}$ from above, $\mathbb E^{\mu}\lesssim f_d\sqrt{1-e_p(U_{i|jk})}$, and the estimate reaches this value when $R_i=0$. Equivalently, $e_p(U_{i|jk})\lesssim1-(\mathbb E^{\mu}/f_d)^2$.
The rigorous bound Eq.~[\ref{eq:E_bound_ep}] has the same square-root dependence with the constant $(d^2-1)^{1/4}$ in place of $f_d$, so $\mathbb E^{\mu}\to0$ as $e_p(U_{i|jk})\to1$.

Without the average, every nontrivial eigenvalue $\lambda$ of $M_\mu[U']$ obeys $|\lambda|\le\|\widetilde M_\mu[U']\|=\|\widetilde M_\mu[U]\|$, and Eq.~\ref{eq:Mtilde_ep_bound} turns this into $|\lambda|\le\sqrt{(d^2-1)\,[1-e_p(U_{i|jk})]}$ for every choice of local unitaries. In particular, all nontrivial eigenvalues lie inside the unit circle if $e_p(U_{i|jk})>1-1/(d^2-1)$.
The converse statements do not hold: a gate with small $\mathbb E^{\mu}$ can have a small entangling power if $R_i$ is large.
The Jonay-model gate with the largest $e_p(U_{2|13})=d(d+3)/[(d+1)(d+2)]$, for example, has $\widetilde M_0=0$ and hence $\mathbb E^{0}=0$, although $e_p(U_{2|13})<1$.

\paragraph*{Numerical results.}
Fig.~[\ref{fig:su8_model}] shows the local-unitary averaged modulus $\mathbb E^{\mu}$ of the leading nontrivial eigenvalue of the channels $M_\mu$, $\mu=+,0,-$, for $SU(8)$ triunitary gates as a function of the entangling power $e_p(U_{i|jk})$ of the three bipartitions.
Each channel is correlated with its own bipartition: $M_+$ with $1|23$, $M_0$ with $2|13$, and $M_-$ with $3|12$.
For example, $\mathbb E^{+}$ follows a well-defined curve as a function of $e_p(U_{1|23})$, whereas it shows no comparable dependence on the entangling powers of the other two bipartitions (Fig.~\ref{9panel}).
The eigenvalues in the complex plane, Fig.~[\ref{9panel}], show the same trend: as the entangling power increases, the nontrivial eigenvalues generally move towards the origin, so the nontrivial part of the spectrum contracts.
The contraction is clearest for the matching channel--bipartition pairs and goes together with the decrease of the averaged spectral radius in Figs.~\ref{fig:su8_model} and \ref{9panel}.
The same holds for $M_0$ and $M_-$ with $e_p(U_{2|13})$ and $e_p(U_{3|12})$, while the other combinations scatter considerably.

This pairing is what Eq.~\ref{eq:E_vs_ep} predicts.
By Proposition~\ref{prop:ep_Mtilde}, $\|\widetilde M_+\|^2$, $\|\widetilde M_0\|^2$, and $\|\widetilde M_-\|^2$ are tied to $e_p(U_{1|23})$, $e_p(U_{2|13})$, and $e_p(U_{3|12})$, respectively, and by Eq.~\ref{E_vs_f} the averaged spectral radius follows $\|\widetilde M_\mu\|$.
A large entangling power therefore forces the channel of the same bipartition to be weak.
The converse does not hold, because of the remainder $R_i$.

The solid black and dashed red curves in Fig.~\ref{fig:su8_model} are the reference functions $\sqrt{1-e_p}$ and $\sqrt{1-6e_p/5}$.
The black curve is Eq.~\ref{eq:E_vs_ep} with $f_d=1$ and $R_i=0$. By Proposition~\ref{prop:ep_Mtilde} it is an exact upper envelope of $\|\widetilde M_\mu\|/\sqrt{d^2-1}$, so it is the upper edge of the estimate, and the data can exceed it only through the factor $f_d$.
How far a gate lies below the black curve is set by $R_i$ and by $f_d$.
The red curve is $\sqrt{1-e_p/e_p^{J}}$ with $e_p^{J}=5/6$, the largest entangling power of the middle bipartition in the JKI model for qubits.
It is only a reference curve here, because the $SU(8)$ family is not limited by $5/6$: it contains gates with $e_p=1$, such as the six-qubit AME gate, whose three channels are completely depolarizing.
For small entangling power the data follow $\sqrt{1-e_p}$ reasonably well, and systematic deviations appear as $e_p$ grows.
Where both curves are defined ($e_p\le5/6$), the data are described more closely by the second one.
For $d=3,4,5$, Fig.~\ref{fig:su_model_diff_dimension} shows $\mathbb E^{0}$ against $e_p(U_{2|13})$, now with the red curve $\sqrt{1-e_p/e_p^{\max}}$ and $e_p^{\max}=d(d+3)/[(d+1)(d+2)]=9/10,\,14/15,\,20/21$, the cap of the JKI model.
The SU gates reach $e_p=1$ with $\mathbb E^{0}=0$ and fill a band whose upper edge lies close to $\sqrt{1-e_p}$, as expected from Eq.~\ref{eq:E_vs_ep} with $R_2\ge0$.
Neither reference curve bounds $\mathbb E^{0}$ itself: some points lie above the black curve, by at most about 14\% in our data, as the factor $f_d$ in Eq.~\ref{eq:E_vs_ep} allows, and for $d=3,4$ SU gates also fall below the red curve.
The gates connected to the $e_p=1$ gate lie on the black curve at $d=5$ and about 15\% below it at $d=3,4$.
With three dimensions only, and since $e_p^{\max}\to1$ makes the two curves merge for large $d$, we do not claim a trend with $d$.
\begin{widetext}
\begin{figure*}[t]
    \centering
    \includegraphics[width=0.9\textwidth]
    {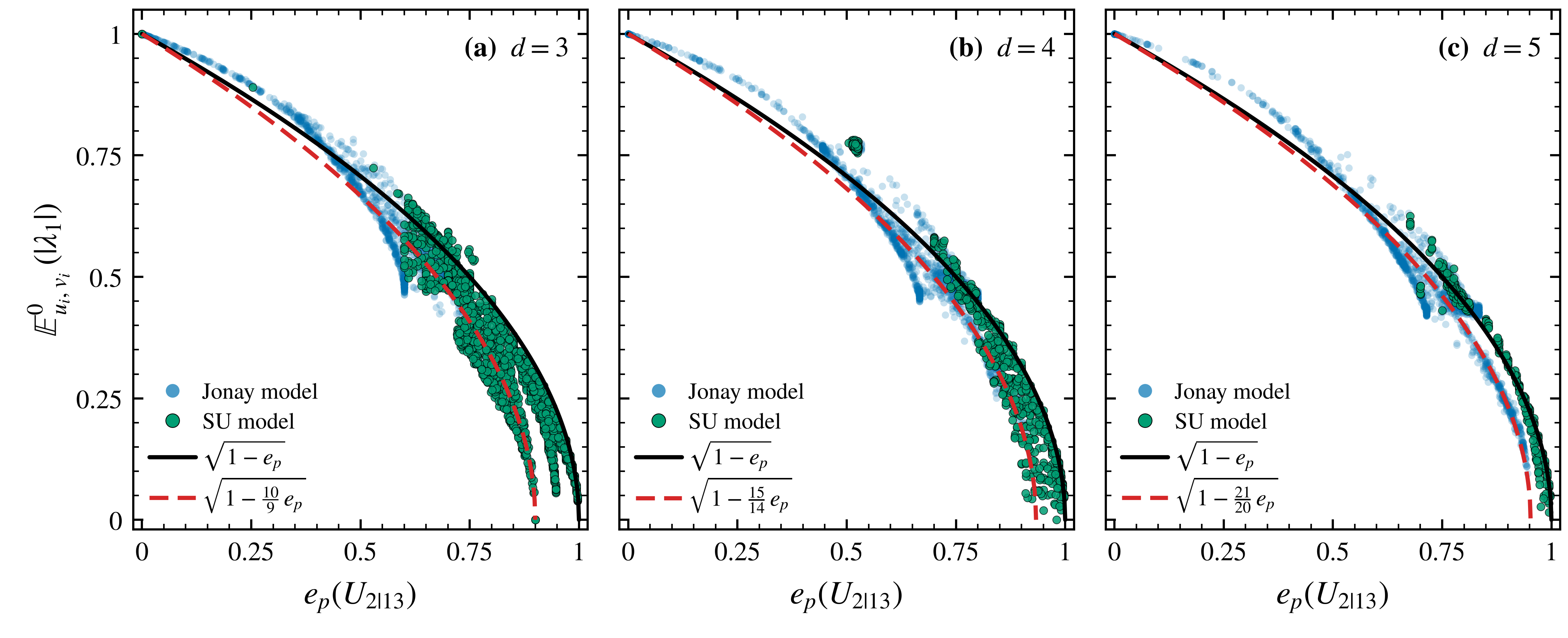}
    \caption{Averaged leading eigenvalue modulus $\mathbb{E}^{0}$
    of the middle channel $M_0$ as a function of
    $e_p(U_{2|13})$ for $d=3,4,5$. Blue: gates of the JKI model;
    green: $SU(d^3)$ gates. The black and red curves are
    $\sqrt{1-e_p}$ and $\sqrt{1-e_p/e_p^{\max}}$, with
    $e_p^{\max}=d(d+3)/[(d+1)(d+2)]$.}
    \label{fig:su_model_diff_dimension}
\end{figure*}
\begin{figure*}[t]
    \centering
    \includegraphics[width=0.9\textwidth]
    {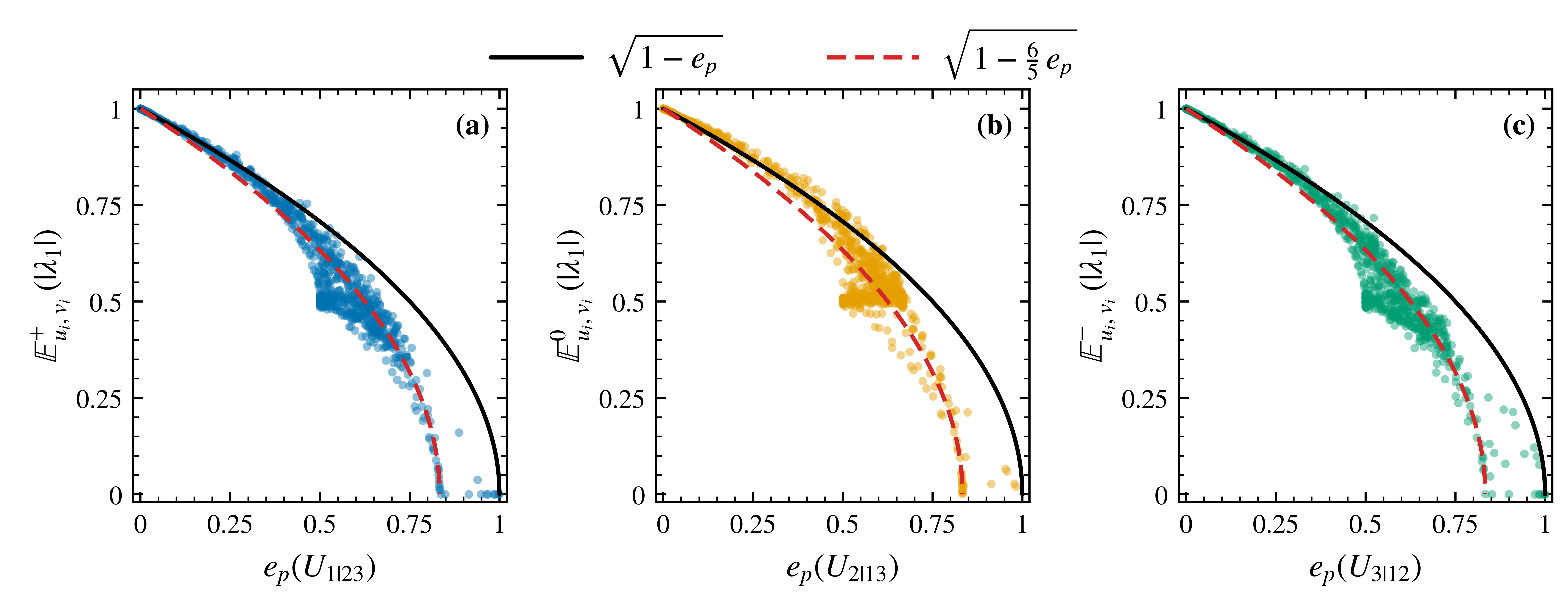}
    \caption{Averaged modulus $\mathbb{E}^{\mu}$ of the leading
    nontrivial eigenvalue of the channel $M_\mu$ for $SU(8)$
    triunitary gates as a function of the entangling power of the
    matching bipartition ($\mu=+,0,-$ for $1|23$, $2|13$, $3|12$).
    The solid black and dashed red curves are
    $\sqrt{1-e_p}$ and $\sqrt{1-6e_p/5}$.}
    \label{fig:su8_model}
\end{figure*}
\end{widetext}

\begin{figure*}[t]
    \centering
    \includegraphics[width=0.75\textwidth]{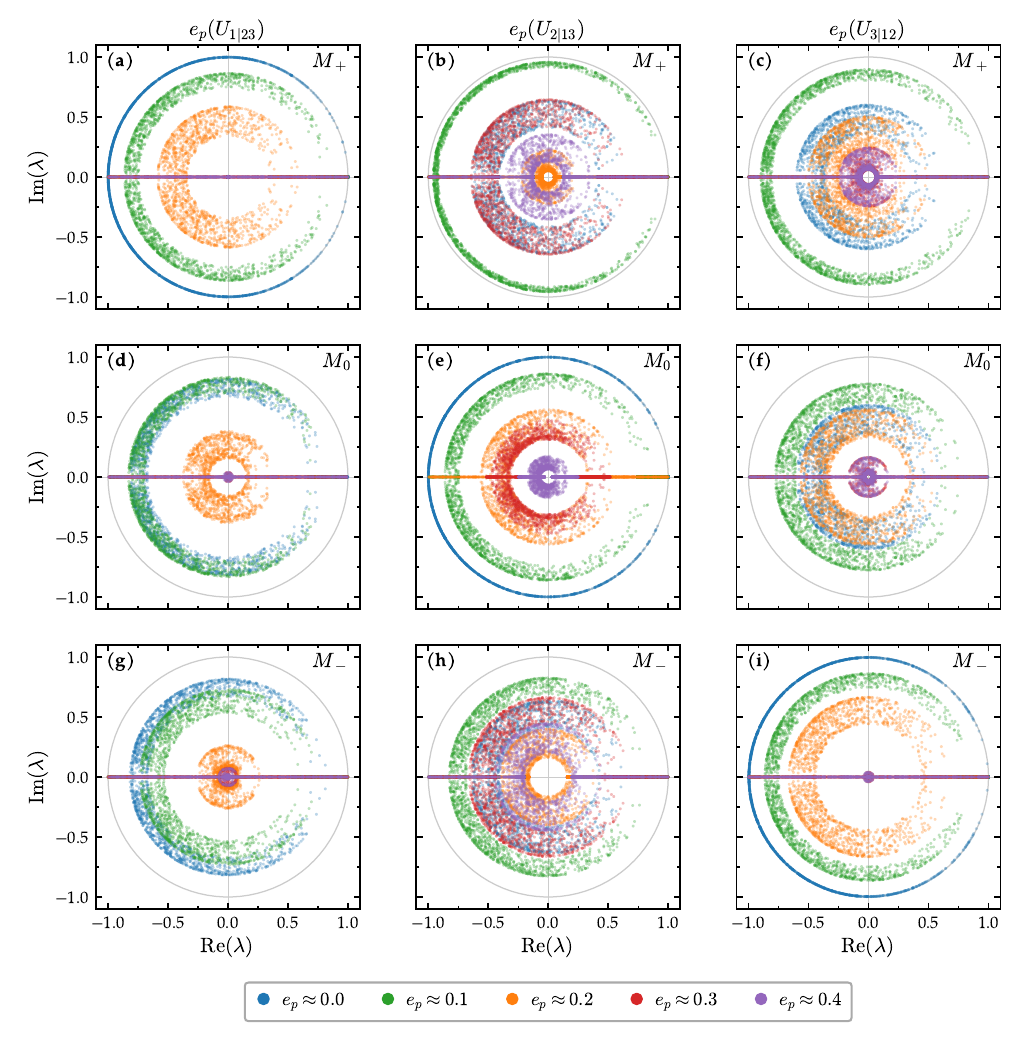}
    \caption{Real and imaginary parts of the spectrum of triunitary
    channels for various values of the entangling power.}
    \label{fig:complex_lambda}
\end{figure*}

\FloatBarrier

\section{Conclusion}
\label{sec:conclusions}

An important question in the study of tri-unitary quantum circuits is how the entanglement-generating properties of a gate are related to the spreading and decay of quantum information. In particular, how does the multipartite operator entanglement of a tri-unitary gate influence its entangling power, and how are these quantities reflected in the spectral properties of the associated quantum channels? Can the entangling power in a given bipartition provide information about the corresponding channel dynamics, and what role do the underlying structures of the gates play in determining their ergodic properties? These questions motivate our investigation of multipartite operator entanglement, entangling power, and the ergodic hierarchy of tri-unitary quantum circuits.

In this work, we have studied multipartite operator entanglement,
entangling power, and the ergodic properties of tri-unitary quantum
circuits. By relating the entangling power of tri-unitary gates to
the spectral properties of the associated single-qudit channels
$M_+$, $M_0$, and $M_-$, we have established a connection between
entanglement generation and the spreading of quantum information.
This framework provides a way to understand how the entangling
properties of a gate influence the dynamical behavior of the
corresponding quantum circuit.

An important aspect of our analysis is that each of the three channels, \(M_+\), \(M_0\), and \(M_-\), is directly related to the entangling power associated with a particular bipartition of the tri-unitary gate. This correspondence allows us to study the spectral properties of an individual channel using the entangling power of its corresponding bipartition, without requiring the entangling powers of all three bipartitions simultaneously. We have further examined operator entanglement in permutation operators, revealing distinct entanglement characteristics and their connection to the combinatorial structure of these operators. In addition, by averaging over local Haar-random unitaries, we have explored the functional relationship between the spectral radius of the associated channels and the entangling power. This provides further insight into how entanglement generation is related to the spectral properties governing information spreading in tri-unitary circuits.

We have shown that maximal entangling power across all three bipartitions implies completely depolarizing channels, although the converse does not hold in general. This distinction highlights that maximal entanglement generation and complete suppression of correlations represent different aspects of quantum dynamics. Our analysis of permutation gates further illustrates this connection and establishes a link between maximal entangling power and orthogonal arrays, revealing the role of combinatorial structures in the construction of highly entangling tri-unitary operators.

We have also examined different constructions of tri-unitary gates, particularly the JKI model and the SU(8) decomposition, to understand how their underlying structures influence entanglement generation and channel dynamics. While the JKI construction imposes restrictions on the attainable entangling power, the SU(8) construction allows for gates exhibiting maximal entangling power together with completely depolarizing channels. These observations emphasize the importance of the gate construction in determining the information-spreading properties of tri-unitary circuits.

Furthermore, by studying the spectral properties of the associated quantum channels, we have characterized the ergodic hierarchy of tri-unitary circuits and identified the different dynamical regimes that arise within these systems. This analysis demonstrates that entangling power and channel spectra provide complementary tools for understanding quantum information spreading, connecting the generation of multipartite entanglement with the decay of correlations and the emergence of ergodic behavior.

\begin{acknowledgments}
S.A. acknowledges financial support from the National Quantum Mission (NQM), an initiative of the Department of Science and Technology, Government of India. The authors also acknowledge the support provided by the Foundation for Quantum Computing Innovation (FQCI), DST-NQM T-Hub at IISc Bengaluru, in facilitating this project. We are grateful to Nripendra Majumdar for fruitful discussions.

\end{acknowledgments}
\newpage

\bibliographystyle{apsrev4-2}
\bibliography{bib}

\appendix
\
 \section{Schmidt Decomposition}
\label{appendix:schmidt_decomposition}

Consider the Schmidt decomposition of the realigned operator
\begin{equation}
U_{ijk,lmn}
=
\sum_r S_r (A_r)_{il}(B_r)_{jk,mn},
\label{eq:schmidt}
\end{equation}
where \(S_r\) are the Schmidt coefficients and the Schmidt
operators satisfy
\begin{align}
\sum_{i,l}(A_r)^*_{il}(A_s)_{il}
&=\delta_{rs}, \label{eq:orth_A}\\
\sum_{j,k,m,n}(B_r)^*_{jk,mn}(B_s)_{jk,mn}
&=\delta_{rs}. \label{eq:orth_B}
\end{align}
We show that the reshaped Schmidt operators are eigenvectors
of the corresponding reduced operators:
\begin{align}
U^R(U^R)^\dagger A_r &= S_r^2 A_r, \label{eq:schmidt_eig_A}\\
(U^R)^\dagger U^R B_r &= S_r^2 B_r. \label{eq:schmidt_eig_B}
\end{align}

From the definition of the realignment,
\begin{equation}
\begin{aligned}
&\big[U^R(U^R)^\dagger\big]_{il,i'l'}\\
&\qquad =
\sum_{j,k,m,n}
U^R_{il,jkmn}
\big(U^R_{i'l',jkmn}\big)^* .
\end{aligned}
\label{eq:URURdag}
\end{equation}
Substituting Eq.~\ref{eq:schmidt}, we obtain
\begin{equation}
\begin{aligned}
&\big[U^R(U^R)^\dagger\big]_{il,i'l'}\\
&=\sum_{r,s}S_rS_s
(A_r)_{il}(A_s)^*_{i'l'}\\
&\qquad\times
\sum_{j,k,m,n}
(B_r)_{jk,mn}(B_s)^*_{jk,mn}.
\end{aligned}
\end{equation}
Using the orthonormality relation
\ref{eq:orth_B}, this reduces to
\begin{equation}
\big[U^R(U^R)^\dagger\big]_{il,i'l'}
=
\sum_r S_r^2
(A_r)_{il}(A_r)^*_{i'l'}.
\label{eq:spectralA}
\end{equation}
Acting with this operator on \(A_s\) and using
Eq.~\ref{eq:orth_A}, we find
\begin{equation}
\begin{aligned}
&\sum_{i',l'}
\big[U^R(U^R)^\dagger\big]_{il,i'l'}
(A_s)_{i'l'}\\
&\qquad =
\sum_r S_r^2(A_r)_{il}
\sum_{i',l'}(A_r)^*_{i'l'}(A_s)_{i'l'}\\
&\qquad =S_s^2(A_s)_{il}.
\end{aligned}
\end{equation}
Therefore,
\begin{equation}
U^R(U^R)^\dagger A_s=S_s^2 A_s.
\end{equation}

Similarly, the matrix elements of the other reduced operator
are
\begin{equation}
\begin{aligned}
&\big[(U^R)^\dagger U^R\big]_{jkmn,j'k'm'n'}\\
&\quad =
\sum_{i,l}
\big(U^R_{il,jkmn}\big)^*
U^R_{il,j'k'm'n'}.
\end{aligned}
\end{equation}
Substituting Eq.~\ref{eq:schmidt} and using the
orthonormality of \(A_r\), we obtain
\begin{equation}
(U^R)^\dagger U^R
=
\sum_r S_r^2 |B_r\rangle\langle B_r|.
\label{eq:spectralB}
\end{equation}
Consequently,
\begin{equation}
(U^R)^\dagger U^R B_r=S_r^2 B_r.
\end{equation}

Thus, the Schmidt operators \(A_r\) and \(B_r\), when
reshaped as vectors, are eigenvectors of
\(U^R(U^R)^\dagger\) and \((U^R)^\dagger U^R\),
respectively, with eigenvalues given by the squared Schmidt
coefficients \(S_r^2\).

\section{Realignments and Transpositions}
\label{appendix_a}
Let the matrix A be
\begin{equation*}
A=
\begin{bmatrix}
A_{1} & A_{2} & A_{3} & A_{4} & A_{5} & A_{6} & A_{7} & A_{8} \\
A_{9} & A_{10} & A_{11} & A_{12} & A_{13} & A_{14} & A_{15} & A_{16} \\
A_{17} & A_{18} & A_{19} & A_{20} & A_{21} & A_{22} & A_{23} & A_{24} \\
A_{25} & A_{26} & A_{27} & A_{28} & A_{29} & A_{30} & A_{31} & A_{32} \\
A_{33} & A_{34} & A_{35} & A_{36} & A_{37} & A_{38} & A_{39} & A_{40} \\
A_{41} & A_{42} & A_{43} & A_{44} & A_{45} & A_{46} & A_{47} & A_{48} \\
A_{49} & A_{50} & A_{51} & A_{52} & A_{53} & A_{54} & A_{55} & A_{56} \\
A_{57} & A_{58} & A_{59} & A_{60} & A_{61} & A_{62} & A_{63} & A_{64}
\end{bmatrix}
\end{equation*}

\begin{widetext}
\begin{equation*}
A^{R_1} =
\left[
\begin{array}{*{16}{c}}
A_{1} & A_{2} & A_{3} & A_{4} & A_{9} & A_{10} & A_{11} & A_{12} & A_{17} & A_{18} & A_{19} & A_{20} & A_{25} & A_{26} & A_{27} & A_{28} \\
A_{5} & A_{6} & A_{7} & A_{8} & A_{13} & A_{14} & A_{15} & A_{16} & A_{21} & A_{22} & A_{23} & A_{24} & A_{29} & A_{30} & A_{31} & A_{32} \\
A_{33} & A_{34} & A_{35} & A_{36} & A_{41} & A_{42} & A_{43} & A_{44} & A_{49} & A_{50} & A_{51} & A_{52} & A_{57} & A_{58} & A_{59} & A_{60} \\
A_{37} & A_{38} & A_{39} & A_{40} & A_{45} & A_{46} & A_{47} & A_{48} & A_{53} & A_{54} & A_{55} & A_{56} & A_{61} & A_{62} & A_{63} & A_{64}
\end{array}
\right]
\end{equation*}

\begin{equation*}
A^{R_2} =
\left[
\begin{array}{*{16}{c}}
A_{1} & A_{2} & A_{5} & A_{6} & A_{9} & A_{10} & A_{13} & A_{14} & A_{33} & A_{34} & A_{37} & A_{38} & A_{41} & A_{42} & A_{45} & A_{46} \\
A_{3} & A_{4} & A_{7} & A_{8} & A_{11} & A_{12} & A_{15} & A_{16} & A_{35} & A_{36} & A_{39} & A_{40} & A_{43} & A_{44} & A_{47} & A_{48} \\
A_{17} & A_{18} & A_{21} & A_{22} & A_{25} & A_{26} & A_{29} & A_{30} & A_{49} & A_{50} & A_{53} & A_{54} & A_{57} & A_{58} & A_{61} & A_{62} \\
A_{19} & A_{20} & A_{23} & A_{24} & A_{27} & A_{28} & A_{31} & A_{32} & A_{51} & A_{52} & A_{55} & A_{56} & A_{59} & A_{60} & A_{63} & A_{64}
\end{array}
\right]
\end{equation*}

\begin{equation*}
A^{R_3} =
\left[
\begin{array}{*{16}{c}}
A_{1} & A_{3} & A_{5} & A_{7} & A_{33} & A_{35} & A_{37} & A_{39} & A_{17} & A_{19} & A_{21} & A_{23} & A_{49} & A_{51} & A_{53} & A_{55} \\
A_{2} & A_{4} & A_{6} & A_{8} & A_{34} & A_{36} & A_{38} & A_{40} & A_{18} & A_{20} & A_{22} & A_{24} & A_{50} & A_{52} & A_{54} & A_{56} \\
A_{9} & A_{11} & A_{13} & A_{15} & A_{41} & A_{43} & A_{45} & A_{47} & A_{25} & A_{27} & A_{29} & A_{31} & A_{57} & A_{59} & A_{61} & A_{63} \\
A_{10} & A_{12} & A_{14} & A_{16} & A_{42} & A_{44} & A_{46} & A_{48} & A_{26} & A_{28} & A_{30} & A_{32} & A_{58} & A_{60} & A_{62} & A_{64}
\end{array}
\right]
\end{equation*}
\end{widetext}

\begin{equation*}
A^{T_1}=
\begin{bmatrix}
A_{1} & A_{9} & A_{17} & A_{25} & A_{5} & A_{13} & A_{21} & A_{29} \\
A_{2} & A_{10} & A_{18} & A_{26} & A_{6} & A_{14} & A_{22} & A_{30} \\
A_{3} & A_{11} & A_{19} & A_{27} & A_{7} & A_{15} & A_{23} & A_{31} \\
A_{4} & A_{12} & A_{20} & A_{28} & A_{8} & A_{16} & A_{24} & A_{32} \\
A_{33} & A_{41} & A_{49} & A_{57} & A_{37} & A_{45} & A_{53} & A_{61} \\
A_{34} & A_{42} & A_{50} & A_{58} & A_{38} & A_{46} & A_{54} & A_{62} \\
A_{35} & A_{43} & A_{51} & A_{59} & A_{39} & A_{47} & A_{55} & A_{63} \\
A_{36} & A_{44} & A_{52} & A_{60} & A_{40} & A_{48} & A_{56} & A_{64}
\end{bmatrix}
\end{equation*}

\begin{equation*}
A^{T_2}=
\begin{bmatrix}
A_{1} & A_{9} & A_{33} & A_{41} & A_{3} & A_{11} & A_{35} & A_{43} \\
A_{2} & A_{10} & A_{34} & A_{42} & A_{4} & A_{12} & A_{36} & A_{44} \\
A_{5} & A_{13} & A_{37} & A_{45} & A_{7} & A_{15} & A_{39} & A_{47} \\
A_{6} & A_{14} & A_{38} & A_{46} & A_{8} & A_{16} & A_{40} & A_{48} \\
A_{17} & A_{25} & A_{49} & A_{57} & A_{19} & A_{27} & A_{51} & A_{59} \\
A_{18} & A_{26} & A_{50} & A_{58} & A_{20} & A_{28} & A_{52} & A_{60} \\
A_{21} & A_{29} & A_{53} & A_{61} & A_{23} & A_{31} & A_{55} & A_{63} \\
A_{22} & A_{30} & A_{54} & A_{62} & A_{24} & A_{32} & A_{56} & A_{64}
\end{bmatrix}
\end{equation*}

\begin{equation*}
A^{T_3} =
\begin{bmatrix}
A_{1} & A_{3} & A_{5} & A_{7} & A_{9} & A_{11} & A_{13} & A_{15} \\
A_{33} & A_{35} & A_{37} & A_{39} & A_{41} & A_{43} & A_{45} & A_{47} \\
A_{17} & A_{19} & A_{21} & A_{23} & A_{25} & A_{27} & A_{29} & A_{31} \\
A_{49} & A_{51} & A_{53} & A_{55} & A_{57} & A_{59} & A_{61} & A_{63} \\
A_{2} & A_{4} & A_{6} & A_{8} & A_{10} & A_{12} & A_{14} & A_{16} \\
A_{34} & A_{36} & A_{38} & A_{40} & A_{42} & A_{44} & A_{46} & A_{48} \\
A_{18} & A_{20} & A_{22} & A_{24} & A_{26} & A_{28} & A_{30} & A_{32} \\
A_{50} & A_{52} & A_{54} & A_{56} & A_{58} & A_{60} & A_{62} & A_{64}
\end{bmatrix}
\end{equation*}
\\

\subsection{Schmidtz decomposition of one of the permutation Unitary matrix}
\label{appendix_b}
T gate is defined as ,

    \begin{equation*}T=
\begin{bmatrix}
1 & 0 & 0 & 0 & 0 & 0 & 0 & 0 \\
0 & 1 & 0 & 0 & 0 & 0 & 0 & 0 \\
0 & 0 & 1 & 0 & 0 & 0 & 0 & 0 \\
0 & 0 & 0 & 0 & 1 & 0 & 0 & 0 \\
0 & 0 & 0 & 1 & 0 & 0 & 0 & 0 \\
0 & 0 & 0 & 0 & 0 & 1 & 0 & 0 \\
0 & 0 & 0 & 0 & 0 & 0 & 0 & 1 \\
0 & 0 & 0 & 0 & 0 & 0 & 1 & 0
\end{bmatrix}
\end{equation*}

\begin{equation*}
T^{R_1} =\left[
\begin{array}{*{16}{c}}
1 & 0 & 0 & 0 & 0 & 1 & 0 & 0 & 0 & 0 & 1 & 0 & 0 & 0 & 0 & 0 \\
0 & 0 & 0 & 0 & 0 & 0 & 0 & 0 & 0 & 0 & 0 & 0 & 1 & 0 & 0 & 0 \\
0 & 0 & 0 & 1 & 0 & 0 & 0 & 0 & 0 & 0 & 0 & 0 & 0 & 0 & 0 & 0 \\
0 & 0 & 0 & 0 & 0 & 1 & 0 & 0 & 0 & 0 & 0 & 1 & 0 & 0 & 1 & 0
\end{array}
\right]
\end{equation*}

\begin{equation}
T^{R_1}T^{R_1\dagger}=
\begin{bmatrix}
3 & 0 & 0 & 1 \\
0 & 1 & 0 & 0 \\
0 & 0 & 1 & 0 \\
1 & 0 & 0 & 3
\end{bmatrix}
\end{equation}

diagonalizing $T^{r_1}T^{r_1\dagger}$, we get the 4 eigenvalues and their corresponding eigen vectors pair as ,

\begin{tabular}{@{} l l @{}}
$\lambda_1 = 4.0$ &,
$\displaystyle
A_1=
\begin{bmatrix}
0.70710678 & 0\\[2pt]
0 & 0.70710678
\end{bmatrix}$ \\[8pt]

$\lambda_2 = 2.0$ &,
$\displaystyle
A_2=
\begin{bmatrix}
-0.70710678 & 0\\[2pt]
0 & 0.70710678
\end{bmatrix}$ \\[8pt]

$\lambda_3 = 1.0$ &,
$\displaystyle
A_3=
\begin{bmatrix}
0 & 1\\[2pt]
0 & 0
\end{bmatrix}$ \\[8pt]

$\lambda_4 = 1.0$ &,
$\displaystyle
A_4=
\begin{bmatrix}
0 & 0\\[2pt]
1 & 0
\end{bmatrix}$
\end{tabular}

By diagonalizing $T^{r_1\dagger}T^{r_1}$, we get the corresponding eigenvalues and reshaped eigen vectors are,

\begin{tabular}{@{} l l @{}}
$\lambda_5 = 2.0$ &,
$\displaystyle
A_5=
\begin{bmatrix}
-0.5 & 0 & 0 & 0 \\
0 & 0 & 0 & 0 \\
0 & 0 & -0.5 & 0.5 \\
0 & 0 & 0.5 & 0
\end{bmatrix}$ \\[10pt]

$\lambda_6 \approx 4.0$ &,
$\displaystyle
A_6=
\begin{bmatrix}
0.35 & 0 & 0 & 0 \\
0 & 0.70 & 0 & 0 \\
0 & 0 & 0.35 & 0.35 \\
0 & 0 & 0.35 & 0
\end{bmatrix}$ \\[10pt]

$\lambda_{7} = 1.0$ &,
$\displaystyle
A_7=
\begin{bmatrix}
0 & 0 & 0 & 1 \\
0 & 0 & 0 & 0 \\
0 & 0 & 0 & 0 \\
0 & 0 & 0 & 0
\end{bmatrix}$ \\[10pt]

$\lambda_{8} = 1.0$ &,
$\displaystyle
A_8=
\begin{bmatrix}
0 & 0 & 0 & 0 \\
0 & 0 & 0 & 0 \\
0 & 0 & 0 & 0 \\
1 & 0 & 0 & 0
\end{bmatrix}$
\end{tabular}

The remaining 12 eigenvalues are zero and can be disregarded. From the above results, it is clear that ,
\[
\lambda_{1} = \lambda_{6}, \quad
\lambda_{2} = \lambda_{5}, \quad
\lambda_{3} = \lambda_{7}, \quad
\lambda_{4} = \lambda_{8}.
\]
So that we can decompose .
\begin{equation*}
    T_{1|23} = \lambda_1 A_1 \otimes A_6+\lambda_2 A_2 \otimes \lambda_5 + \lambda_3 A_3 \otimes A_7 + \lambda_4 A_4 \otimes A_8
\end{equation*}
Similarly we can do the decomposition of $T_{2|13}$ and $T_{3|12}$.

\section{Proof of the Trace Identity}
\label{Appendix1}

\begin{proof}
Let $U$ be a three-qubit unitary with matrix elements
$U_{ijk,lmn}$, where $(i,j,k)$ and $(l,m,n)$ denote the
output and input indices, respectively. We consider
\begin{equation}
\mathcal{T}=
\Tr\!\left[(U\otimes U)T_{14}
(U^\dagger\otimes U^\dagger)T_{14}\right].
\end{equation}
Here, $T_{14}$ exchanges the first qubits of the two copies,
\begin{equation}
T_{14}=
\sum_{abc,a'b'c'}
|a'bc\rangle|ab'c'\rangle
\langle abc|\langle a'b'c'|.
\end{equation}

Using the matrix elements of $U$ and the swap operator,
the trace can be evaluated by contracting the corresponding
indices. In particular, the two swap operations exchange the
first indices of the two copies, while the remaining indices
are contracted through unitarity-free index summation.
This gives
\begin{align}
\mathcal{T}
&=
\sum_{\substack{ijk,i'j'k'\\abc,a'b'c'}}
U_{ijk,a'bc}\,
U_{i'j'k',ab'c'} \nonumber\\
&\qquad\times
U^*_{i'jk,abc}\,
U^*_{ij'k',a'b'c'}.
\label{eq:lhs_trace}
\end{align}

We now evaluate the right-hand side. Define the reshuffling
$R_1$ through
\begin{equation}
(U^{R_1})_{il,jkmn}=U_{ijk,lmn}.
\end{equation}
Consequently,
\begin{equation}
\left[U^{R_1}(U^{R_1})^\dagger\right]_{il,i'l'}
=
\sum_{jkmn}
U_{ijk,lmn}U^*_{i'jk,l'mn}.
\end{equation}
Multiplying the matrices and taking the trace, we obtain
\begin{align}
&\Tr\!\left[
\left(U^{R_1}(U^{R_1})^\dagger\right)^2
\right] \nonumber\\
&=
\sum_{\substack{i,l,i',l'\\
j,k,m,n,j',k',m',n'}}
U_{ijk,lmn}\,
U^*_{i'jk,l'mn} \nonumber\\
&\qquad\times
U_{i'j'k',l'm'n'}\,
U^*_{ij'k',lm'n'}.
\label{eq:rhs_trace}
\end{align}

Finally, relabeling the dummy indices in
Eq.~\ref{eq:rhs_trace} as
\begin{equation*}
\begin{gathered}
l\leftrightarrow a',\qquad l'\leftrightarrow a,\\
m\leftrightarrow b,\qquad m'\leftrightarrow b',\\
n\leftrightarrow c,\qquad n'\leftrightarrow c',
\end{gathered}
\end{equation*}
and identifying the remaining summation indices with those
in Eq.~\ref{eq:lhs_trace}, we find that the two expressions
are identical. Therefore,
\begin{equation}
\boxed{
\Tr\!\left[(U\otimes U)T_{14}
(U^\dagger\otimes U^\dagger)T_{14}\right]
=
\Tr\!\left[
\left(U^{R_1}(U^{R_1})^\dagger\right)^2
\right].
}
\end{equation}
This completes the proof.
\end{proof}

\begin{table}[h!]
\centering
\caption{}
\renewcommand{\arraystretch}{1.4}

\begin{tabular}{c|c}
\hline
\textbf{Trace Expression} & \textbf{Equivalent Form} \\
\hline

$\mathrm{tr}(U^{\otimes 2}T_{14}U^{\dagger \otimes 2}T_{14})$
& $\mathrm{tr}[(U^{R_1}_1U^{R_1\dagger}_1)^2]$ \\

$\mathrm{tr}(U^{\otimes 2}T_{25}U^{\dagger \otimes 2}T_{14})$
& $\mathrm{tr}[(U^{R_2}_1U^{R_2\dagger}_1)^2]$ \\

$\mathrm{tr}(U^{\otimes 2}T_{36}U^{\dagger \otimes 2}T_{14})$
& $\mathrm{tr}[(U^{R_3}_1U^{R_3\dagger}_1)^2]$ \\

$\mathrm{tr}(U^{\otimes 2}T_{14}U^{\dagger \otimes 2}T_{25})$
& $\mathrm{tr}[(U^{R_1}_2U^{R_1\dagger}_2)^2]$ \\

$\mathrm{tr}(U^{\otimes 2}T_{25}U^{\dagger \otimes 2}T_{25})$
& $\mathrm{tr}[(U^{R_2}_2U^{R_2\dagger}_2)^2]$ \\

$\mathrm{tr}(U^{\otimes 2}T_{36}U^{\dagger \otimes 2}T_{25})$
& $\mathrm{tr}[(U^{R_3}_2U^{R_3\dagger}_2)^2]$ \\

$\mathrm{tr}(U^{\otimes 2}T_{14}U^{\dagger \otimes 2}T_{36})$
& $\mathrm{tr}[(U^{R_1}_3U^{R_1\dagger}_3)^2]$ \\

$\mathrm{tr}(U^{\otimes 2}T_{25}U^{\dagger \otimes 2}T_{36})$
& $\mathrm{tr}[(U^{R_2}_3U^{R_2\dagger}_3)^2]$ \\

$\mathrm{tr}(U^{\otimes 2}T_{36}U^{\dagger \otimes 2}T_{36})$
& $\mathrm{tr}[(U^{R_3}_3U^{R_3\dagger}_3)^2]$ \\

\hline

$\mathrm{tr}(U^{\otimes 2}T_{25}T_{36}(U^\dagger)^{\otimes 2}T_{14})$
& $\mathrm{tr}[(U^{T_1}_1U^{T_1\dagger}_1)^2]$ \\

$\mathrm{tr}(U^{\otimes 2}T_{14}T_{25}(U^\dagger)^{\otimes 2}T_{14})$
& $\mathrm{tr}[(U^{T_2}_1U^{T_2\dagger}_1)^2]$ \\

$\mathrm{tr}(U^{\otimes 2}T_{14}T_{36}(U^\dagger)^{\otimes 2}T_{14})$
& $\mathrm{tr}[(U^{T_3}_1U^{T_3\dagger}_1)^2]$ \\

$\mathrm{tr}(U^{\otimes 2}T_{14}T_{36}(U^\dagger)^{\otimes 2}T_{25})$
& $\mathrm{tr}[(U^{T_1}_2U^{T_1\dagger}_2)^2]$ \\

$\mathrm{tr}(U^{\otimes 2}T_{25}T_{14}(U^\dagger)^{\otimes 2}T_{25})$
& $\mathrm{tr}[(U^{T_2}_2U^{T_2\dagger}_2)^2]$ \\

$\mathrm{tr}(U^{\otimes 2}T_{25}T_{36}(U^\dagger)^{\otimes 2}T_{25})$
& $\mathrm{tr}[(U^{T_3}_2U^{T_3\dagger}_2)^2]$ \\

$\mathrm{tr}(U^{\otimes 2}T_{14}T_{25}(U^\dagger)^{\otimes 2}T_{36})$
& $\mathrm{tr}[(U^{T_1}_3U^{T_1\dagger}_3)^2]$ \\

$\mathrm{tr}(U^{\otimes 2}T_{25}T_{36}(U^\dagger)^{\otimes 2}T_{36})$
& $\mathrm{tr}[(U^{T_2}_3U^{T_2\dagger}_3)^2]$ \\

$\mathrm{tr}(U^{\otimes 2}T_{14}T_{36}(U^\dagger)^{\otimes 2}T_{36})$
& $\mathrm{tr}[(U^{T_3}_3U^{T_3\dagger}_3)^2]$ \\

\hline
\end{tabular}

\label{tab:merged_trace}
\end{table}

\section{Triunitarity and maximal operator entanglement}

We now establish a general relation between triunitarity and maximal
operator entanglement. The result does not rely on $U$ being a
permutation operator and holds for an arbitrary unitary
$U\in\mathrm{U}(d^3)$.

Let the matrix elements of $U$ be denoted by
$U^{lmn}_{ijk}$, where each index runs from $1$ to $d$. We define the
two triunitary reshufflings by
\begin{equation}
U^{lmn}_{ijk}
=
\widetilde{U}^{mnk}_{lij}
=
\breve{U}^{nkj}_{mli}.
\label{eq:triunitary_reshuffling}
\end{equation}
The triunitary conditions are
\begin{equation}
UU^\dagger
=
\widetilde{U}\widetilde{U}^\dagger
=
\breve{U}\breve{U}^\dagger
=
\mathbb{I}_{d^3}.
\label{eq:triunitary_condition_general}
\end{equation}

The three realignments relevant for operator entanglement are
\begin{equation}
\begin{aligned}
\left(U^{R_1}\right)_{il,jkmn}
&=
U^{lmn}_{ijk},\\
\left(U^{R_2}\right)_{jm,ikln}
&=
U^{lmn}_{ijk},\\
\left(U^{R_3}\right)_{kn,ijlm}
&=
U^{lmn}_{ijk}.
\end{aligned}
\label{eq:OE_realignments_general}
\end{equation}

For a bipartition of dimensions $d^2\times d^4$, the maximal operator
entanglement is characterized by
\begin{equation}
U^{R_\alpha}U^{R_\alpha\dagger}
=
d\,\mathbb{I}_{d^2},
\qquad
\alpha=1,2,3.
\label{eq:max_OE_general}
\end{equation}

We first consider the implication of the unitarity of $\widetilde U$.
From Eq.~\ref{eq:triunitary_reshuffling},
\begin{equation}
\widetilde U_{mnk,lij}
=
U^{lmn}_{ijk}.
\label{eq:tilde_components_general}
\end{equation}
The unitarity of $\widetilde U$ gives
\begin{equation}
\sum_{mnk}
\widetilde U_{mnk,lij}
\widetilde U^{*}_{mnk,l'i'j'}
=
\delta_{ll'}\delta_{ii'}\delta_{jj'}.
\label{eq:tilde_column_unitarity}
\end{equation}

Consider now the first realignment. Its reduced  matrix is
\begin{align}
\left(U^{r_1}U^{r_1\dagger}\right)_{il,i'l'}
&=
\sum_{jkmn}
U^{lmn}_{ijk}
U^{*\,l'mn}_{i'jk}.
\end{align}
Using Eq.~\ref{eq:tilde_components_general}, this becomes
\begin{align}
\left(U^{R_1}U^{R_1\dagger}\right)_{il,i'l'}
&=
\sum_j
\sum_{mnk}
\widetilde U_{mnk,lij}
\widetilde U^{*}_{mnk,l'i'j}.
\end{align}
Applying Eq.~\ref{eq:tilde_column_unitarity} gives
\begin{align}
\left(U^{R_1}U^{R_1\dagger}\right)_{il,i'l'}
&=
\sum_j
\delta_{ll'}\delta_{ii'}\\
&=
d\,\delta_{ll'}\delta_{ii'}.
\end{align}
Therefore,
\begin{equation}
\boxed{
\widetilde U\widetilde U^\dagger
=
\mathbb{I}_{d^3}
\quad\Longrightarrow\quad
U^{r_1}U^{r_1\dagger}
=
d\,\mathbb{I}_{d^2}.
}
\label{eq:tilde_implies_r1_general}
\end{equation}
Thus, unitarity of $\widetilde U$ guarantees maximal operator
entanglement across the $1|23$ bipartition.

The same argument applies to the third realignment. We have
\begin{align}
\left(U^{R_3}U^{R_3\dagger}\right)_{kn,k'n'}
&=
\sum_{ijlm}
U^{lmn}_{ijk}
U^{*\,lmn'}_{ijk'}.
\end{align}
Using Eq.~\ref{eq:tilde_components_general},
\begin{align}
\left(U^{R_3}U^{R_3\dagger}\right)_{kn,k'n'}
&=
\sum_m
\sum_{lij}
\widetilde U_{mnk,lij}
\widetilde U^{*}_{mn'k',lij}.
\end{align}
Unitarity of $\widetilde U$ now gives
\begin{align}
\left(U^{R_3}U^{R_3\dagger}\right)_{kn,k'n'}
&=
\sum_m
\delta_{nn'}\delta_{kk'}\\
&=
d\,\delta_{nn'}\delta_{kk'}.
\end{align}
Consequently,
\begin{equation}
\boxed{
\widetilde U\widetilde U^\dagger
=
\mathbb{I}_{d^3}
\quad\Longrightarrow\quad
U^{R_3}U^{R_3\dagger}
=
d\,\mathbb{I}_{d^2}.
}
\label{eq:tilde_implies_r3_general}
\end{equation}

The second realignment is different. We have
\begin{align}
\left(U^{R_2}U^{R_2\dagger}\right)_{jm,j'm'}
&=
\sum_{ikln}
U^{lmn}_{ijk}
U^{*\,lm'n}_{ij'k}.
\end{align}
In terms of $\widetilde U$,
\begin{align}
\left(U^{r_2}U^{r_2\dagger}\right)_{jm,j'm'}
&=
\sum_{ikln}
\widetilde U_{mnk,lij}
\widetilde U^{*}_{m'nk,li j'}.
\end{align}
Here the summed indices do not form a complete row or column inner
product of $\widetilde U$. Therefore, the unitarity of $\widetilde U$
alone does not reduce this expression to
$d\,\delta_{jj'}\delta_{mm'}$. Hence no corresponding implication for
the $2|13$ bipartition follows from $\widetilde U$-unitarity alone.

We can proceed analogously with the second triunitary reshuffling,
\begin{equation}
\breve U_{nkj,mli}
=
U^{lmn}_{ijk}.
\label{eq:breve_components_general}
\end{equation}
Unitarity of $\breve U$ gives
\begin{equation}
\sum_{nkj}
\breve U_{nkj,mli}
\breve U^{*}_{nkj,m'l'i'}
=
\delta_{mm'}\delta_{ll'}\delta_{ii'},
\end{equation}
and
\begin{equation}
\sum_{mli}
\breve U_{nkj,mli}
\breve U^{*}_{n'k'j',mli}
=
\delta_{nn'}\delta_{kk'}\delta_{jj'}.
\end{equation}
Using these two relations in the corresponding operator-entanglement
Gram matrices gives
\begin{equation}
\breve U\breve U^\dagger
=
\mathbb{I}_{d^3}
\quad\Longrightarrow\quad
U^{r_1}U^{r_1\dagger}
=
d\,\mathbb{I}_{d^2},
\label{eq:breve_implies_r1_general}
\end{equation}
and
\begin{equation}
\breve U\breve U^\dagger
=
\mathbb{I}_{d^3}
\quad\Longrightarrow\quad
U^{r_3}U^{r_3\dagger}
=
d\,\mathbb{I}_{d^2}.
\label{eq:breve_implies_r3_general}
\end{equation}

Therefore, for an arbitrary tripartite unitary operator,
\begin{equation}
\begin{aligned}
\widetilde U\widetilde U^\dagger
=
\mathbb{I}_{d^3}
&\Longrightarrow
U^{r_1}U^{r_1\dagger}
=
U^{r_3}U^{r_3\dagger}
=
d\,\mathbb{I}_{d^2},\\
\breve U\breve U^\dagger
=
\mathbb{I}_{d^3}
&\Longrightarrow
U^{r_1}U^{r_1\dagger}
=
U^{r_3}U^{r_3\dagger}
=
d\,\mathbb{I}_{d^2}.
\end{aligned}
\label{eq:general_triunitary_OE_relation}
\end{equation}
Thus, unitarity of either nontrivial triunitary reshuffling guarantees
maximal operator entanglement across the $1|23$ and $3|12$
bipartitions, while it does not, by itself, guarantee maximal operator
entanglement across the $2|13$ bipartition.

\section{Triunitary gates from the SU(8) decomposition}
\label{sec:triunitary_su8}

\paragraph{Definition of triunitarity.}
Following Jonay, Khemani and Ippoliti~\cite{Jonay2021}, label the three input legs of a three-qubit gate $1,2,3$ and the three output legs $4,5,6$ (qubit $j$ has input leg $j$ and output leg $j+3$), and write $o_j$ and $i_j$ for the output and input index of qubit $j$. Besides $U$ we use two index rotations: $\tilde U$ is $U$ read as a map from legs $(4,1,2)$ to legs $(5,6,3)$, and $\breve U$ is $U$ read as a map from legs $(5,4,1)$ to legs $(6,3,2)$. As matrices, the rows of $\tilde U$ are $(o_2,o_3,i_3)$ and its columns $(o_1,i_1,i_2)$; the rows of $\breve U$ are $(o_3,i_3,i_2)$ and its columns $(o_2,o_1,i_1)$. The gate is \emph{triunitary} if
\begin{equation}
U U^\dagger=\tilde U\tilde U^\dagger=\breve U\breve U^\dagger=\mathbb 1 ,
\end{equation}
that is, if it is unitary for three different choices of the ``arrow of time''. In terms of the six-qubit state $|U\rangle$ obtained by bending all legs of $U$ to one side, this requires only three of the ten balanced bipartitions of its legs to be maximally entangled; a perfect tensor satisfies all ten.

\paragraph{What follows from the definition (and what does not).}
The definition is the three unitarity conditions and nothing more. Two consequences are used below. First, in a circuit built from such gates, infinite-temperature two-point correlations of single-site operators vanish except along $x=\pm vt$ and $x=0$, where they are given by the quantum channels $M_-$, $M_0$, $M_+$ built from the gate (Jonay et al.~\cite{Jonay2021}, Eqs.~(9)--(11)). Second, for a single gate Corollary~\ref{cor:trace} gives an equivalent statement in terms of operators: a traceless operator on qubit~$3$, evolved forward or backward in time, never has a component that acts trivially on qubit~$1$. The conditions do \emph{not} require any information to be transmitted along these directions; for a perfect tensor all three channels are completely depolarising and all correlations vanish.

\paragraph{Role of the decomposition.}
The decomposition~\ref{sec:su8_tri} has two kinds of building blocks. The blocks $K^{(i)}$ rearrange which qubits an operator lives on, and the factor $e^{-i\frac{\pi}{4}ZZZ}$ is a three-qubit Clifford gate that maps a Pauli operator to a single other Pauli string without mixing. Choosing the blocks so that the unitarity conditions above hold gives a triunitary gate.

\begin{lemma}[Pauli form of triunitarity]\label{lem:pauli}
Let $P=P_1P_2P_3$ and $Q=Q_1Q_2Q_3$ be Pauli strings ($\mathbb 1,X,Y,Z$ on each qubit) and
\begin{equation}
R_{PQ}=\tfrac18\,\operatorname{tr}\!\big(U^\dagger P\,U\,Q\big).
\end{equation}
A unitary $U$ is triunitary if and only if $R_{PQ}=0$ for all pairs $(P,Q)\neq(\mathbb 1,\mathbb 1)$ of the following two types:
\begin{enumerate}
\item[(a)] $P_1=\mathbb 1$ and $Q_1=Q_2=\mathbb 1$;
\item[(b)] $P_1=P_2=\mathbb 1$ and $Q_1=\mathbb 1$.
\end{enumerate}
\end{lemma}
\begin{proof}
Since $\operatorname{tr} U^\dagger U=8$, the vector
\[
|U\rangle=8^{-1/2}\sum_{o,i}U^{o}_{i}\,|o_1o_2o_3\,i_1i_2i_3\rangle
\]
is a normalised six-qubit state. Its marginal on the legs $A=\{o_2,o_3,i_3\}$ is $\rho_A=\tfrac18\tilde U\tilde U^\dagger$, because the rows of $\tilde U$ are the $A$-indices. Hence $\tilde U$ is unitary iff $\rho_A=\mathbb 1/8$. Expanding $\rho_A=2^{-3}\sum_\sigma\langle\sigma\rangle\,\sigma$ in Pauli strings $\sigma$ supported on $A$, this holds iff $\langle U|\sigma|U\rangle=0$ for every $\sigma\ne\mathbb 1$ supported on $A$. For $\sigma=P\otimes Q$, with $P$ acting on the output legs and $Q$ on the input legs, $\langle U|\sigma|U\rangle=\frac18\operatorname{tr}(U^\dagger PUQ^{T})=\pm R_{PQ}$. Support inside $A$ means $P_1=\mathbb 1$ and $Q_1=Q_2=\mathbb 1$, which is~(a). The same argument for $B=\{o_3,i_3,i_2\}$, whose marginal is $\tfrac18\breve U\breve U^\dagger$, gives~(b). Finally, $R_{P\mathbb 1}=\operatorname{tr}(P)/8=0$ for $P\neq\mathbb 1$, so unitarity of $U$ itself imposes nothing further.
\end{proof}

\begin{corollary}[partial-trace form]\label{cor:trace}
For a unitary $U$, $\tilde U$ is unitary if and only if $\operatorname{Tr}_1\!\big[U(\mathbb 1\otimes\mathbb 1\otimes\sigma)U^\dagger\big]=0$ for every traceless single-qubit operator $\sigma$, and $\breve U$ is unitary if and only if $\operatorname{Tr}_1\!\big[U^\dagger(\mathbb 1\otimes\mathbb 1\otimes\sigma)U\big]=0$ for every traceless $\sigma$. Hence $U$ is triunitary if and only if both hold: a traceless operator on qubit~3 never leaves a component that acts trivially on qubit~1, whether evolved forward or backward in time.
\end{corollary}
\begin{proof}
In Lemma~\ref{lem:pauli}, condition (a) reads $\operatorname{tr}\big(P\,U(\mathbb 1\otimes\mathbb 1\otimes\sigma)U^\dagger\big)=0$ for all strings $P$ with $P_1=\mathbb 1$. This says that $U(\mathbb 1\otimes\mathbb 1\otimes\sigma)U^\dagger$ has no Pauli component acting trivially on qubit~1, that is, that its partial trace over qubit~1 vanishes. Condition (b) is the same statement for $U^\dagger(\mathbb 1\otimes\mathbb 1\otimes\sigma)U$.
\end{proof}

\begin{lemma}[local dressing]\label{lem:local}
If $U$ is triunitary, so is $(u_1\!\otimes\!u_2\!\otimes\!u_3)\,U\,(w_1\!\otimes\!w_2\!\otimes\!w_3)$ for any single-qubit unitaries $u_j,w_j$.
\end{lemma}
\begin{proof}
The dressing acts on $|U\rangle$ as a product of single-qubit unitaries on the six legs. A marginal $\rho_A$ is mapped to $(\bigotimes_{\ell\in A}u_\ell)\rho_A(\bigotimes_{\ell\in A}u_\ell)^\dagger$, so $\rho_A=\mathbb 1/8$ is preserved.
\end{proof}

\begin{lemma}[the factor $e^{-ic\,ZZZ}$]\label{lem:F}
Let $F_c=e^{-ic\,Z_1Z_2Z_3}$ and let $P$ be a Pauli string. If $P$ commutes with $ZZZ$, then $F_c^\dagger PF_c=P$. If $P$ anticommutes with $ZZZ$, then
\begin{equation}
F_c^\dagger PF_c=\cos 2c\;P+i\sin 2c\;ZZZ\cdot P .
\end{equation}
In particular, for $c=\pm\pi/4$ the gate $F_c$ maps every Pauli string to a Pauli string (up to a sign): $P\mapsto P$ if $[P,ZZZ]=0$ and $P\mapsto \pm i\,ZZZ\cdot P$ otherwise (the sign is that of $c$).
\end{lemma}
\begin{proof}
Write $F_c=\cos c-i\sin c\,ZZZ$. If $\{P,ZZZ\}=0$ then $ZZZ\,P\,ZZZ=-P$ and $[ZZZ,P]=2\,ZZZ\,P$, so $F_c^\dagger PF_c=(\cos^2c-\sin^2c)P+2i\sin c\cos c\,ZZZ\,P$.
\end{proof}

\begin{proposition}[Clifford criterion]\label{prop:cliff}
Let $U$ be a Clifford gate, and write $U^\dagger PU=\pm\phi(P)$ with Pauli strings $\phi(P)$. Then $U$ is triunitary if and only if for every single-qubit Pauli $\sigma\in\{X,Y,Z\}$ on qubit~3:
\begin{enumerate}
\item[(i)] $\phi(\sigma_3)$ acts non-trivially on qubit~1, and
\item[(ii)] $\phi^{-1}(\sigma_3)$ acts non-trivially on qubit~1.
\end{enumerate}
(By the same purity argument, (i) is equivalent to ``$\phi^{-1}(\sigma_1)$ acts non-trivially on qubit~3'' and (ii) to ``$\phi(\sigma_1)$ acts non-trivially on qubit~3''.)
\end{proposition}
\begin{proof}
For a Clifford gate $R$ is a signed permutation matrix, so $R_{PQ}\ne0$ iff $Q=\phi(P)$. Condition (a) of Lemma~\ref{lem:pauli} fails iff some $P$ with $P_1=\mathbb 1$ has $\phi(P)$ supported on qubit~3 alone, that is, iff some $\phi^{-1}(\sigma_3)$ acts trivially on qubit~1; this is (ii). Condition (b) fails iff some $\sigma_3$ has $\phi(\sigma_3)$ acting trivially on qubit~1; this is (i). Thus (ii) is equivalent to unitarity of $\tilde U$ and (i) to unitarity of $\breve U$.
\end{proof}

\begin{theorem}[an explicit triunitary gate in the SU(8) decomposition]\label{thm:explicit}
Take $K^{(1)}=K^{(4)}=\mathbb 1$, $K^{(2)}K^{(3)}=H\otimes\mathbb 1\otimes H$, $J=\mathbb 1$, and $F^{(1)}=F^{(2)}=F\equiv e^{-i\frac{\pi}{4}ZZZ}$ (that is $c_1=c_2=0$, $c_3=\pi/4$ in $F^{(i)}$). Then
\begin{equation}
\begin{split}
U_0 &= F\,(H\otimes\mathbb{1}\otimes H)\,F\\
&= (H\otimes\mathbb{1}\otimes H)\,
e^{-i\frac{\pi}{4}Z_1Z_2Z_3}\,
e^{-i\frac{\pi}{4}X_1Z_2X_3}\\
&= (H\otimes\mathbb{1}\otimes H)\,
e^{-i\frac{\pi}{4}Z_2(X_1X_3+Z_1Z_3)}
\end{split}
\end{equation}
is triunitary. (Up to a global phase, $H\to iH\in\mathrm{SU}(2)$.
\end{theorem}
\begin{proof}
With $K=H\otimes\mathbb 1\otimes H$ we have $K^\dagger=K$ and $KZ_1Z_2Z_3K=X_1Z_2X_3$, which gives the second form; the two exponents commute, which gives the third. $U_0$ is a Clifford gate, so Proposition~\ref{prop:cliff} applies. Using $H\!X\!H=Z$, $H\!Y\!H=-Y$, $H\!Z\!H=X$ and Lemma~\ref{lem:F} with $F^\dagger PF=i\,ZZZ\cdot P$ for $P$ anticommuting with $ZZZ$, one finds for $\sigma=X_1$:
\begin{align*}
F^\dagger X_1F&=-Y_1Z_2Z_3,\\
K(-Y_1Z_2Z_3)K&=Y_1Z_2X_3,\\
F^\dagger(Y_1Z_2X_3)F&=Y_1Z_2X_3,
\end{align*}
the last step because $Y_1Z_2X_3$ commutes with $ZZZ$. Hence $U_0^\dagger X_1U_0=Y_1Z_2X_3$. The other strings are obtained in the same way, and the exchange of qubits $1\leftrightarrow3$ is a symmetry of $U_0$. Table~\ref{tab:images} lists both $U_0^\dagger\sigma U_0$ and $U_0\sigma U_0^\dagger$. All images of $\sigma_3$ (forward and backward) act on qubit~1, so (i) and (ii) hold, and all images of $\sigma_1$ act on qubit~3.
\end{proof}

\begin{table}[h]
\centering
\setlength{\tabcolsep}{3pt}
\begin{tabular}{ccc|ccc}
\toprule
$\sigma$ & $U_0^\dagger\sigma U_0$ & $U_0\sigma U_0^\dagger$ & $\sigma$ & $U_0^\dagger\sigma U_0$ & $U_0\sigma U_0^\dagger$\\
\midrule
$X_1$ & $\;\;Y_1Z_2X_3$ & $-Y_1Z_2X_3$ & $X_3$ & $\;\;X_1Z_2Y_3$ & $-X_1Z_2Y_3$\\
$Y_1$ & $-Y_3$ & $-Y_3$ & $Y_3$ & $-Y_1$ & $-Y_1$\\
$Z_1$ & $-Y_1Z_2Z_3$ & $\;\;Y_1Z_2Z_3$ & $Z_3$ & $-Z_1Z_2Y_3$ & $\;\;Z_1Z_2Y_3$\\
\bottomrule
\end{tabular}
\caption{Action of $U_0=F(H\otimes\mathbb 1\otimes H)F$ on the single-qubit Pauli operators of the outer qubits.}
\label{tab:images}
\end{table}

\begin{corollary}[a 15-parameter family inside the decomposition]\label{cor:family}
For arbitrary single-qubit unitaries $u_j,w_j\in\mathrm{SU}(2)$, the gate $(u_1\!\otimes\!u_2\!\otimes\!u_3)\,U_0\,(w_1\!\otimes\!w_2\!\otimes\!w_3)$ is triunitary. It has the form of the decomposition with $K^{(1)}=u_1\!\otimes\!u_2\!\otimes\!u_3$ and $K^{(4)}=w_1\!\otimes\!w_2\!\otimes\!w_3$, both local and hence in $\mathrm{SU}(4)\otimes\mathrm{SU}(2)$.
\end{corollary}
\begin{proof}
Lemma~\ref{lem:local} and Theorem~\ref{thm:explicit}. The dressing has $18$ angles, but only $15$ of them change the gate. Indeed, $U_0^\dagger Y_1U_0=-Y_3$, $U_0^\dagger Y_3U_0=-Y_1$ and $U_0^\dagger Z_2U_0=Z_2$, so a $Y$-rotation of qubit~$1$ (or $3$) on the left of $U_0$ equals a $Y$-rotation of qubit~$3$ (or $1$) with the opposite angle on its right, and a $Z$-rotation of qubit~$2$ commutes through $U_0$.
\end{proof}

\paragraph{How the decomposition is used to build triunitary gates.}
\begin{enumerate}
\item Fix the nonlocal factors to the Clifford values $F^{(1)},F^{(2)}\to e^{-i(\pm\pi/4)ZZZ}$ and $J=\mathbb 1$. By Lemma~\ref{lem:F} each of them now permutes Pauli strings.
\item Choose the blocks $K^{(i)}$ so that the resulting permutation $\phi$ satisfies (i) and (ii) of Proposition~\ref{prop:cliff}. For Clifford blocks this is a finite check; Theorem~\ref{thm:explicit} is the simplest solution.
\item Dress the result with local gates (Corollary~\ref{cor:family}), or let the blocks $K^{(i)}$ be non-Clifford and solve conditions (a), (b) of Lemma~\ref{lem:pauli} for their parameters.
\end{enumerate}

\begin{remark}[numerical results; not part of the proof]
Taking $K^{(1)}$, $K^{(2)},K^{(3)}$ and $K^{(4)}$ to be arbitrary $\mathrm{SU}(4)\otimes\mathrm{SU}(2)$ blocks, with the $\mathrm{SU}(4)$ acting on qubits $1,3$ and the $\mathrm{SU}(2)$ on qubit~2, an exhaustive enumeration of the Clifford blocks (the first and last block modulo local Cliffords: $20\times4320\times20$ combinations) shows that $29.0\%$ of them give a triunitary gate; if the $\mathrm{SU}(2)$ acts on qubit~1 or 3 the fraction is $13.2\%$. For continuous blocks, conditions (a), (b) are polynomial equations in the block parameters, which we solved numerically (Levenberg--Marquardt): 1000 triunitary gates were obtained, with $\max|VV^\dagger-\mathbb 1|<10^{-10}$ for $V=U,\tilde U,\breve U$. For Clifford blocks, if one exponent is moved away from $\pi/4$ with the blocks kept fixed, the violation of (a), (b) is exactly proportional to $|\cos2c|$, in line with Lemma~\ref{lem:F}. For $U_0$ it equals $2\sqrt2\,|\cos2c|$ (Frobenius norm of $\tilde U\tilde U^\dagger-\mathbb 1$ and of $\breve U\breve U^\dagger-\mathbb 1$). For the Clifford solutions with the SU(2) on qubit~2 the coefficient vanishes in $80.7\%$ of the cases, for either exponent, so that triunitarity then survives for every $c$; with the SU(2) on qubit~1 or~3 it never vanishes.
\end{remark}

\section{Pauli form of triunitarity and the Clifford case}\label{app:proofs}

\begin{lemma}\label{lem:pauli}
For a unitary $U$, $\Ut$ is unitary if and only if $\mathrm{Tr}_1[U(\id\otimes\id\otimes\sigma)U^\dagger]=0$ for all traceless $\sigma$, and $\Ub$ is unitary if and only if $\mathrm{Tr}_1[U^\dagger(\id\otimes\id\otimes\sigma)U]=0$ for all traceless $\sigma$.
\end{lemma}
\begin{proof}
Since $\tr U^\dagger U=8$, $|U\rangle=8^{-1/2}\sum U^{o_1o_2o_3}_{i_1i_2i_3}|o_1o_2o_3\,i_1i_2i_3\rangle$ is a normalised six-qubit state. The rows of $\Ut$ are $(o_2,o_3,i_3)$, hence the marginal of $|U\rangle$ on these three qubits is $\rho=\tfrac18\Ut\Ut^\dagger$, and $\Ut$ is unitary if and only if $\rho=\id/8$. Expanding $\rho$ in Pauli strings, this holds if and only if every non-trivial Pauli string supported on $(o_2,o_3,i_3)$ has zero expectation value. For the string $P\otimes Q$ ($P$ on the outputs, $Q$ on the inputs) the expectation value is $\tfrac18\tr(U^\dagger PUQ^{T})$, and support on $(o_2,o_3,i_3)$ means $P_1=\id$ and $Q_1=Q_2=\id$. These are exactly the components of $U(\id\otimes\id\otimes\sigma)U^\dagger$ that act trivially on qubit $1$, so the condition is $\mathrm{Tr}_1[U(\id\otimes\id\otimes\sigma)U^\dagger]=0$. The same argument for the legs $(o_3,i_3,i_2)$, the rows of $\Ub$, gives the second condition.
\end{proof}

\begin{lemma}\label{lem:F}
Let $F_c=e^{-ic\,ZZZ}$ and let $P$ be a Pauli string anticommuting with $ZZZ$. Then $F_c^\dagger PF_c=\cos 2c\,P+i\sin 2c\,ZZZ\cdot P$; if $P$ commutes with $ZZZ$ it is unchanged. For $c=\pm\pi/4$, $F_c$ maps Pauli strings to Pauli strings.
\end{lemma}
\begin{proof}
Write $F_c=\cos c-i\sin c\,ZZZ$ and use $ZZZ\,P\,ZZZ=-P$, $[ZZZ,P]=2\,ZZZ\,P$.
\end{proof}

\begin{proposition}\label{prop:cliff}
Let $U$ be a Clifford gate and write $U^\dagger PU=\pm\phi(P)$ with Pauli strings $\phi(P)$. Then $U$ is triunitary if and only if, for $\sigma\in\{X,Y,Z\}$ on qubit $3$, both $\phi(\sigma_3)$ and $\phi^{-1}(\sigma_3)$ act non-trivially on qubit $1$.
\end{proposition}
\begin{proof}
For a Clifford gate the Pauli transfer matrix $R_{PQ}=\tfrac18\tr(U^\dagger PUQ)$ is a signed permutation matrix, so $R_{PQ}\neq0$ only for $Q=\phi(P)$. By Lemma~\ref{lem:pauli}, $U$ is triunitary if and only if no string $P$ with $P_1=\id$ is mapped to a single-qubit string on qubit $3$ and no $\sigma_3$ is mapped to a string with trivial qubit $1$. These two requirements are the statements about $\phi^{-1}(\sigma_3)$ and $\phi(\sigma_3)$.
\end{proof}

For $U_0$ of Eq.~\ref{eq:U0} the images of the six outer-qubit Paulis are $U_0^\dagger X_1U_0=Y_1Z_2X_3$, $U_0^\dagger Y_1U_0=-Y_3$, $U_0^\dagger Z_1U_0=-Y_1Z_2Z_3$ and, by the symmetry $1\leftrightarrow3$ of $U_0$, $U_0^\dagger X_3U_0=X_1Z_2Y_3$, $U_0^\dagger Y_3U_0=-Y_1$, $U_0^\dagger Z_3U_0=-Z_1Z_2Y_3$; the conjugation $U_0\sigma U_0^\dagger$ gives the same strings up to signs. All of them act on the opposite outer qubit, so Proposition~\ref{prop:cliff} applies.

\providecommand{\trT}[2]{\mathrm{Tr}\!\big[(U_{#1}^{T_{#2}}U_{#1}^{T_{#2}\dagger})^2\big]}
\providecommand{\trR}[2]{\mathrm{Tr}\!\big[(U_{#1}^{R_{#2}}U_{#1}^{R_{#2}\dagger})^2\big]}

\section{Proof of the entangling power formulas for triunitary gates}\label{app:ep_proof}
Write the components of the gate as $U^{o_1o_2o_3}_{i_1i_2i_3}$, where every index takes the values $0,\dots,d-1$ and $d$ is the local dimension. Every matrix $M=U_i^{T_j}$ ($d^3\times d^3$) or $M=U_i^{R_j}$ ($d^2\times d^4$) is a rearrangement of these numbers: some indices label the rows, the others the columns, and $MM^\dagger$ is obtained by summing over the column indices. The row indices are
\begin{itemize}\itemsep0pt
\item $U_1^{T_1}$: $(o_1,i_2,i_3)$, \quad $U_1^{T_2}$: $(o_1,i_1,i_2)$, \quad $U_1^{T_3}$: $(o_1,i_1,i_3)$,
\item $U_2^{T_1}$: $(o_2,i_1,i_3)$, \quad $U_2^{T_2}$: $(o_2,i_1,i_2)$, \quad $U_2^{T_3}$: $(o_2,i_2,i_3)$,
\item $U_3^{T_1}$: $(o_3,i_1,i_2)$, \quad $U_3^{T_2}$: $(o_3,i_2,i_3)$, \quad $U_3^{T_3}$: $(o_3,i_1,i_3)$,
\item $U_i^{R_j}$: the two indices $(o_i,i_j)$.
\end{itemize}
Triunitarity means that, besides $U$, the matrices $\tilde U$ (rows $(o_2,o_3,i_3)$, columns $(o_1,i_1,i_2)$) and $\breve U$ (rows $(o_3,i_3,i_2)$, columns $(o_2,o_1,i_1)$) are unitary. A unitary matrix $V$ satisfies $V^\dagger V=\mathbb{1}$ and $VV^\dagger=\mathbb{1}$; for $\tilde U$ and $\breve U$ this gives four identities, which are all we need:
\begin{align}
&\sum_{o_2,o_3,i_3}U^{o_1o_2o_3}_{i_1i_2i_3}\big(U^{o_1'o_2o_3}_{i_1'i_2'i_3}\big)^{*}=\delta_{o_1o_1'}\delta_{i_1i_1'}\delta_{i_2i_2'}, &&(\tilde U^\dagger\tilde U=\mathbb{1})\\
&\sum_{o_1,i_1,i_2}U^{o_1o_2o_3}_{i_1i_2i_3}\big(U^{o_1o_2'o_3'}_{i_1i_2i_3'}\big)^{*}=\delta_{o_2o_2'}\delta_{o_3o_3'}\delta_{i_3i_3'}, &&(\tilde U\tilde U^\dagger=\mathbb{1})\\
&\sum_{o_1,o_2,i_1}U^{o_1o_2o_3}_{i_1i_2i_3}\big(U^{o_1o_2o_3'}_{i_1i_2'i_3'}\big)^{*}=\delta_{o_3o_3'}\delta_{i_2i_2'}\delta_{i_3i_3'}, &&(\breve U\breve U^\dagger=\mathbb{1})\\
&\sum_{o_3,i_2,i_3}U^{o_1o_2o_3}_{i_1i_2i_3}\big(U^{o_1'o_2'o_3}_{i_1'i_2i_3}\big)^{*}=\delta_{o_1o_1'}\delta_{o_2o_2'}\delta_{i_1i_1'}. &&(\breve U^\dagger\breve U=\mathbb{1})
\end{align}

We work out one partial transposition, $U_1^{T_2}$, and one realignment, $U_1^{R_1}$, step by step.The matrix $\tilde U$ has rows $(o_2,o_3,i_3)$ and columns $(o_1,i_1,i_2)$, and its entries are the components of the gate,
\begin{equation*}
\tilde U_{(o_2o_3i_3),\,(o_1i_1i_2)}=U^{o_1o_2o_3}_{i_1i_2i_3}.
\end{equation*}
Unitarity, $\tilde U^\dagger\tilde U=\mathbb{1}_{d^3}$, says that for any two columns $c=(o_1,i_1,i_2)$ and $c'=(o_1',i_1',i_2')$ the sum over the rows $r=(o_2,o_3,i_3)$ gives $\sum_r\tilde U^{*}_{r,c'}\tilde U_{r,c}=\delta_{cc'}=\delta_{o_1o_1'}\delta_{i_1i_1'}\delta_{i_2i_2'}$. Written with the components of $U$ this is exactly (E1). This identity is the only property of the gate that is used below.

\emph{Step 1: the partial transposition $U_1^{T_2}$ gives $d^3$.} The matrix $U_1^{T_2}$ contains the same numbers as $\tilde U$, but with rows $(o_1,i_1,i_2)$ and columns $(o_2,o_3,i_3)$,
\begin{equation*}
\big(U_1^{T_2}\big)_{(o_1i_1i_2),\,(o_2o_3i_3)}=U^{o_1o_2o_3}_{i_1i_2i_3}\qquad(\text{so }U_1^{T_2}=\tilde U^{\,T}).
\end{equation*}
A matrix element of $U_1^{T_2}U_1^{T_2\dagger}$ is a sum over the column index $(o_2,o_3,i_3)$:
\begin{equation*}
\begin{aligned}
&\big(U_1^{T_2}U_1^{T_2\dagger}\big)_
{(o_1i_1i_2),(o_1'i_1'i_2')}\\
&=\sum_{o_2,o_3,i_3}
U^{o_1o_2o_3}_{i_1i_2i_3}
\big(U^{o_1'o_2o_3}_{i_1'i_2'i_3}\big)^*\\
&\overset{\text{(G1)}}{=}
\delta_{o_1o_1'}
\delta_{i_1i_1'}
\delta_{i_2i_2'}.
\end{aligned}
\end{equation*}
This is the $d^3\times d^3$ identity, $U_1^{T_2}U_1^{T_2\dagger}=\mathbb{1}_{d^3}$ (the rows $(o_1,i_1,i_2)$ take $d^3$ values). Squaring changes nothing, $(\mathbb{1}_{d^3})^2=\mathbb{1}_{d^3}$, and the trace counts the diagonal entries:
\begin{equation*}
\mathrm{Tr}\big[(U_1^{T_2}U_1^{T_2\dagger})^2\big]=\mathrm{Tr}\,\mathbb{1}_{d^3}=d^3 .
\end{equation*}
The value $d^3$ is simply the dimension of the three-qudit space: it does not depend on which triunitary gate is used.

\emph{Step 2: the realignment $U_1^{R_1}$ gives $d^4$.} The matrix $U_1^{R_1}$ has only two row indices, $(o_1,i_1)$, and the other four indices $(o_2,o_3,i_2,i_3)$ label its $d^4$ columns,
\begin{equation*}
\big(U_1^{R_1}\big)_{(o_1i_1),\,(o_2o_3i_2i_3)}=U^{o_1o_2o_3}_{i_1i_2i_3}.
\end{equation*}
Now a matrix element of $U_1^{R_1}U_1^{R_1\dagger}$ is a sum over four indices. Split it into the sum over $i_2$ and the sum over the remaining three:
\begin{equation*}
\big(U_1^{R_1}U_1^{R_1\dagger}\big)_{(o_1i_1),(o_1'i_1')}=\sum_{i_2}\Big[\sum_{o_2,o_3,i_3}U^{o_1o_2o_3}_{i_1i_2i_3}\big(U^{o_1'o_2o_3}_{i_1'i_2i_3}\big)^{*}\Big] .
\end{equation*}
The bracket is (E1) with $i_2'=i_2$, so it equals $\delta_{o_1o_1'}\delta_{i_1i_1'}\delta_{i_2i_2}=\delta_{o_1o_1'}\delta_{i_1i_1'}$ for each value of $i_2$. The outer sum over $i_2\in\{0,\dots,d-1\}$ adds this $d$ times:
\begin{equation*}
\big(U_1^{R_1}U_1^{R_1\dagger}\big)_{(o_1i_1),(o_1'i_1')}=d\,\delta_{o_1o_1'}\delta_{i_1i_1'},\qquad\text{i.e.}\qquad U_1^{R_1}U_1^{R_1\dagger}=d\cdot\mathbb{1}_{d^2} .
\end{equation*}
Then $(d\cdot\mathbb{1}_{d^2})^2=d^2\cdot\mathbb{1}_{d^2}$ and
\begin{equation*}
\mathrm{Tr}\big[(U_1^{R_1}U_1^{R_1\dagger})^2\big]=d^2\,\mathrm{Tr}\,\mathbb{1}_{d^2}=d^2\cdot d^2=d^4 .
\end{equation*}
The factor $d$ is the number of values of the summed index $i_2$ and $d^4=d^2\times d^2$; again the value does not depend on the gate.

\paragraph*{General proof for all eight traces.}
\emph{Partial transposes.} The matrix $U_1^{T_2}$ has rows $(o_1,i_1,i_2)$ and columns $(o_2,o_3,i_3)$. Hence $U_1^{T_2}U_1^{T_2\dagger}$ is the sum over $(o_2,o_3,i_3)$ of $U\,U^{*}$, which is the left side of (E1); so $U_1^{T_2}U_1^{T_2\dagger}=\mathbb{1}_{d^3}$. In the same way $U_3^{T_2}$ has rows $(o_3,i_2,i_3)$ and columns $(o_1,o_2,i_1)$, its product is the left side of (E3), and $U_3^{T_2}U_3^{T_2\dagger}=\mathbb{1}_{d^3}$. Therefore $\mathrm{Tr}[(\mathbb{1}_{d^3})^2]=d^3$, which is Eq.~\ref{eq:const_T}.

\emph{Realignments.} The matrix $U_i^{R_j}$ has the two rows $(o_i,i_j)$ and four column indices, so $U_i^{R_j}U_i^{R_j\dagger}$ is a sum over four indices. It is obtained from one of (E1)--(E4) by setting one more pair of indices equal and summing over it, which produces $\sum_{x}\delta_{xx}=d$:
\begin{center}
\begin{tabular}{cccc}
\hline
matrix & identity & set equal & result\\\hline
$U_1^{R_1}$ & (E1) & $i_2'=i_2$ & $d\,\delta_{o_1o_1'}\delta_{i_1i_1'}$\\
$U_1^{R_2}$ & (E1) & $i_1'=i_1$ & $d\,\delta_{o_1o_1'}\delta_{i_2i_2'}$\\
$U_2^{R_3}$ & (E2) & $o_3'=o_3$ & $d\,\delta_{o_2o_2'}\delta_{i_3i_3'}$\\
$U_3^{R_3}$ & (E2) & $o_2'=o_2$ & $d\,\delta_{o_3o_3'}\delta_{i_3i_3'}$\\
$U_3^{R_2}$ & (E3) & $i_3'=i_3$ & $d\,\delta_{o_3o_3'}\delta_{i_2i_2'}$\\
$U_2^{R_1}$ & (E4) & $o_1'=o_1$ & $d\,\delta_{o_2o_2'}\delta_{i_1i_1'}$\\\hline
\end{tabular}
\end{center}
For example, for $U_1^{R_1}$ the rows are $(o_1,i_1)$ and the columns $(o_2,o_3,i_2,i_3)$:
\begin{equation*}
\begin{aligned}
&\big(U_1^{R_1}U_1^{R_1\dagger}\big)_
{(o_1i_1),(o_1'i_1')}\\
&=\sum_{i_2}\Bigg[
\sum_{o_2,o_3,i_3}
U^{o_1o_2o_3}_{i_1i_2i_3}
\big(U^{o_1'o_2o_3}_{i_1'i_2i_3}\big)^*
\Bigg]\\
&\overset{\text{(E1)}}{=}
\sum_{i_2}
\delta_{o_1o_1'}\delta_{i_1i_1'}
\delta_{i_2i_2}\\
&=d\,\delta_{o_1o_1'}\delta_{i_1i_1'}.
\end{aligned}
\end{equation*}
So in all six cases $U_i^{R_j}U_i^{R_j\dagger}=d\cdot\mathbb{1}_{d^2}$ and $\mathrm{Tr}[(d\cdot\mathbb{1}_{d^2})^2]=d^2\cdot d^2=d^4$, which is Eq.~\ref{eq:const_R}. $\qquad\blacksquare$

\section{SU(8) triunitary model figure}
\begin{figure*}[t]
    \centering
    \includegraphics[width=0.8\textwidth]{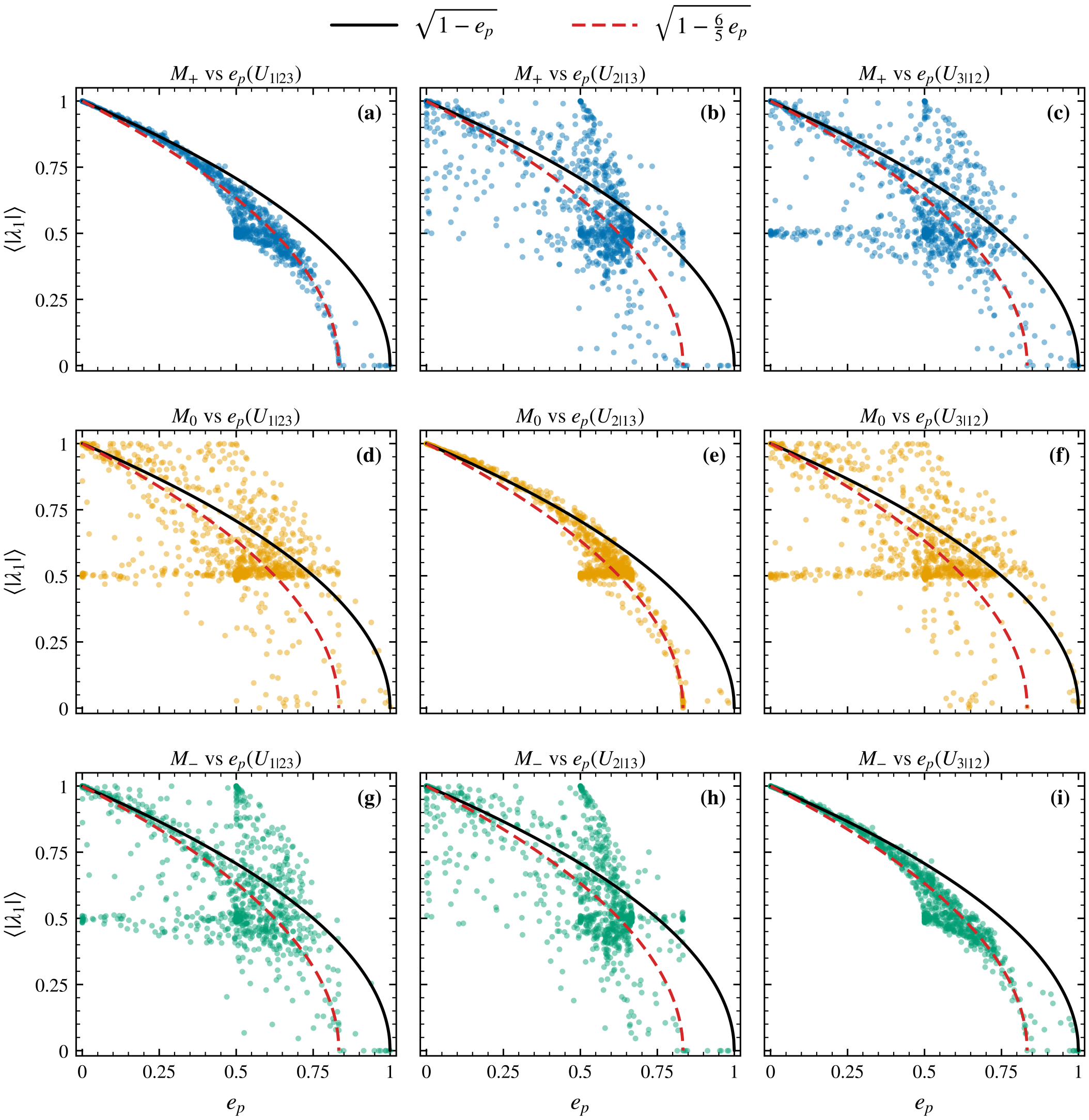}
    \caption{$\mathbb{E^\mu}$ vs ep plot for SU(8) model of tri unitary qubit gates}
    \label{9panel}
\end{figure*}

\FloatBarrier

\end{document}